\documentclass[letterpaper,journal]{IEEEtran}
\usepackage{amsmath}
\usepackage{amssymb}
\usepackage{amsfonts}
\usepackage{booktabs}
\usepackage{tabularx}
\usepackage{array}
\usepackage{multirow}
\usepackage{graphicx}
\usepackage[
caption=false,
font=normalsize,
labelfont=sf,
textfont=sf
]{subfig}
\usepackage{float}
\usepackage{algorithm}
\usepackage{algorithmic}
\usepackage{tikz}
\usetikzlibrary{
	arrows.meta,
	positioning,
	fit,
	shapes.multipart,
	calc
}
\usepackage{textcomp}
\usepackage{stfloats}
\usepackage{url}
\usepackage{verbatim}
\usepackage{cite}

\usepackage{xcolor}
\usepackage{xurl}
\usepackage{hyperref}
\hypersetup{
	colorlinks=true,
	citecolor=blue,
	linkcolor=blue,
	urlcolor=blue
}

\newif\ifshoweqchanges
\showeqchangesfalse
\ifshoweqchanges
\newcommand{\eqrevision}[1]{\textcolor{blue}{#1}}
\hypersetup{citecolor=black,linkcolor=black,urlcolor=black}
\else
\newcommand{\eqrevision}[1]{#1}
\fi
\newif\ifshowphychanges
\showphychangesfalse
\DeclareRobustCommand{\phyrevision}[1]{\ifshowphychanges\textcolor{blue}{#1}\else#1\fi}
\begin{document}
	
	\bstctlcite{IEEEcontrol}
	\title{Channel-Assisted Efficient Post-Quantum Cryptography for Wireless Networks: A Survey and Research Roadmap}
	
	\author{Hamid~Amiriara,
		Mahtab~Mirmohseni,~\IEEEmembership{Senior Member,~IEEE},
		and Rahim~Tafazolli,~\IEEEmembership{Fellow,~IEEE}
		\vspace{-1em}
		\thanks{The authors are with 5/6GIC, the Institute for Communication Systems, University of Surrey, GU2 7XH Guildford, U.K. (e-mail: \{h.amiriara, m.mirmohseni, r.tafazolli\}@surrey.ac.uk).}
	}  
	
	\markboth{IEEE COMMUNICATIONS SURVEYS \& TUTORIALS, VOL. XX, NO. X, 2026}%
	{Amiriara \MakeLowercase{\textit{et al.}}: Channel-Assisted Efficient Post-Quantum Cryptography}
	

	\maketitle
	
	\begin{abstract}
		Quantum-safe wireless communication is being shaped by two research
		directions that have largely evolved in parallel. Post-quantum
		cryptography (PQC) provides protection against adversaries with
		quantum-computing capabilities but introduces computational, memory,
		communication, and energy costs that can be restrictive in
		resource-constrained wireless systems. Meanwhile, wireless research
		has established that channel characteristics and physical-layer
		resources can serve as active security enablers. Yet the systematic
		exploitation of these wireless-specific resources to improve the
		efficiency and adaptability of PQC remains comparatively underexplored.
		This survey develops a unified perspective on \emph{channel-assisted
			efficient PQC}, in which wireless-channel information, physical-layer
		processing, physical-layer security (PLS), and channel-dependent
		context contribute to the design, integration, or adaptation of
		post-quantum security. Based on a systematic literature review, the
		surveyed approaches are organized into three main categories,
		reflecting increasingly direct interaction between wireless resources
		and post-quantum security: channel-assisted adaptive PQC, hybrid
		PQC--PLS security architectures, and physical-layer-integrated/\phyrevision{derived}
		PQC.
		Across these categories, the survey examines how wireless-specific
		resources affect computational cost, memory footprint, communication
		overhead, latency, and energy consumption, while also comparing the
		associated security assumptions, system requirements, and deployment
		constraints. The resulting synthesis shows that wireless and physical-layer resources offer additional ways to improve PQC efficiency beyond processor-centric optimization, but the achievable gains depend on
		channel conditions, the accuracy of channel-state information, and the
		robustness and trustworthiness of adaptive security decisions.
		Finally, the paper consolidates critical insights and open challenges,
		including standard-preserving integration, composable cross-layer
		security, trustworthy adaptive orchestration, and practical deployment,
		providing a research roadmap for future quantum-safe wireless networks.
	\end{abstract}
	
	
%

\providecommand{\eqrevision}[1]{#1}
\section{Introduction}
\label{sec:introduction}

\IEEEPARstart{A}{chieving} quantum-safe wireless networks requires not only the transition toward post-quantum cryptography (PQC), but also the efficient integration of quantum-resistant mechanisms into wireless communication systems. 

Continued advances in quantum computing have intensified concerns about the long-term security of widely deployed public-key mechanisms whose security relies on integer factorization and discrete-logarithm problems~\cite{NISTIR8547}. In particular, \eqrevision{Rivest--Shamir--Adleman (RSA)}, Diffie-Hellman, and elliptic-curve cryptography can, in principle, be broken by sufficiently capable quantum computers using Shor's algorithm~\cite{Shor1997}. Although the timeline for the emergence of cryptographically relevant quantum computers remains uncertain, the associated threat cannot be treated solely as a future concern~\cite{Mosca2018}. Under the ``harvest-now, decrypt-later'' threat model, encrypted traffic
captured today may be retained and decrypted in the future once
sufficiently capable quantum computers become available
~\cite{NISTPQC}. This risk is particularly important for long-lived
sensitive information transmitted over wireless and mobile networks,
including government communications, healthcare data, and other
security-sensitive traffic~\cite{EricssonQuantumSafe}.

\begin{figure}[!b]
	\centering
	\includegraphics[width=0.95\columnwidth]{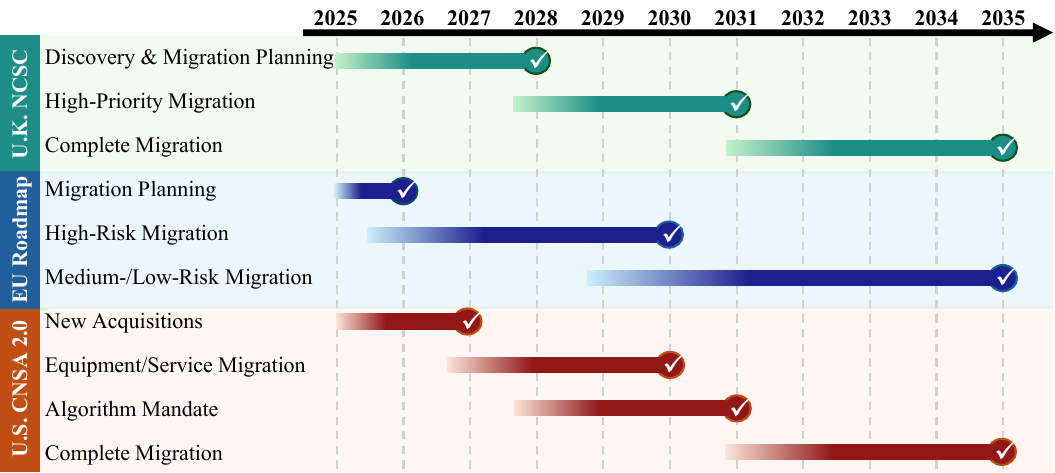}
	\vspace{-8pt}
	\caption{PQC migration timelines across U.K., EU, and U.S.
		cybersecurity frameworks~\cite{NCSCPQCRoadmap2025,
			EUPQCRoadmap2025,CNSA20}.}
	\label{fig:pqc_migration_roadmaps}
\end{figure}

The urgency of this transition is increasingly reflected in national and regional migration strategies. As summarized in Fig.~\ref{fig:pqc_migration_roadmaps}, the U.K. National Cyber Security Centre (NCSC) migration roadmap, the European Union (EU) coordinated implementation roadmap for the transition to PQC, and the U.S. National Security Agency (NSA) Commercial National Security Algorithm Suite 2.0 (CNSA~2.0) framework define phased milestones for the transition to quantum-safe cryptography through 2035~\cite{NCSCPQCRoadmap2025,EUPQCRoadmap2025,CNSA20}.

Alongside these migration initiatives, the development of PQC
standards has advanced substantially since the U.S. National Institute
of Standards and Technology (NIST) launched its post-quantum
cryptography standardization process in 2016~\cite{NISTPQC2016}. A major milestone was
reached in 2024 with the finalization of ML-KEM for key encapsulation
and ML-DSA and SLH-DSA for digital signatures
~\cite{NISTFIPS203,NISTFIPS204,NISTFIPS205}. The availability of standardized post-quantum (PQ) primitives has increasingly
broadened the focus of quantum-resistant security beyond algorithm
selection and evaluation to include practical migration, integration,
and deployment. This broader focus is also reflected at the protocol
and network levels, where standardization activities are considering
how post-quantum mechanisms can be incorporated into existing security
protocols and communication infrastructures. For example, the IEEE
P1943 project addresses the integration of post-quantum mechanisms into
network-security protocols~\cite{IEEEP1943}.

\begin{figure*}[!t]
	\centering
	\includegraphics[width=0.85\textwidth]{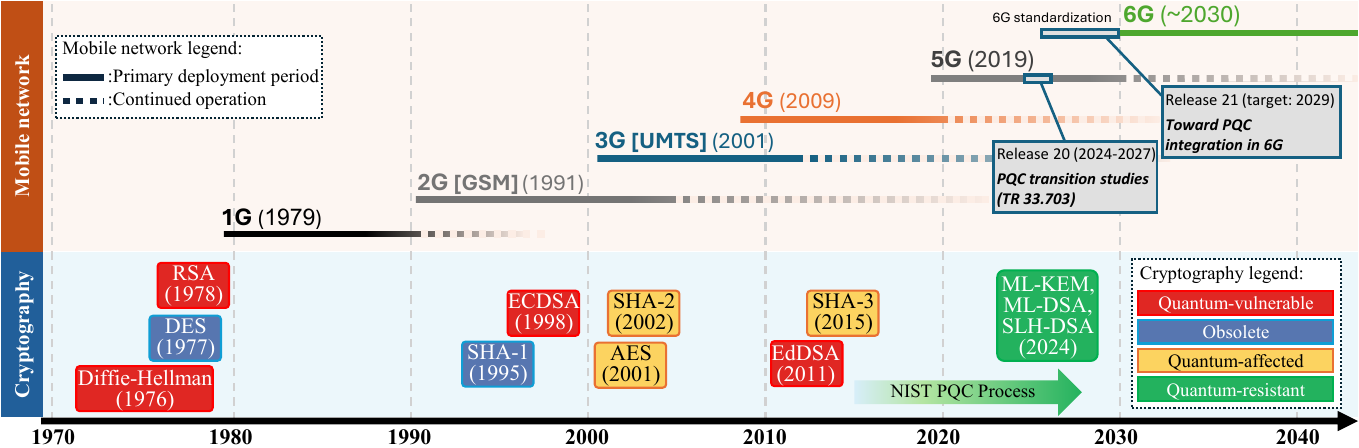}
	\vspace{-4pt}
	\caption{Evolution of cryptographic mechanisms and mobile network generations.}
	\vspace{-12pt}
	\label{fig:crypto_wireless_timeline}
\end{figure*}

These developments are occurring alongside the evolution of mobile
communications from 5G and 5G-Advanced toward 6G. As illustrated in
Fig.~\ref{fig:crypto_wireless_timeline}, cryptographic standards and
mobile-network generations have followed distinct development
timelines that are now increasingly overlapping. Within the Third Generation Partnership Project (3GPP), Release~20
continues the evolution of 5G-Advanced and includes PQC transition
studies through TR~33.703, while Release~21 marks the beginning of normative 6G work and is expected to incorporate quantum-resistant mechanisms~\cite{3GPPRel20,3GPPRel21-2,3GPPRel21,3GPPTR33703}.
This overlap is significant because the transition to quantum-resistant
security is taking place while future wireless architectures, protocols,
and radio capabilities are still being defined~\cite{3GPPRel21,3GPPTR33703}.
This timing creates an opportunity to adopt a \emph{security-by-design}
approach, in which quantum-safe mechanisms are integrated into future
network architectures from the outset rather than retrofitted after the
architecture has been established~\cite{ITUSecurityManual2024,Secure6G2024}.
Within this design perspective, wireless-channel characteristics and
physical-layer (PHY) resources can also be considered as part of the
broader integration of quantum-safe mechanisms into future wireless
systems.

For wireless systems, however, practical PQC deployment raises
challenges that extend beyond the security and computational complexity
of the cryptographic primitive itself. Post-quantum schemes may impose
substantial computational, memory, communication, and energy costs
~\cite{LiuEtAl2024PQC,FernandezCarames2020}. At the protocol level, larger public keys, ciphertexts, signatures,
and authentication messages can increase signaling overhead, bandwidth
demand, and transmission time. These effects are particularly important
in mobile networks, where quantum-safe mechanisms must be integrated
into existing procedures while preserving interoperability and service
continuity. Recent measurements on low-power wireless platforms, for
example, provide empirical evidence of these system-level costs,
showing that larger post-quantum protocol payloads can increase packet
fragmentation and prolong radio activity, thereby increasing
transmission energy
~\cite{LiuEtAl2026Energy}. Thus, the effective cost of PQC in a wireless
system depends not only on the cryptographic algorithm itself, but also
on the communication environment through which its keys, ciphertexts,
signatures, and protocol messages are exchanged. This observation extends the notion of PQC efficiency beyond cryptographic implementation alone.

Existing efforts have largely focused on reducing cryptographic cost through efficient arithmetic, memory optimization, software
optimization, hardware acceleration, parameter optimization, and
hardware-software co-design~\cite{LiuEtAl2024PQC,XieEtAl2024PQC,AlnaseriEtAl2025}. Such
techniques remain essential, but they largely optimize the
cryptographic implementation itself.

By contrast, wireless systems offer an additional class of resources
that conventional processor-centric optimization does not exploit.
These include channel-state information, stochastic channel variations
and noise, spatial degrees of freedom, and signal- and waveform-processing
capabilities, all of which can influence the construction and operation
of security mechanisms. Physical-layer security (PLS) has long
demonstrated that wireless-channel and physical-layer characteristics
can serve not only as communication conditions or constraints, but also
as active security resources~\cite{MukherjeeEtAl2014,MitevEtAl2023}.

Recent advances in artificial intelligence (AI)
provide an additional motivation for exploring complementary
security mechanisms. In July 2026, AI-assisted cryptanalysis
revealed a structural weakness in HAWK, a lattice-based
post-quantum signature candidate, leading to its withdrawal
from the NIST standardization process
~\cite{StraznickasWeis2026,NISTHAWK2026}.
More recent AI-assisted advances in the analysis of structured
lattice problems have further highlighted the importance of
continuously reassessing the hardness assumptions underlying
PQC, although they do not currently compromise standardized
PQC mechanisms~\cite{CIRG2026}.
These developments motivate the exploration of complementary
physical-layer security mechanisms and agile cryptographic
architectures that can reduce reliance on individual
cryptographic assumptions while improving system-level
efficiency and security resilience.

This leads to the central question considered in this survey:
\emph{can the wireless environment itself assist the efficient
	realization of post-quantum security?} The reviewed literature can be organized according to three principal roles of wireless resources in post-quantum security: channel measurements and channel-dependent context can guide the runtime adaptation of PQC
mechanisms; PLS mechanisms can provide complementary protection
alongside PQC; and physical-layer resources can
be integrated with post-quantum cryptographic processing or
participate directly in the construction of quantum-resistant
cryptographic mechanisms.

\subsection{Comparison with Related Work}
\label{subsec:related_work}

The existing survey literature most relevant to channel-assisted
efficient PQC spans three established research directions:
post-quantum security in communication networks, lightweight PQC for
resource-constrained systems, and physical-layer/cross-layer
security in which explicit PQC integration is generally not a primary
focus. More recently,
application-specific surveys and reviews have also begun to consider adaptive or
context-aware post-quantum mechanisms~\cite{AlMamunEtAl2026ITS}. Table~\ref{tab:related_surveys} compares representative surveys and
highlights the positioning of the present work relative to existing
surveys.

\begin{table*}[!htbp]
	\caption{Comparison of this survey with related surveys and reviews.}
	\label{tab:related_surveys}
	\vspace{-8pt}
	\centering
	\scriptsize
	\setlength{\tabcolsep}{2.8pt}
	\renewcommand{\arraystretch}{1.13}
	
	\begin{tabularx}{\textwidth}{
			@{}
			>{\raggedright\arraybackslash}m{3.55cm}
			>{\centering\arraybackslash}m{0.75cm}
			>{\centering\arraybackslash}m{1.35cm}
			>{\centering\arraybackslash}m{1.95cm}
			>{\centering\arraybackslash}m{1.95cm}
			>{\centering\arraybackslash}m{1.40cm}
			>{\raggedright\arraybackslash}X
			@{}
		}
		\toprule
		
		\textbf{Ref.} &
		\textbf{PQC} &
		\shortstack{\textbf{Efficiency }\\\textbf{Focus}} &
		\shortstack{\textbf{Channel/PHY}\\\textbf{Role}} &
		\shortstack{\textbf{Crypto--PLS}\\\textbf{Integration}} &
		\shortstack{\textbf{Adaptive}\\\textbf{PQC}} &
		\textbf{Primary Emphasis}
		\\
		
		\midrule
		
		
		Madhavapeddi \emph{et al.} (2025)
		\cite{MadhavapeddiEtAl2025}
		&
		\checkmark
		&
		--
		&
		--
		&
		--
		&
		--
		&
		PQC migration and integration in 5G
		\\
		
		\addlinespace[1pt]
		
		Turnip \emph{et al.} (2026)
		\cite{TurnipEtAl2025}
		&
		\checkmark
		&
		--
		&
		--
		&
		--
		&
		--
		&
		Hybrid post-quantum AKA for 6G
		\\
		
		\addlinespace[1pt]
		
		Chang and Khan (2026)
		\cite{ChangKhan2026}
		&
		\checkmark
		&
		--
		&
		--
		&
		--
		&
		--
		&
		PQC integration in internet, web, and cellular protocols
		\\
		
		\addlinespace[1pt]
		
		Zeydan \emph{et al.} (2025)
		\cite{ZeydanEtAl2025}
		&
		Partial
		&
		--
		&
		\checkmark
		&
		--
		&
		--
		&
		Quantum technologies and security for beyond-5G and 6G
		\\
		
		\addlinespace[1pt]
		
		
		Fernández-Caramés (2020)
		\cite{FernandezCarames2020}
		&
		\checkmark
		&
		\checkmark
		&
		--
		&
		--
		&
		--
		&
		PQC for constrained IoT
		\\
		
		\addlinespace[1pt]
		
		Karakaya and Ulu (2024)
		\cite{KarakayaUlu2024}
		&
		\checkmark
		&
		\checkmark
		&
		--
		&
		--
		&
		--
		&
		PQC for resource-constrained edge systems
		\\
		
		\addlinespace[1pt]
		
		Alomari and Kumar (2024)
		\cite{AlomariKumar2024}
		&
		\checkmark
		&
		Partial
		&
		--
		&
		--
		&
		--
		&
		Post-quantum threats and countermeasures for IoT
		\\
		
		\addlinespace[1pt]
		
		Almutairi and Sheldon (2025)
		\cite{Almutairi2025}
		&
		\checkmark
		&
		\checkmark
		&
		--
		&
		--
		&
		--
		&
		PQC resilience in lightweight IoT protocols
		\\
		
		\addlinespace[1pt]
		
		Adere \emph{et al.} (2026)
		\cite{AdereEtAl2026}
		&
		\checkmark
		&
		\checkmark
		&
		--
		&
		--
		&
		--
		&
		Post-quantum security for resource-constrained IoT
		\\
		
		\addlinespace[1pt]
		
		Liu \emph{et al.} (2024)
		\cite{LiuEtAl2024PQC}
		&
		\checkmark
		&
		\checkmark
		&
		--
		&
		--
		&
		--
		&
		PQC implementation and optimization
		\\
		
		\addlinespace[1pt]
		
		Xie \emph{et al.} (2024)
		\cite{XieEtAl2024PQC}
		&
		\checkmark
		&
		\checkmark
		&
		--
		&
		--
		&
		--
		&
		Hardware circuits and systems design for PQC
		\\
		
		\addlinespace[1pt]
		
		Alnaseri \emph{et al.} (2025)
		\cite{AlnaseriEtAl2025}
		&
		\checkmark
		&
		\checkmark
		&
		--
		&
		--
		&
		--
		&
		PQC complexity and optimization for embedded systems
		\\
		
		\addlinespace[1pt]
		
		Sakwa and Li (2026)
		\cite{SakwaEtAl2026}
		&
		\checkmark
		&
		\checkmark
		&
		--
		&
		--
		&
		--
		&
		PQC implementations and deployment challenges
		\\
		
		\addlinespace[1pt]
		
		
		Al Mamun \emph{et al.} (2026)
		\cite{AlMamunEtAl2026ITS}
		&
		\checkmark
		&
		\checkmark
		&
		Partial
		&
		--
		&
		Partial
		&
		Implementation-focused PQC for ITS and V2X
		\\
		
		\addlinespace[1pt]
		
		
		Mukherjee \emph{et al.} (2014)
		\cite{MukherjeeEtAl2014}
		&
		--
		&
		--
		&
		\checkmark
		&
		--
		&
		--
		&
		Physical-layer security in multiuser wireless networks
		\\
		
		\addlinespace[1pt]
		
		Wu \emph{et al.} (2018)
		\cite{WuEtAl2018PLS}
		&
		--
		&
		--
		&
		\checkmark
		&
		Partial
		&
		--
		&
		Physical-layer security techniques for 5G
		\\
		
		\addlinespace[1pt]
		
		Sánchez \emph{et al.} (2021)
		\cite{SanchezEtAl2021PLS}
		&
		--
		&
		--
		&
		\checkmark
		&
		Partial
		&
		--
		&
		Secrecy metrics and PLS for 5G
		\\
		
		\addlinespace[1pt]
		
		Mitev \emph{et al.} (2023)
		\cite{MitevEtAl2023}
		&
		--
		&
		--
		&
		\checkmark
		&
		\checkmark
		&
		--
		&
		PLS integration with cryptographic security for 6G
		\\
		
		\addlinespace[1pt]
		\midrule
		
		\textbf{This survey}
		&
		\checkmark
		&
		\checkmark
		&
		\checkmark
		&
		\checkmark
		&
		\checkmark
		&
		\textbf{Channel-assisted efficient PQC}
		\\
		
		\bottomrule
	\end{tabularx}
	
	\vspace{0pt}
	\begin{flushleft}
		\footnotesize
		\textit{Notation:} $\checkmark$ denotes substantial coverage,
		``Partial'' denotes limited or secondary coverage, and ``--'' indicates
		that the topic is not a primary focus.
	\end{flushleft}
	\vspace{-6pt}
\end{table*}

A growing body of survey literature has examined the migration and
integration of PQC into current and future communication
infrastructures. Madhavapeddi \emph{et al.}
~\cite{MadhavapeddiEtAl2025} review PQC migration and integration in 5G
networks, while Turnip \emph{et al.}~\cite{TurnipEtAl2025} extend this
perspective toward hybrid post-quantum authentication and key agreement (AKA)
for 6G. At a broader protocol level, Chang and
Khan~\cite{ChangKhan2026} examine PQC integration across internet, web,
and cellular protocols, emphasizing interoperability, protocol
adaptation, and deployment across heterogeneous environments. Zeydan
\emph{et al.}~\cite{ZeydanEtAl2025} provide a wider beyond-5G and 6G perspective
covering PQC alongside quantum communication, quantum computing, and
emerging physical-layer technologies. Collectively, these surveys
establish the importance of post-quantum migration, interoperability,
and network-level deployment. Their primary focus, however, remains on
incorporating post-quantum primitives into existing or evolving
architectures and protocols; the wireless channel and physical layer are
generally treated as part of the deployment environment rather than as
active resources or additional primitives that contribute to the
construction, integration, or adaptation of post-quantum security.

A second major body of work addresses lightweight PQC in \eqrevision{internet of things (IoT)}, embedded,
edge, and other resource-constrained devices. Fernández-Caramés
~\cite{FernandezCarames2020} provides an early comprehensive survey of
PQC for IoT, examining computational cost, memory footprint, and energy
consumption across constrained devices and edge platforms. Karakaya and
Ulu~\cite{KarakayaUlu2024} extend this perspective to edge-computing
security, while Alomari and Kumar~\cite{AlomariKumar2024} consider
post-quantum threats, countermeasures, and implementation limitations
across different IoT layers. Almutairi and
Sheldon~\cite{Almutairi2025} move closer to communication constraints by
examining CRYSTALS-Kyber with lightweight IoT protocols under lossy and
high-latency conditions, and Adere \emph{et al.}
~\cite{AdereEtAl2026} systematically review the suitability,
performance, scalability, and integration of PQC mechanisms in
resource-constrained IoT environments.

A related group of surveys focuses more directly on implementation
efficiency, covering software and hardware optimization, accelerator
architectures, memory and data-flow organization, hardware-software
co-design, and performance across CPUs, GPUs, FPGAs, and
microcontrollers
~\cite{LiuEtAl2024PQC,XieEtAl2024PQC,AlnaseriEtAl2025,SakwaEtAl2026}.
These studies treat computational cost, memory footprint, communication
overhead, latency, and energy consumption as key dimensions of
lightweight PQC. Their dominant approach, however, is to reduce
cryptographic cost through algorithmic, software, hardware, or
architecture-level optimization. Wireless communication conditions,
such as packet loss, channel quality, and transmission delay, are
typically treated as external factors affecting PQC performance rather
than as resources that actively contribute to its design or operation.

More recently, Al Mamun \emph{et al.}~\cite{AlMamunEtAl2026ITS} review implementation-oriented PQC for
intelligent transportation systems (ITS) and vehicle-to-everything
(V2X) environments and also discuss emerging adaptive and context-aware
cryptographic approaches. This represents an important step toward
adaptive PQC; however, adaptation remains a secondary component of a
broader application-specific review rather than a systematically
synthesized research direction across wireless networks.

PLS approaches the problem from a different
direction by treating characteristics of the wireless medium and radio
interface as security resources. Mukherjee \emph{et al.}
~\cite{MukherjeeEtAl2014} survey the foundations of PLS in multiuser
wireless networks, while Wu \emph{et al.}~\cite{WuEtAl2018PLS} and
Sánchez \emph{et al.}~\cite{SanchezEtAl2021PLS} extend this perspective
to 5G through physical-layer protection mechanisms, enabling radio
technologies, and secrecy metrics. Mitev \emph{et al.}
~\cite{MitevEtAl2023} move further toward cross-layer security by
examining how PLS and cryptographic protection can operate as
complementary components in 6G systems. This literature establishes the wireless channel and physical layer as
active security resources, but in these surveys the cryptographic
mechanisms considered remain predominantly conventional, and explicit
PQC-PLS integration is not systematically addressed.

Taken together, existing surveys provide extensive coverage of PQC
migration and network integration, implementation-oriented lightweight
PQC, and physical-layer/cross-layer wireless security, while the latter
has predominantly focused on conventional cryptographic mechanisms
rather than explicit PQC integration. Adaptive and context-aware
post-quantum mechanisms have also begun to receive attention in
application-specific review literature~\cite{AlMamunEtAl2026ITS}. Although a
growing body of primary research has begun to explore the intersections
of PQC, wireless-channel information, PLS, and physical-layer resources,
existing surveys have not yet systematically synthesized these
developments within a unified framework. In particular, a systematic understanding is still lacking of how
channel measurements and operating context can enable adaptive PQC,
how PLS mechanisms can complement post-quantum protection, and how
physical-layer resources can participate directly in post-quantum
security. A unified assessment is also needed of how these approaches
affect computational cost, memory footprint, communication overhead,
latency, energy consumption, security assumptions, and deployment
requirements.

\begin{figure*}[!t]
	\centering
	\includegraphics[width=0.98\textwidth]{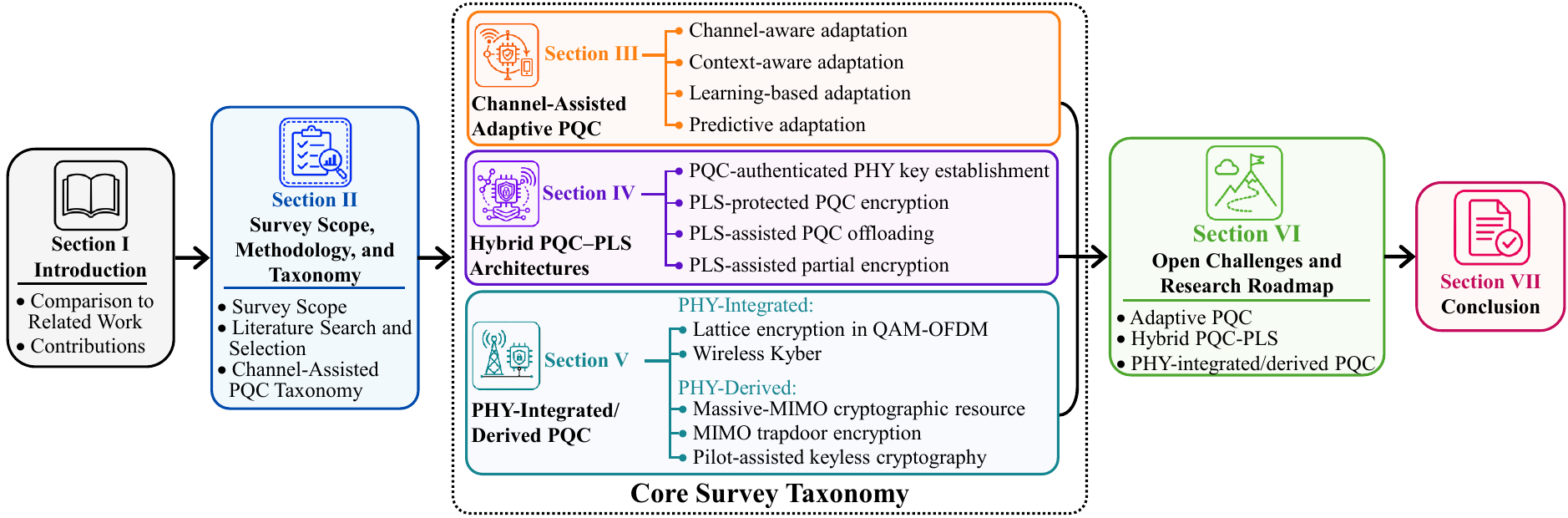}
	\vspace{-10pt}
	\caption{Organization of this survey.}
	\vspace{-12pt}
	\label{fig:survey_organization}
\end{figure*}

\subsection{Contributions of the Survey}

Motivated by this gap, this survey develops a unified perspective on
\emph{channel-assisted efficient PQC} in wireless networks. Rather
than treating PQC efficiency solely as an implementation-level
property of the cryptographic primitive, we consider system-level
efficiency in terms of computational cost, memory footprint,
communication overhead, latency, and energy consumption. The main contributions are summarized
as follows:

\begin{itemize}
	
	\item We conduct a systematic literature review to identify and
	synthesize studies on post-quantum security in which wireless channel
	information, physical-layer resources, PLS mechanisms, or
	channel-dependent context play an explicit role, providing a
	consolidated view of this emerging body of work.
	
	\item We establish the scope and introduce a structured taxonomy of
	\emph{channel-assisted efficient PQC}, organizing existing approaches
	according to the role of wireless channel information, physical-layer
	resources, PLS mechanisms, and channel-dependent context into three
	broad categories: channel-assisted adaptive PQC, hybrid PQC-PLS
	architectures, and PHY-integrated/\phyrevision{derived} PQC.
	
	\item We systematically examine how wireless channel information,
	physical-layer processing, and PLS mechanisms are exploited across
	these categories and assess their implications for computational cost,
	memory footprint, communication overhead, latency, and energy
	consumption.
	
	\item We identify and synthesize key open challenges in security
	validation, cross-layer integration, standard-preserving design,
	trustworthy adaptation, and practical deployment, and develop a
	research roadmap toward secure, efficient, and deployable
	quantum-safe wireless architectures.
	
\end{itemize}

\subsection{Organization of the Survey}

The remainder of this survey is organized as illustrated in
Fig.~\ref{fig:survey_organization}.
Section~\ref{sec:survey_methodology} defines the survey scope and
boundaries, summarizes the literature-search and study-selection
process, and introduces the taxonomy of channel-assisted efficient PQC.
Section~\ref{sec:adaptive_pqc} reviews channel-assisted adaptive PQC
approaches, followed by hybrid PQC-PLS security architectures in
Section~\ref{sec:hybrid_pqc_pls}.
Section~\ref{sec:phy_integrated_native_pqc} then examines
PHY-integrated/\phyrevision{derived} PQC. 
Section~\ref{sec:challenges} synthesizes the remaining technical
challenges and research directions, and
Section~\ref{sec:conclusion} concludes the survey.

%

\section{Survey Scope, Methodology, and Taxonomy}
\label{sec:survey_methodology}

This section defines the scope and boundaries of the survey, summarizes
the literature search and study-selection process, and introduces the
taxonomy used to organize the reviewed approaches.

\subsection{Survey Scope and Literature Search}
\label{subsec:scope_positioning}

This survey focuses on approaches that explicitly exploit
wireless channel information, physical-layer processing, PLS
mechanisms, or channel-dependent context to support the construction,
integration, workload reduction, or adaptation of cryptography-based
post-quantum security.

Physical layer secret key generation is a closely related but
distinct research direction in which wireless channel reciprocity and
randomness are exploited to derive shared symmetric keys between
legitimate users
~\cite{Zhang2023ARSKE,Pan2024Optical,Yang2025RIS,Chen2025XLRIS}.
Although such schemes may contribute to quantum-resistant wireless
security, standalone channel-derived key generation falls outside the
scope of channel-assisted efficient PQC considered in this survey unless
it is explicitly integrated with a PQC primitive.

Similarly, standalone PLS mechanisms are outside the scope of this
survey, even when they provide information-theoretic security, unless
they are explicitly integrated with or contribute to a post-quantum
cryptographic mechanism or construction.

The survey also excludes studies in which wireless communication
serves only as a transport medium for PQC, as well as approaches based
purely on quantum key distribution (QKD) or quantum communication
~\cite{Diamanti2016QKD,Koudia2026QuantumCommunications}.

\begin{figure}[!t]
	\centering
	\includegraphics[width=1\columnwidth]{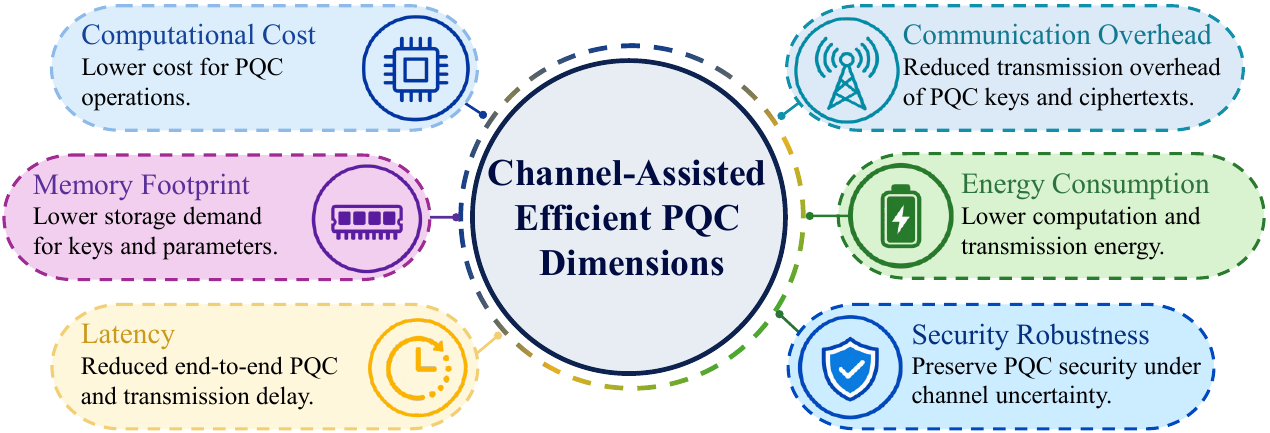}
	\vspace{-10pt}
	\caption{Key efficiency dimensions of channel-assisted post-quantum security.}
	\vspace{-10pt}
	\label{fig:lightweight_dimensions}
\end{figure}

Within this scope, efficiency is considered at the system level
in terms of computational cost, memory footprint, communication
overhead, latency, and energy consumption. These principal dimensions
of system-level efficiency are illustrated in
Fig.~\ref{fig:lightweight_dimensions}.

\begin{figure*}[t]
	\centering
	\includegraphics[width=0.9\textwidth]{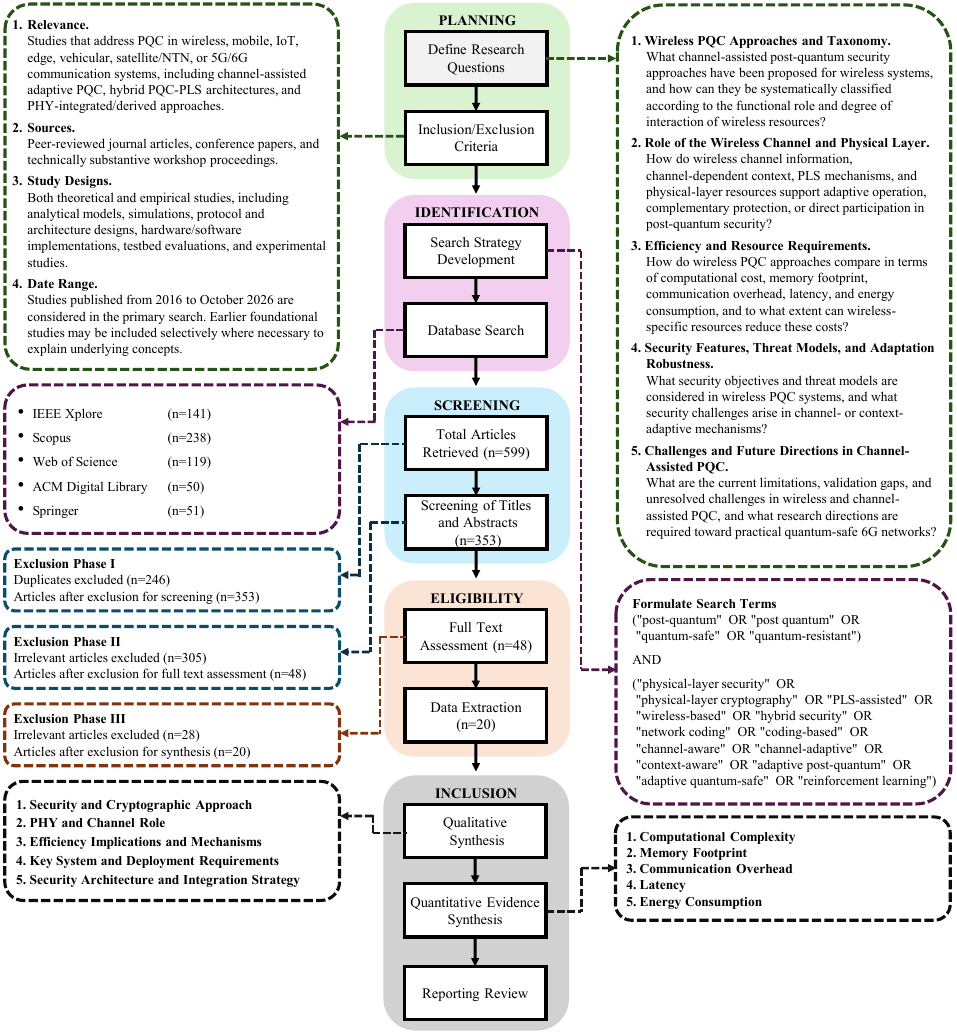}
	\vspace{-8pt}
	\caption{Methodology adopted for the systematic literature review.}
	\label{fig:slr_methodology}
\end{figure*}

Figure~\ref{fig:slr_methodology} summarizes the literature-search and
study-selection methodology adopted in this survey. The search covered
IEEE Xplore, Scopus, Web of Science, ACM Digital Library, and
SpringerLink for studies published between 2016 and October 2026, while
earlier foundational works were included selectively where required.
The review proceeded through planning, identification, screening,
eligibility, and inclusion, with the research questions, search terms,
selection criteria, database results, and study-selection flow detailed
in the figure.

Following study selection, the synthesis comprised three complementary components: classification, comparison, and cross-study analysis. First, the studies were classified
into channel-assisted adaptive PQC, hybrid PQC-PLS security
architectures, and PHY-integrated/\phyrevision{derived} PQC. Second, their key
characteristics were extracted and compared, including the cryptographic
or adaptation approach, PHY/channel role, efficiency implications,
system requirements, and reported performance evidence. Finally,
cross-study analysis was used to identify recurring limitations and
research gaps related to security validation, channel dependence,
cross-layer integration, implementation efficiency, and trustworthy
adaptation.

\subsection{Taxonomy of Channel-Assisted Efficient PQC}
\label{subsec:taxonomy}

\begin{figure*}[t]
	\centering
	\includegraphics[width=0.8\textwidth]{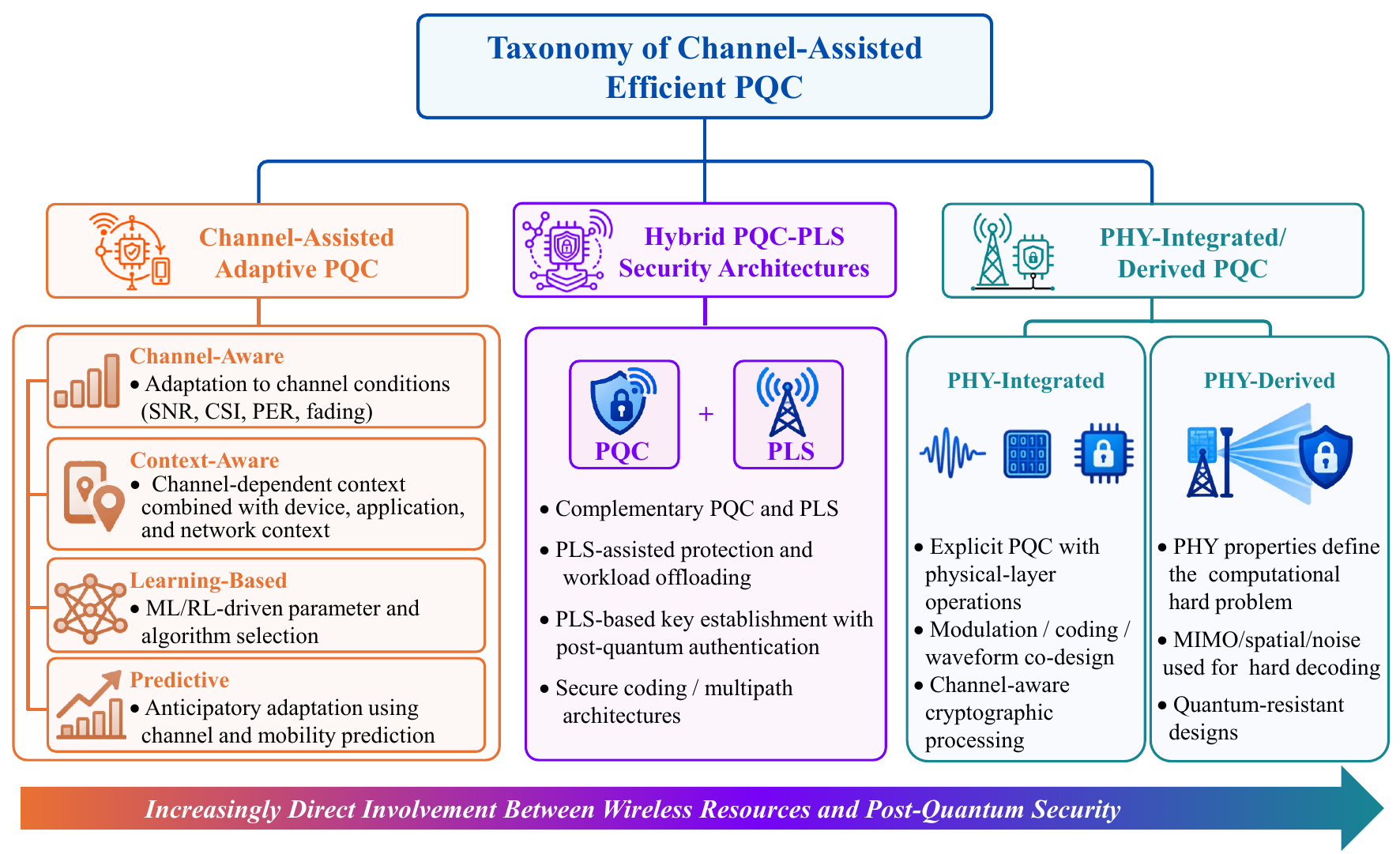}
	\vspace{-10pt}
	\caption{Taxonomy of channel-assisted efficient PQC approaches,
		ordered by increasingly direct interaction between wireless
		resources and post-quantum security.}
	\vspace{-10pt}
	\label{fig:taxonomy}
\end{figure*}

Figure~\ref{fig:taxonomy} presents the taxonomy adopted in this survey.
Rather than grouping studies by application domain or cryptographic
primitive, the classification is based on the functional role played
by wireless channel information, physical-layer resources, PLS
mechanisms, and channel-dependent context in post-quantum security.
The three categories reflect increasingly direct interaction between
wireless resources and post-quantum security, progressing from
channel-dependent adaptation, through complementary cross-layer
protection, to direct physical-layer participation.

\subsubsection{Channel-Assisted Adaptive PQC}

This category includes approaches in which wireless channel measurements
or channel-dependent context influence the runtime configuration of PQC
mechanisms. Adaptation may involve PQC profile selection, including the
choice of PQC algorithm, parameter set, security level, rekeying policy,
or hybrid operating mode, according to wireless channel conditions and,
where relevant, device resources, application requirements, mobility,
workload, or threat indicators.

According to the sophistication of the adaptation mechanism, the
reviewed approaches are further distinguished as channel-aware,
context-aware, learning-based, and predictive. Context-aware,
learning-based, and predictive approaches are included only when
channel information or channel conditions explicitly contribute to the
adaptation process. Frameworks that switch between post-quantum and
non-post-quantum mechanisms are treated as adaptive cryptographic
orchestration, while only the post-quantum configurations are considered
to provide post-quantum security.

\subsubsection{Hybrid PQC-PLS Architectures}

This category includes architectures that retain an explicit PQC
component while assigning a complementary or workload-reducing role to
physical-layer or communication-theoretic security mechanisms. The two
components perform distinct but coordinated security functions. Examples
include physical-layer key establishment authenticated by post-quantum
signatures, PLS-assisted offloading of computationally intensive PQC
operations, and secure coding or multipath mechanisms that reduce the
amount of information requiring PQC-based public-key encryption (PKE).

\subsubsection{PHY-Integrated and \phyrevision{PHY-Derived} PQC}

This category includes approaches in which
physical-layer resources play a direct role in the processing
of an explicit PQC mechanism or in the construction of a
quantum-resistant cryptographic mechanism. Unlike hybrid
PQC-PLS architectures, in which PLS provides a complementary
security function alongside a distinct PQC component, 
\emph{PHY-integrated} approaches integrate selected cryptographic
operations or algebraic objects with physical-layer functions
such as modulation, coding, waveform generation, or
channel-noise processing, while retaining an explicit
cryptographic construction.

\emph{\phyrevision{PHY-derived}} approaches involve a more
fundamental integration, in which channel-dependent
multiple-input multiple-output (MIMO) structure, spatial
processing, noise, or other physical-layer properties are
used to construct the quantum-resistant cryptographic
mechanism itself. Their security relies on computational
hardness assumptions, such as the hardness of lattice
decoding problems. These schemes do not necessarily
instantiate a standardized PQC primitive and are therefore
treated as \phyrevision{PHY-derived} quantum-resistant constructions.

Thus, PHY-integrated approaches incorporate
physical-layer resources into cryptographic processing,
whereas \phyrevision{PHY-derived} approaches exploit these resources as
fundamental elements of the cryptographic construction itself.

Overall, these three categories capture increasingly direct forms of
interaction between wireless communication and post-quantum security:
channel-dependent adaptation through channel-assisted adaptive PQC,
complementary cross-layer protection through hybrid PQC-PLS
architectures, and direct physical-layer participation through
PHY-integrated/\phyrevision{derived} PQC. The subsequent sections
examine these categories in the same order and compare their efficiency
implications, security assumptions, system requirements, and practical
limitations.

%

\providecommand{\eqrevision}[1]{#1}
\section{Channel-Assisted Adaptive PQC}
\label{sec:adaptive_pqc}

In this section, we examine channel-assisted adaptive PQC, which
represents the most indirect form of interaction between wireless
resources and post-quantum security among the categories considered
in this survey. Rather
than participating directly in the cryptographic construction,
wireless channel measurements and channel-dependent context are used
to guide the runtime configuration of PQC mechanisms. Depending on
channel quality, mobility, residual energy, computational load, data
sensitivity, or threat conditions, an adaptation controller may select
the cryptographic algorithm, security level, parameter set, rekeying
policy, or hybrid operating mode. Contextual indicators beyond the
channel are considered where they are combined with channel information
in the adaptation process. Table~\ref{tab:adaptive_pqc_comparison}
summarizes the representative approaches considered in this section.

\begin{table*}[!t]
\centering
\caption{Comparison of representative adaptive PQC approaches.}
\vspace{-8pt}
\label{tab:adaptive_pqc_comparison}
\begin{tabularx}{\textwidth}{
    >{\raggedright\arraybackslash}p{1.8cm}
>{\raggedright\arraybackslash}p{3.0cm}
>{\raggedright\arraybackslash\hsize=0.95\hsize}X
>{\raggedright\arraybackslash\hsize=0.95\hsize}X
>{\raggedright\arraybackslash\hsize=1.10\hsize}X}
\toprule
\textbf{Ref.} &
\textbf{Adaptation Approach} &
\textbf{Channel/Context Role} &
\textbf{Efficiency Implications} &
\textbf{Key System Requirements} \\
\midrule

El Bizri \emph{et al.} (2026)
\cite{ElBizriEtAl2026}
&
Channel-aware PQC profile selection
&
SNR, packet loss, and jitter determine link state and PQC profile
&
Reduces communication and energy overhead through channel-dependent profiles
&
Reliable link measurements; consistent profile selection at both endpoints
\\

\addlinespace[2pt]

Hayouni (2025)
\cite{Hayouni2025}
&
Context-aware rekeying and cryptographic-parameter adaptation
&
Link quality is combined with energy, workload, and threat level
&
Reduces unnecessary rekeying and extends network lifetime
&
Reliable context sensing; cluster-head coordination and parameter updates
\\

\addlinespace[2pt]

Ramagundam \emph{et al.} (2025)
\cite{RamagundamEtAl2025}
&
Fuzzy context-aware cryptographic-profile selection
&
Channel quality, energy, mobility, and data sensitivity determine the profile
&
Selects lower-cost profiles under resource-constrained conditions
&
Context sensing; calibrated fuzzy weights and decision thresholds
\\

\addlinespace[2pt]

Noetzold \emph{et al.} (2026)
\cite{NoetzoldEtAl2026}
&
RL-based adaptive cryptographic selection
&
Wireless-link conditions affect selection through network dynamics and feedback
&
Reduces the performance penalty of static PQC across heterogeneous devices
&
Telemetry; trained RL policy; resource and capability validation
\\

\addlinespace[2pt]

Sengupta \emph{et al.} (2026)
\cite{SenguptaEtAl2026}
&
Predictive multi-objective PQC adaptation
&
Predicted SNR/PER, mobility, and resource context guide PQC selection
&
Reduces latency and communication overhead through proactive adaptation
&
Accurate context prediction; secure and synchronized reconfiguration
\\

\bottomrule
\end{tabularx}
\end{table*}

\subsubsection{Channel-Aware PQC Adaptation}

At the most direct level of adaptation, instantaneous link-state
information can be used to adapt PQC overhead to current wireless
channel conditions. El Bizri \emph{et al.} proposed channel-adaptive
post-quantum non-terrestrial network (NTN) security (CA-PQNTN), a
runtime cryptographic-agility framework for satellite-IoT
communications~\cite{ElBizriEtAl2026}. CA-PQNTN uses wireless channel
measurements and data sensitivity to select an appropriate combination
of a key-encapsulation mechanism (KEM) and a signature algorithm.

The adaptation controller classifies the NTN link as either stable or
unstable using short-term measurements of signal-to-noise ratio (SNR), packet loss, and latency
jitter. It also distinguishes among control, high-sensitivity, and
standard traffic. The
algorithm-selection method is implemented using a predefined rule-based
decision matrix (lookup table) that maps each channel-state and
traffic-type pair to a cryptographic profile. For example,
high-sensitivity traffic uses ML-KEM-1024 with ML-DSA-87 over a stable
link and switches to ML-KEM-768 with ML-DSA-65 when the channel becomes
unstable. Standard traffic similarly switches from ML-KEM-768 with
ML-DSA-65 to the lower-overhead ML-KEM-512 and ML-DSA-44 profile.
Control traffic uses ML-KEM-512 with either ML-DSA-44 or SLH-DSA-128f,
depending on the channel state. Thus, all configurations selected in
the adaptive mode remain post-quantum, while their communication
overhead and nominal security level vary with the operating conditions.

The adaptive policy selects the cryptographic profile
according to the current channel state and traffic type. The
transmitter then uses the selected KEM for key establishment and signs
the payload with the selected signature algorithm. The receiver applies the same
decision policy to perform decapsulation and signature verification.
The framework was evaluated through Python simulations of a
$550$-km low Earth orbit (LEO) satellite-IoT link with time-varying SNR, packet loss,
and latency. Relative to a static configuration that always used
ML-KEM-1024 and ML-DSA-87, CA-PQNTN reduced the average cryptographic
overhead by approximately $26.6\%$ and total energy consumption by
$24.9\%$, while improving the packet-delivery ratio by approximately
$11.5\%$. The average latency remained nearly unchanged, and the
average nominal security level decreased from $256$ to approximately
$192$ bits.

From an efficiency perspective, CA-PQNTN avoids applying the
highest-overhead PQC profile uniformly across all packets and channel
conditions. Its energy savings arise primarily from reducing
cryptographic communication overhead and transmission cost over the
low-rate satellite link. Achieving these gains, however, depends on
reliable short-term measurements of SNR, packet loss, and latency
jitter, consistent channel-state classification at both endpoints, and
support for multiple PQC profiles and secure profile-selection
signaling.

\subsubsection{Context-Aware PQC Adaptation}

Building on channel-aware adaptation, context-aware PQC broadens the
decision basis by combining wireless channel conditions with device and operational conditions, including residual energy, workload, mobility, data
sensitivity, and threat level. This enables PQC deployment to be
adapted jointly to channel, resource, and security conditions,
particularly in resource-constrained wireless devices.


Hayouni proposed an adaptive security framework for wireless sensor
networks built around a context-aware key management system
(CAKMS)~\cite{Hayouni2025}. The framework uses link-quality
measurements, residual energy, estimated threat level, and node
workload to determine the rekeying frequency and cryptographic
parameters, thereby allowing wireless channel and resource conditions to
jointly influence PQC deployment.

The cryptographic layer employs FrodoKEM~\cite{FrodoKEM2020}, a
lattice-based post-quantum KEM, for key establishment and
PRESENT~\cite{Bogdanov2007PRESENT}, a classical lightweight symmetric
block cipher, for routine data protection. This division restricts the
more computationally expensive post-quantum operations primarily to
initialization and rekeying.

The operating context monitored by CAKMS is represented as
\begin{equation}
	\mathbf{C}_{\mathrm{CAKMS}}
	=
	\left[
	E_{\mathrm{res}},
	T_{\mathrm{est}},
	\mathrm{LQ},
	W
	\right],
	\label{eq:cakms_context}
\end{equation}
where $E_{\mathrm{res}}$ denotes residual energy,
$T_{\mathrm{est}}$ is the estimated threat level,
$\mathrm{LQ}$ denotes link quality derived from received signal strength indicator (RSSI) measurements and packet-delivery
ratio, and $W$ represents node workload. These quantities are combined into a linear dynamic security score:
\begin{equation}
	\begin{aligned}
		\mathrm{DS}
		={}&
		\alpha_1
		\left(
		1-\frac{E_{\mathrm{res}}}{E_{\max}}
		\right)
		+
		\alpha_2T_{\mathrm{est}}
		+
		\alpha_3
		\left(
		1-\mathrm{LQ}
		\right)
		+
		\alpha_4W,
	\end{aligned}
	\label{eq:cakms_security_score}
\end{equation}
where $E_{\max}$ is the full battery capacity and
$\alpha_1,\ldots,\alpha_4$ determine the contribution of the
individual context indicators. The resulting score $\mathrm{DS}$ controls the
rekeying interval $\tau$, lattice dimension $n$, and symmetric-key
length $k_{\mathrm{sym}}$ according to
\begin{equation}
	\begin{aligned}
		\tau
		&=
		\tau_{\mathrm{base}}
		e^{-\beta\mathrm{DS}},
		\\
		n
		&=
		n_{\mathrm{base}}
		+
		\gamma\mathrm{DS},
		\\
		k_{\mathrm{sym}}
		&=
		k_{\min}
		+
		\delta\mathrm{DS},
	\end{aligned}
	\label{eq:cakms_adaptation}
\end{equation}
where $\tau_{\mathrm{base}}$ and $n_{\mathrm{base}}$ denote the
baseline rekeying interval and lattice dimension, respectively,
while $k_{\min}$ is the minimum symmetric-key length. The parameters $\beta$, $\gamma$, and $\delta$ control the sensitivity
of $\tau$, $n$, and $k_{\mathrm{sym}}$, respectively, to the security
score.
In evaluations on ARM Cortex-M4-based sensor nodes under mixed-threat
conditions, the adaptive framework extended the average network
lifetime by $10\text{-}15\%$ relative to static security
configurations.

A related resource-aware implementation was presented by Holgado
\emph{et al.}~\cite{HolgadoEtAl2024}, who developed a context-aware
security prototype for constrained IoT nodes in which the active
cryptographic profile is selected according to network energy
consumption. The prototype switches among classical IEEE 802.15.4 network-level
security using \eqrevision{the advanced encryption standard (AES) with a 128-bit key (AES-128)}, classical AES-256 protection, and a
post-quantum Kyber-based KEM combined with AES-256. In the experimental deployment, the network used
the Kyber-AES-256 profile for $66.57\%$ of the
observation period while reverting to a lower-cost profile when the network energy consumption exceeded the
threshold for the post-quantum security level. Unlike CAKMS, however, the adaptation is
driven by resource context rather than wireless channel measurements.

Beyond parameter adaptation and resource-driven security switching,
Ramagundam \emph{et al.} considered direct cryptographic-profile
selection using a fuzzy-logic controller (FLC)
~\cite{RamagundamEtAl2025}. The operating context considered by the
FLC at time $t$ is represented as
\begin{equation}
	\mathbf{C}_{\mathrm{FLC}}(t)
	=
	\left[
	Q(t),
	E(t),
	M(t),
	S(t)
	\right],
	\label{eq:flc_context}
\end{equation}
where $Q(t)$ denotes normalized channel quality, represented by a
metric such as SNR or bit error rate (BER); $E(t)$ denotes the remaining energy,
$M(t)$ represents mobility, and $S(t)$ denotes data sensitivity.

The normalized context variables are combined into the fuzzy score
\begin{equation}
	\begin{aligned}
		\sigma(t)
		={}&
		w_Q\mu_Q\!\left(Q(t)\right)
		+
		w_E\mu_E\!\left(E(t)\right)
		\\
		&+
		w_M\mu_M\!\left(M(t)\right)
		+
		w_S\mu_S\!\left(S(t)\right),
	\end{aligned}
	\label{eq:flc_score}
\end{equation}
where $\mu_Q(\cdot)$, $\mu_E(\cdot)$, $\mu_M(\cdot)$, and
$\mu_S(\cdot)$ are fuzzy membership functions that map the
corresponding context variables to low, medium, and high regions.
The weights $w_Q$, $w_E$, $w_M$, and $w_S$ determine the
relative contribution of each context variable and satisfy
$w_Q+w_E+w_M+w_S=1$. The active cryptographic profile is then selected
according to
\begin{equation}
	e^{*}(t)
	=
	\begin{cases}
		e_{\mathrm{L}},
		& \sigma(t)<0.3,
		\\[2pt]
		e_{\mathrm{H}},
		& 0.3\leq\sigma(t)<0.6,
		\\[2pt]
		e_{\mathrm{Q}},
		& \sigma(t)\geq0.6,
	\end{cases}
	\label{eq:flc_crypto_selection}
\end{equation}
where $e_{\mathrm{L}}$, $e_{\mathrm{H}}$, and $e_{\mathrm{Q}}$
correspond to a classical symmetric-encryption profile
based on PRESENT, a profile combining AES-128 data encryption with
Dilithium-based authentication, and a post-quantum key-establishment
profile based on Kyber, respectively.
The score is periodically recomputed so that the selected profile can
change with the operating context.

The reported simulations show that the controller selects lower-cost cryptographic profiles when resources are constrained or data sensitivity is low. For example, low energy and low data
sensitivity led to the selection of PRESENT, with an encryption time
of $1.2$~ms and energy consumption of $0.5$~mJ. In contrast, high data
sensitivity and a stable channel resulted in the AES-128-Dilithium
profile, with an encryption time of $3.6$~ms and energy consumption of
$1.8$~mJ. Under high mobility and medium data sensitivity, the
controller selected Kyber, with corresponding values of $5.4$~ms and
$2.2$~mJ.

From an efficiency perspective, context-aware PQC extends
channel-driven adaptation by combining link quality with device
resources, mobility, workload, and security requirements to avoid the
uniform use of high-cost cryptographic configurations. CAKMS~\cite{Hayouni2025}
adapts cryptographic parameters, whereas the fuzzy-logic
framework~\cite{RamagundamEtAl2025} switches among cryptographic
profiles as the operating context changes. Channel conditions therefore remain an input to PQC adaptation aimed
at improving efficiency, but act as one component of a
broader context rather than as the sole adaptation trigger.
Realizing these benefits, however, requires reliable context sensing
and well-calibrated adaptation rules that become harder to design as
the decision space grows.

\subsubsection{Learning-Based PQC Adaptation}

The preceding context-aware approaches rely primarily on predefined
thresholds, scoring functions, or handcrafted decision rules, as
illustrated by the threshold-based cryptographic selection in
\eqref{eq:flc_crypto_selection}. As the number of contextual variables
and feasible cryptographic configurations grows, however, manually
specifying such mappings becomes increasingly difficult. Learning-based
adaptation instead derives cryptographic-selection policies from
observed system states and feedback.

Noetzold \emph{et al.} formulated adaptive cryptographic selection as
a reinforcement-learning (RL) problem in heterogeneous and
resource-constrained smart environments~\cite{NoetzoldEtAl2026}.
The framework learns to select cryptographic algorithms and their
parameters according to contextual information, resource status,
network performance, and policy constraints, including the effects of
changing wireless channel conditions.
The cryptographic-selection problem is formulated as a Markov decision
process (MDP). At each decision step, the state is represented as
\begin{equation}
	\mathbf{s}_t
	=
	\left[
	\mathbf{x}_t
	\parallel
	\mathbf{h}_t
	\parallel
	\mathbf{c}_t
	\right],
	\label{eq:rl_crypto_state}
\end{equation}
where \eqrevision{$\parallel$ denotes concatenation and} $\mathbf{x}_t$ contains instantaneous context features such as
risk score, confidence level, payload size, latency budget, and CPU
load; $\mathbf{h}_t$ summarizes historical latency, failure rates, and
trust; and $\mathbf{c}_t$ contains policy and resource constraints,
including minimum key sizes, energy and latency budgets, and
quantum-resistance requirements. The corresponding action is
\begin{equation}
	a_t
	=
	\left(
	k_t,
	\boldsymbol{\theta}_{k_t}
	\right),
	\label{eq:rl_crypto_action}
\end{equation}
where $k_t$ selects the cryptographic algorithm family and
$\boldsymbol{\theta}_{k_t}$ specifies algorithm-dependent parameters
such as key size, key lifetime, and operating mode.
Wireless channel conditions are reflected in the MDP through network
dynamics and feedback, including link degradation, packet loss, jitter,
and negotiation outcomes.
The reward balances security against latency, resource consumption,
compliance violations, and failures as:
\begin{equation}
	r_t
	=
	w_{\mathrm{sec}}S_t
	-
	w_{\mathrm{lat}}L_t
	-
	w_{\mathrm{cost}}C_t
	-
	w_{\mathrm{comp}}V_t
	-
	w_{\mathrm{fail}}F_t,
	\label{eq:rl_crypto_reward}
\end{equation}
where $S_t\in[0,1]$ measures the security outcome quality, including authentication success, integrity, and
confidentiality, $L_t$ denotes observed end-to-end latency,
$C_t$ captures computational and energy cost,
$V_t$ quantifies violations of mandatory policy and
compliance constraints, such as minimum key-size, allowed-algorithm,
and quantum-resistance requirements, and $F_t$ penalizes negotiation or execution failures,
such as unsupported cryptographic configurations or unsuccessful
cryptographic execution. The non-negative weights control the
trade-off between security and operational efficiency.

The hardware evaluation compares the RL-adaptive strategy with static
PQC configurations. As computing resources become more constrained,
the performance penalty of static PQC becomes more pronounced, while
adaptive selection retains a measurable advantage. On the Raspberry
Pi~4, latency decreases from approximately $140$ to $120$~ms and
throughput increases from about $140$ to $150$~Mbps; on the more
resource-constrained ESP32-S3, latency decreases from approximately
$400$ to $350$~ms, while throughput increases from about $15$ to
$20$~Mbps.

From an efficiency perspective, the key distinction is that the
framework learns when higher-cost cryptographic configurations are
needed rather than relying on fixed selection rules. Wireless channel
conditions contribute to this adaptation through network feedback,
while device capabilities and resource constraints further guide
cryptographic selection. This can reduce the performance penalty of
static PQC, although it introduces additional overhead for learning,
monitoring, and adaptation.

\subsubsection{Predictive PQC Adaptation}

Learning-based adaptation can improve cryptographic decisions using
observed context and past feedback, but highly dynamic wireless
environments may change before a reactive decision takes effect. A
further step is therefore to anticipate short-term variations in
channel, mobility, and resource conditions and adapt the cryptographic
configuration proactively.

Sengupta \emph{et al.} proposed the context-aware adaptive PQC
(CAAP) framework for predictive cryptographic adaptation in
latency-sensitive vehicular communications~\cite{SenguptaEtAl2026}.
CAAP combines short-term prediction of channel and mobility conditions
with multi-objective PQC selection and secure reconfiguration.

In the first two stages, CAAP monitors channel, mobility, workload, and
message-related context and predicts their short-term evolution. \eqrevision{The context vector includes the packet error rate (PER) and is given by}
\begin{equation}
	\mathbf{X}_t
	=
	\left(
	\mathrm{SNR},
	\mathrm{PER},
	v_s,
	v_a,
	\tau_c,
	u,
	\mathrm{CPU}_{\mathrm{load}}
	\right),
	\label{eq:caap_context}
\end{equation}
where $v_s$ and $v_a$
\eqrevision{denote vehicle speed and acceleration, respectively}, $\tau_c$ denotes the expected duration for which the
wireless link remains reliable before a significant channel or topology
change, $u\in\{u_s,u_c,u_t\}$ denotes the urgency
weight associated with safety, control, and telemetry messages,
respectively, and $\mathrm{CPU}_{\mathrm{load}}$ denotes the current
processor load and reflects the available computational capacity. The context vector is refreshed from newly sensed
measurements every $20$-$50$~ms, while lightweight filtering and
regression predict its evolution over a $100$-$200$~ms prediction
horizon, yielding $\widehat{\mathbf{X}}_{t+1}$.

In the third stage, the predicted context is supplied to the adaptive
predictive multi-objective evolutionary algorithm (APMOEA), which
selects a PQC configuration by balancing latency, computational cost,
communication overhead, and cryptographic strength. The selection is
formulated as
\begin{equation}
	a_t
	=
	\operatorname*{\eqrevision{arg\,min}}_{a\in\mathcal{A}} L_t(a),
	\label{eq:caap_selection}
\end{equation}
where \eqrevision{$\mathcal{A}$ denotes the set of feasible PQC configurations, $a$ is a candidate configuration,} and $L_t(a)$ is its
context-dependent cost, given by
\begin{equation}
	\begin{aligned}
		L_t(a)
		={}&
		w_1 T_{\mathrm{lat}}(a,\mathbf{X}_t)
		+
		w_2 C_{\mathrm{comp}}(a,\mathbf{X}_t)
		\\
		&+
		w_3 S_{\mathrm{comm}}(a)
		-
		w_4 \sigma_{\mathrm{sec}}(a).
	\end{aligned}
	\label{eq:caap_fitness}
\end{equation}
Here, $T_{\mathrm{lat}}$ denotes end-to-end
cryptographic latency, $C_{\mathrm{comp}}$ denotes computational cost
measured in CPU cycles, $S_{\mathrm{comm}}$ captures key and payload-size
overhead, and $\sigma_{\mathrm{sec}}$ denotes cryptographic strength in
bits of security. The weights
$w_1,\ldots,w_4$ determine the relative importance of these objectives
according to the predicted operating context. Reinforcement-learning
feedback further adjusts the optimization weights and mutation rate to
reduce excessive switching between PQC configurations.
In the fourth stage, the system switches securely to the selected PQC configuration using an authenticated transition protocol. Each update
carries a monotonically increasing version identifier, a context hash,
and a fresh nonce, while signed acknowledgments and monotonic version
checks prevent replay, downgrade, rollback, and endpoint
desynchronization.

\eqrevision{The simulation of urban mobility (SUMO) platform underlies the Luxembourg SUMO Traffic (LuST) scenario. Using mobility traces from LuST,}
weather data from the ERA5 atmospheric reanalysis, and New Radio V2X
(NR-V2X) channel models, CAAP with APMOEA and RL achieves an end-to-end
latency of $7.2$~ms, compared with $8.7$-$17.4$~ms across the evaluated
static PQC configurations. This end-to-end latency
accounts for cryptographic processing and network delay; the adaptive
optimization is evaluated separately, with APMOEA reported to complete
in under $1$~ms on automotive-grade CPUs, while the runtime contribution
of the RL component is not isolated. Overall, the framework reports
reductions of up to $27\%$ in end-to-end latency and $65\%$ in
communication overhead, while RL feedback reduces the switching
frequency from $14.2$ to $4.3$ changes per minute.

From the perspective of channel-assisted efficient PQC, CAAP extends
reactive adaptation by predicting short-term SNR, PER, mobility, and
resource variations before selecting the cryptographic configuration.
This allows channel evolution to influence PQC selection proactively,
helping avoid a fixed high-overhead configuration across rapidly
changing vehicular conditions. The reported reductions in latency and
communication overhead demonstrate the potential of this predictive
adaptation, although the gains arise from the joint use of channel,
mobility, and resource context rather than from channel prediction
alone. Realizing these benefits also depends on accurate short-term
prediction and secure, synchronized cryptographic reconfiguration.

%

\section{Hybrid PQC-PLS Security Architectures}
\label{sec:hybrid_pqc_pls}

Moving toward a more direct interaction between wireless resources and
post-quantum security, hybrid PQC-PLS architectures retain a distinct
PQC component while assigning a complementary or workload-reducing
security role to PLS mechanisms. PQC provides computational protection
against quantum-capable adversaries, whereas PLS exploits channel,
spatial, coding, or multipath resources to support key establishment,
enhance secrecy, protect offloaded cryptographic tasks, or reduce the
amount of data requiring post-quantum public-key protection.

The overall efficiency of these architectures depends on how the two security layers are coordinated to reduce post-quantum key-establishment operations, securely offload expensive PQC computations, or limit public-key encryption to selected coded streams.
Table~\ref{tab:hybrid_pqc_pls_comparison} compares the representative
architectures considered in this section.

\begin{table*}[htbp]
    \caption{Comparison of hybrid PQC--PLS
    security architectures.}
    \label{tab:hybrid_pqc_pls_comparison}
    \vspace{-8pt}
    \centering
    \scriptsize
    \setlength{\tabcolsep}{3pt}
    \renewcommand{\arraystretch}{1.18}
    \begin{tabularx}{\textwidth}{
        @{}
        >{\raggedright\arraybackslash}p{2.55cm}
        >{\raggedright\arraybackslash}p{3.15cm}
        >{\raggedright\arraybackslash}X
        >{\raggedright\arraybackslash}X
        >{\raggedright\arraybackslash}X
        @{}
    }
        \toprule
        \textbf{Ref.} &
        \textbf{Cryptographic Approach} &
        \textbf{PHY Role} &
        \textbf{Efficiency Implications} &
        \textbf{Key System Requirements}
        \\
        \midrule

        Qassim \emph{et al.} (2017)
        \cite{QassimEtAl2017}
        &
        SPHINCS-authenticated PHY key establishment
        &
        Reciprocal MIMO precoding conveys secret-key components
        &
        Avoids separate PQ key establishment
        &
        Channel reciprocity; accurate CSI/PMI; shared codebook
        \\

        \addlinespace[2pt]

     Rasheed and Mostafa (2025)
\cite{RasheedMostafa2025}
&
R-LWE-based quantum-resistant AKA
&
RIS-aware physical-layer authentication
&
Reduces re-authentication latency
&
RIS support; zero-knowledge and homomorphic operations
\\
        \addlinespace[2pt]
        Fang \emph{et al.} (2026)
        \cite{FangEtAl2026}
        &
        Lattice-based authenticated encryption with polar coding
        &
        Wiretap-channel coding provides complementary secrecy
        &
        Integrates authentication and encryption with PLS
        &
        Pre-shared key; compatible wiretap-channel parameters
        \\
        
        \addlinespace[2pt]

        Xu \emph{et al.} (2023)
        \cite{XuEtAl2023}
        &
Code-based post-quantum preamble encryption with nested hash access
&
        Hash-coded preambles mapped onto time--frequency resources
        &
        Quantum-safe URLLC initial access
        &
       Code-based decoding; additional time--frequency resources;
        hash-parameter optimization
        
        \\
        \addlinespace[2pt]

        Amiriara \emph{et al.} (2025)
        \cite{AmiriaraEtAl2025}
        &
        PLS-assisted PQC offloading
        &
        Wiretap coding and friendly jamming secure offloading
        &
        Moves costly PQC processing to the edge
        &
        Edge capacity; legitimate CSI; partial eavesdropper CSI
        \\

        \addlinespace[2pt]

        Cohen \emph{et al.} (2021)
        \cite{CohenEtAl2021}
        &
        HUNCC with partial PQ encryption
        &
        Multipath secure coding mixes source information
        &
        Only selected streams require PQ encryption
        &
        Multiple paths; secure coding; at least one encrypted path
        \\

        \addlinespace[2pt]

        D'Oliveira \emph{et al.} (2021)
        \cite{DOliveiraEtAl2021}
        &
        Low-latency HUNCC
        &
        Adaptive RLNC supports heterogeneous links
        &
        Improves throughput relative to McEliece encryption on all links
        &
        Heterogeneous paths; feedback and RLNC support
        \\

        \addlinespace[2pt]

        Cohen and D'Oliveira (2024)
        \cite{CohenDOliveira2024}
        &
        Broadcast HUNCC
        &
        Multipath coding supports different access permissions
        &
        Partial PQ encryption at near-capacity rates
        &
        Broadcast paths; permission-aware secure coding
        \\

        \addlinespace[2pt]

        Tarnopolsky and Cohen (2026)
        \cite{TarnopolskyCohen2026}
        &
        NU-HUNCC for non-uniform data
        &
        Secure coding follows almost-uniform source compression
        &
        Extends partial PQ encryption to non-uniform data
        &
        Multiple paths; shared seed; coordinated secure coding
        \\

        \bottomrule
    \end{tabularx}
    \vspace{-6pt}
\end{table*}

\subsubsection{Hybrid PQC-PHY Authentication and Key Establishment}

An early hybrid approach combines physical-layer key establishment
with post-quantum authentication. Qassim \emph{et al.} proposed
C-MOPRO, a cross-layer key-agreement mechanism for MIMO systems based
on the physical-layer MOPRO scheme~\cite{QassimEtAl2017}.
MOPRO uses channel reciprocity and precoding to exchange secret
information through precoding-matrix indices and rotation matrices.
C-MOPRO adds SPHINCS signatures to authenticate the physical-layer
signals exchanged during channel establishment, protecting the
exchange against man-in-the-middle (MitM) attacks.

C-MOPRO considers a time-division-duplex MIMO system with reciprocal
forward and reverse channels,
\begin{equation}
	\mathbf{H}_{AB}
	=
	\mathbf{H}_{BA}^{\eqrevision{\mathrm{T}}},
	\label{eq:cmopro_reciprocity}
\end{equation}
\eqrevision{where $(\cdot)^{\eqrevision{\mathrm{T}}}$ denotes transposition. The scheme} assumes a common codebook of precoding matrices and their
corresponding precoding-matrix indices (PMIs). Each endpoint generates
a secret bit string, applies channel coding, and maps groups of coded
bits to PMIs. The corresponding precoding matrices are then embedded
into rotated reference signals. For example, during the Bob-to-Alice
exchange, the rotation matrix is constructed as
\begin{equation}
	\mathbf{G}_{1,i}
	=
	\mathbf{U}_{B,i}^{*}
	\widehat{\mathbf{F}}_{B,i}^{\eqrevision{\mathrm{H}}},
	\label{eq:cmopro_rotation}
\end{equation}
where $\mathbf{U}_{B,i}$ is the left singular-vector
matrix obtained from the \eqrevision{singular value decomposition (SVD)} of Bob's estimated effective channel,
$(\cdot)^{*}$ denotes complex conjugation, and $(\cdot)^{\eqrevision{\mathrm{H}}}$ denotes
the Hermitian transpose. $\widehat{\mathbf{F}}_{B,i}$ is determined
by the PMI associated with Bob's coded secret bits. Alice observes the resulting effective
channel $\mathbf{H}_{BA,i}\mathbf{G}_{1,i}$ and estimates the
corresponding PMI, allowing Bob's secret to be reconstructed across
the sub-bands. The reverse exchange follows the same principle for
Alice's secret. SPHINCS signatures authenticate the rotated reference
signals to prevent MitM manipulation of the physical-layer exchange.

After the two constituent secrets are exchanged, Alice and Bob derive
the final shared key as
\begin{equation}
	K_{AB}
	=
	H\!\left(
	K_{\mathrm{Alice}}
	\parallel
	K_{\mathrm{Bob}}
	\right),
	\label{eq:cmopro_shared_key}
\end{equation}
where $H(\cdot)$ denotes a cryptographic hash function. This
construction protects the final shared key if an eavesdropper located
close to one legitimate endpoint recovers one constituent secret,
while SPHINCS authenticates the exchange by digitally
signing the rotated reference signals, enabling the receiver to detect
MitM modification.

The overhead analysis highlights the contribution of the physical
layer to reducing the cryptographic workload. Because secret-key
material is exchanged during MIMO channel establishment, C-MOPRO
requires only one hash operation at each endpoint to derive the final
shared key, rather than a separate public-key operation for key
agreement. The post-quantum computational overhead is therefore
concentrated primarily in SPHINCS signing and verification.
Communication overhead additionally depends on the number of
sub-bands and on the transmission of SPHINCS public keys and
signatures.

From an efficiency perspective, C-MOPRO shifts the key-establishment
function from public-key cryptography to the MIMO physical layer,
while retaining post-quantum signatures for authentication. The
wireless channel therefore directly assists the cryptographic protocol
by carrying the secret-key information through channel-dependent
precoding, reducing the public-key workload associated with key
agreement. SPHINCS signing, verification, and signaling nevertheless
remain significant sources of overhead. Realizing these benefits
requires channel reciprocity, accurate channel and PMI estimation, and
a common precoding codebook at the legitimate endpoints.

A more recent hybrid approach is EP-SeaAKA (enhanced
privacy-preserving quantum-resistant authentication and key agreement
for reconfigurable intelligent surface (RIS)-assisted 6G networks),
proposed by Rasheed and Mostafa~\cite{RasheedMostafa2025}. Unlike C-MOPRO, which shifts key
establishment to the MIMO physical layer, EP-SeaAKA retains a
quantum-resistant authentication and key agreement protocol based on
ring learning with errors (R-LWE) cryptography while incorporating RIS-aware physical-layer
authentication as a complementary security mechanism. The framework
also incorporates privacy-preserving mechanisms based on
zero-knowledge proofs and homomorphic encryption.

From an efficiency perspective, the physical-layer component primarily
supports efficient re-authentication rather than replacing the
post-quantum key-agreement operation. The reported evaluation shows a
$36\%$ reduction in re-authentication latency, while the additional
privacy and quantum-resistant mechanisms introduce an initialization
overhead of approximately $8.7\%$. EP-SeaAKA therefore illustrates a
different form of PQC-PHY integration in which programmable wireless
infrastructure complements post-quantum authentication and key
agreement, although its benefits depend on RIS availability and the
reliability of the associated physical-layer authentication mechanism.

\subsubsection{Joint PQC-PLS Protection of Wireless Transmission and Access}

Unlike hybrid PQC-PLS approaches such as C-MOPRO, 
which assign distinct security functions to PQC 
and PLS, joint PQC-PLS approaches integrate both 
mechanisms to provide complementary protection 
for a common communication process, such as 
payload transmission or wireless access signaling.

Fang \emph{et al.} proposed a joint authentication-encryption
framework for 6G communications~\cite{FangEtAl2026},
combining a lattice-based authenticated-encryption algorithm,
denoted LGS, with secure polar coding over a wiretap channel.
While LGS ensures message confidentiality, integrity, and
authentication, secure polar coding provides an additional
layer of confidentiality against wireless eavesdropping.

The physical-layer component is modeled as a binary symmetric wiretap
channel with a legitimate channel $W$ and an eavesdropper channel
$\widetilde{W}$. Secure polar coding partitions the resulting polarized
subchannels according to their reliability for the legitimate receiver
and the eavesdropper. In particular, the reliable subchannels of the
main channel are characterized by
\begin{equation}
	\mathcal{G}_{n}(W,\beta)
	=
	\left\{
	i\in[1:n]:
	Z(W_i)<2^{-n^{\beta}}
	\right\},
	\label{eq:lgs_good_channels}
\end{equation}
where $n$ is the polar code block length,
$\beta\in(0,1/2)$ is the polarization parameter,
and $Z(W_i)$ denotes the Bhattacharyya parameter
of the $i$th polarized subchannel. Information, random bits, and fixed bits are then
assigned to different polarized subchannels so that the legitimate
receiver can decode the transmission while limiting the information
available to the eavesdropper.

At the cryptographic layer, LGS replaces the conventional hash
component of the Galois/Counter mode with synthetic initialization
vector (GCM-SIV) construction with a module-lattice-based hash
function. For an input vector $\mathbf{x}$ over a polynomial ring,
the hash mapping is expressed as
\begin{equation}
	f_{\mathbf{A}}(\mathbf{x})
	=
	\mathbf{A}\mathbf{x}
	\bmod q,
	\label{eq:lgs_lattice_hash}
\end{equation}
where $\mathbf{A}$ is the matrix defining the lattice-based
hash function and $q$ is the modulus. The collision
resistance of the hash function is based on the hardness
of the module short integer solution (Module-SIS) problem.
This hash function operates independently of the wireless
channel and is incorporated into LGS for cryptographic
authentication within the authenticated-encryption procedure.

The cryptographic and physical-layer mechanisms are applied
sequentially. Given a pre-shared secret key $k$, Alice first
applies the authenticated-encryption algorithm $E_k$ to
a message $m$,
\begin{equation}
	(c,s)
	=
	E_k(m),
	\label{eq:lgs_ae}
\end{equation}
where $c$ and $s$ denote the ciphertext and authentication tag,
respectively. The pair $(c,s)$ is then encoded using the secure
polar encoding function $e_n$ and transmitted over the wiretap
channel. Unlike cryptographic encryption, secure polar coding
exploits the difference between the legitimate and eavesdropper
channels to limit information leakage. Bob applies the polar
decoding function $d_n$ to recover $(c^{*},s^{*})$, followed by
the authenticated-decryption algorithm $D_k$ to verify the
authentication tag and recover the original message if
verification succeeds. Thus, the two mechanisms provide
complementary computational and physical-layer protection
for the same message transmission.

The implementation demonstrates millisecond-level cryptographic
processing on an Intel Core i7-10870H CPU without dedicated hardware
acceleration. At the 128-bit security setting, authentication and
encryption require $1.04$~ms and verification and decryption require
$1.01$~ms, giving a total processing time of $2.05$~ms. Increasing the
cryptographic parameters raises the corresponding total processing
time to $4.08$ and $7.73$~ms for the two higher-security
configurations.

While Fang \emph{et al.}~\cite{FangEtAl2026} integrate PQC
and physical-layer mechanisms to protect payload transmission,
Xu \emph{et al.}~\cite{XuEtAl2023} apply a similar joint
protection approach to the two-step random-access procedure
in mission-critical IoT communications, where preamble
signaling must satisfy stringent ultra-reliable low-latency
communication (URLLC) requirements. The proposed
nested hash access (NHA) framework combines code-based post-quantum
encryption with physical-layer preamble coding and resource mapping.
Each randomized preamble is first represented as a binary sequence and
expanded using repetition coding. The resulting bit array is then
encrypted using a quasi-cyclic moderate-density parity-check
(QC-MDPC) code before being compressed into a hash value using \eqrevision{secure hash algorithm 2 (SHA-2)}.
The hash is subsequently mapped through Bloom-style nested hashing onto
time-frequency subcarriers for wireless transmission.

The two security components address different threats.
The QC-MDPC encryption layer protects preamble information
against quantum-capable eavesdroppers, whereas the physical-layer
NHA mechanism combines preamble randomization with structured
hash-based mapping across time-frequency resources to support
attack detection and resilient preamble recovery under
jamming, spoofing, and nulling attacks. Thus, PQC provides
computational confidentiality, while NHA enhances resilience
against active wireless attacks.

The design proposed by Xu \emph{et al.}~\cite{XuEtAl2023}
also exposes a direct security-reliability-latency
trade-off. The number of hash functions, repetition parameters,
and time-frequency resources are jointly constrained by the access
latency and target decoding error probability. The resulting framework
therefore illustrates a different form of PQC-PLS integration from
the payload-oriented architecture of Fang \emph{et al.}~\cite{FangEtAl2026}:
rather than using the physical layer merely as an additional secrecy
channel, the radio-resource structure itself participates in the
secure delivery and recovery of post-quantum-protected access information.

From an efficiency perspective, the two approaches illustrate
complementary ways in which physical-layer mechanisms can support
post-quantum protection without replacing the cryptographic primitive.
Fang \emph{et al.}~\cite{FangEtAl2026} integrate authentication
and encryption within a single post-quantum procedure and complement
it with secure polar coding, whereas Xu \emph{et al.}~\cite{XuEtAl2023}
combine QC-MDPC encryption with hash-based physical-layer access
protection under stringent URLLC constraints. Importantly, the latter does not provide an unconditional
reduction in system overhead. In fact, additional computation
and time-frequency resources are required to support coding,
hashing, attack detection, and reliable access.
Consequently, its efficiency implications arise primarily from the
cross-layer allocation and optimization of security functions rather
than from reducing the cost of the post-quantum primitive itself.

\subsubsection{PLS-Assisted PQC Offloading}

\begin{figure}[!t]
	\centering
	\includegraphics[width=0.8\columnwidth]
	{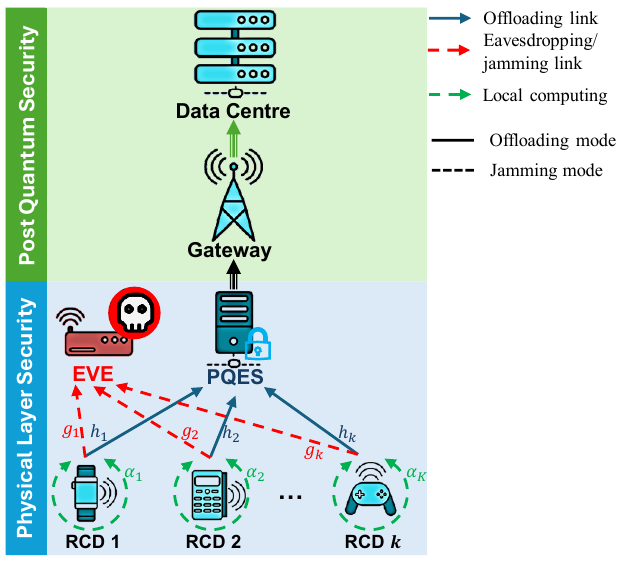}
	\vspace{-5pt}
	\caption{Cross-layer architecture for PLS-assisted PQC offloading.
		PLS protects the wireless link between the RCDs
		and the PQES, while the PQES executes the
		offloaded post-quantum cryptographic tasks and interfaces with the
		higher-layer data-center infrastructure
		\cite{AmiriaraEtAl2025}.}
	\vspace{-10pt}
	\label{fig:pls_assisted_pqc_offloading}
\end{figure}

A further hybrid architecture uses PLS to enable
the offloading of computationally intensive PQC operations from
resource-constrained devices to edge servers. Amiriara \emph{et al.}
proposed a PLS-assisted offloading framework for PQC-enabled IoT
networks~\cite{AmiriaraEtAl2025}. The system comprises multiple
resource-constrained devices (RCDs), a post-quantum edge server
(PQES), and \eqrevision{a potential eavesdropper (Eve)}. As illustrated in Fig.~\ref{fig:pls_assisted_pqc_offloading}, each RCD either performs its
cryptographic task locally or offloads it to the PQES. Offloading
devices employ wiretap coding to protect the transmitted data, whereas
non-offloading devices simultaneously act as friendly jammers by
transmitting artificial noise toward \eqrevision{Eve}.

\eqrevision{Let $\mathcal{K}=\{1,\ldots,K\}$ index the $K$ RCDs.} The offloading decision of the $k$th RCD is represented by
$\alpha_k\in\{0,1\}$, where $\alpha_k=1$ denotes offloading and
$\alpha_k=0$ denotes local PQC processing. If $d_k$ is the data size,
$c_k$ is the number of CPU cycles required per bit by the selected PQC
algorithm, $f_0$ is the local computing capacity, and $f_k$ is the
computing capacity allocated by the PQES, the total latency is
\begin{equation}
	T_k^{\mathrm{Tot}}
	=
	(1-\alpha_k)\frac{d_kc_k}{f_0}
	+
	\alpha_k
	\left(
	\frac{d_k}{B\,SR_k}
	+
	\frac{d_kc_k}{f_k}
	\right),
	\label{eq:pls_pqc_total_latency}
\end{equation}
where $B$ denotes the available bandwidth and $SR_k$ is the achievable
secrecy rate of the offloading link. Thus, offloading replaces the
device-side PQC computation time by wireless transmission and
edge-computation delays.

The physical layer directly determines whether such offloading is
secure and latency-efficient. Denoting the channel gains from the
$k$th RCD to the PQES and \eqrevision{Eve} by $h_k$ and $g_k$,
respectively, the worst-case secrecy rate is defined as
\begin{equation}
	SR_k
	=
	\left[
	R_k^{\mathrm{RCD}}
	-
	\max_{|\Delta g_k|\leq\epsilon}
	R_k^{\eqrevision{\mathrm{Eve}}}
	\right]^+,
	\label{eq:pls_pqc_secrecy_rate}
\end{equation}
where $R_k^{\mathrm{RCD}}$ and $R_k^{\eqrevision{\mathrm{Eve}}}$ denote
the achievable rates of the legitimate and eavesdropping
links, respectively, and $[x]^+=\max\{x,0\}$.
\eqrevision{Eve's} channel is modeled as
$g_k=\widetilde{g}_k+\Delta g_k$, where
$\widetilde{g}_k$ is the estimated channel gain,
$\Delta g_k$ is the channel estimation error,
and $\epsilon$ is the maximum magnitude of this error. The legitimate and eavesdropping rates depend
on the transmit powers and corresponding channel gains, so that both
the offloading transmissions and the artificial noise generated by
non-offloading devices affect $SR_k$. Consequently, wireless-channel
conditions enter the PQC offloading decision directly through the
secure transmission latency $d_k/(B\,SR_k)$.

The framework jointly optimizes the offloading decisions
$\boldsymbol{\alpha}$, RCD transmit powers $\mathbf{p}$, and PQES
computing-resource allocation $\mathbf{f}$ by solving
\begin{equation}
	\underset{\mathbf{p},\mathbf{f},\boldsymbol{\alpha}}
	{\operatorname{minimize}}
	\quad
	\sum_{k\in\mathcal{K}} T_k^{\mathrm{Tot}},
	\label{eq:pls_pqc_optimization}
\end{equation}
subject to device transmit-power and PQES computing-resource
constraints. An alternating-optimization procedure combined with
successive convex approximation is used to jointly determine the
offloading/jamming modes, transmit powers, and edge-computing
allocation.

Numerical evaluations under a 3GPP small-cell channel model show that
the joint PLS--PQC offloading design achieves the lowest latency
among the considered practical schemes across varying data sizes,
PQES computing capacities, and numbers of RCDs. For varying task
sizes, the constant-transmit-power baseline incurs approximately
$60\%$ higher latency, while uniform PQES resource allocation incurs
about $10\%$ higher latency than the joint design. Full local PQC
processing exhibits the highest latency. Moreover, the joint design
remains close to the ideal \eqrevision{benchmark without Eve} across the evaluated
settings, indicating that PLS can secure edge-domain PQC offloading
with only a small additional latency penalty.

From an efficiency perspective, the framework moves computationally
expensive PQC operations from RCDs to the
PQES, while PLS secures the wireless transfer required for offloading.
Channel conditions therefore influence not only transmission security
but also whether local or edge-based PQC processing is preferable.
Non-offloading devices further contribute to security through friendly
jamming rather than remaining idle. Practical realization of this framework, however, requires sufficient
edge-computing capacity, channel state information (CSI) for the legitimate links, partial
knowledge of the eavesdropper channels, and coordination of
offloading, power allocation, and friendly jamming.

\subsubsection{PLS-Assisted Partial PQC Encryption}

A different hybrid strategy reduces PQC
overhead by combining secure network coding with selective public-key
encryption. Cohen \emph{et al.} proposed the hybrid universal network-coding
cryptosystem (HUNCC), which combines individual-secrecy network coding
with public-key cryptography in multipath networks
~\cite{CohenEtAl2021}. Rather than encrypting every communication path,
HUNCC first mixes the source messages through an individually secure
linear code and then applies post-quantum encryption to only selected
coded streams.

\begin{figure}[!t]
	\centering
	\includegraphics[width=0.98\columnwidth]
	{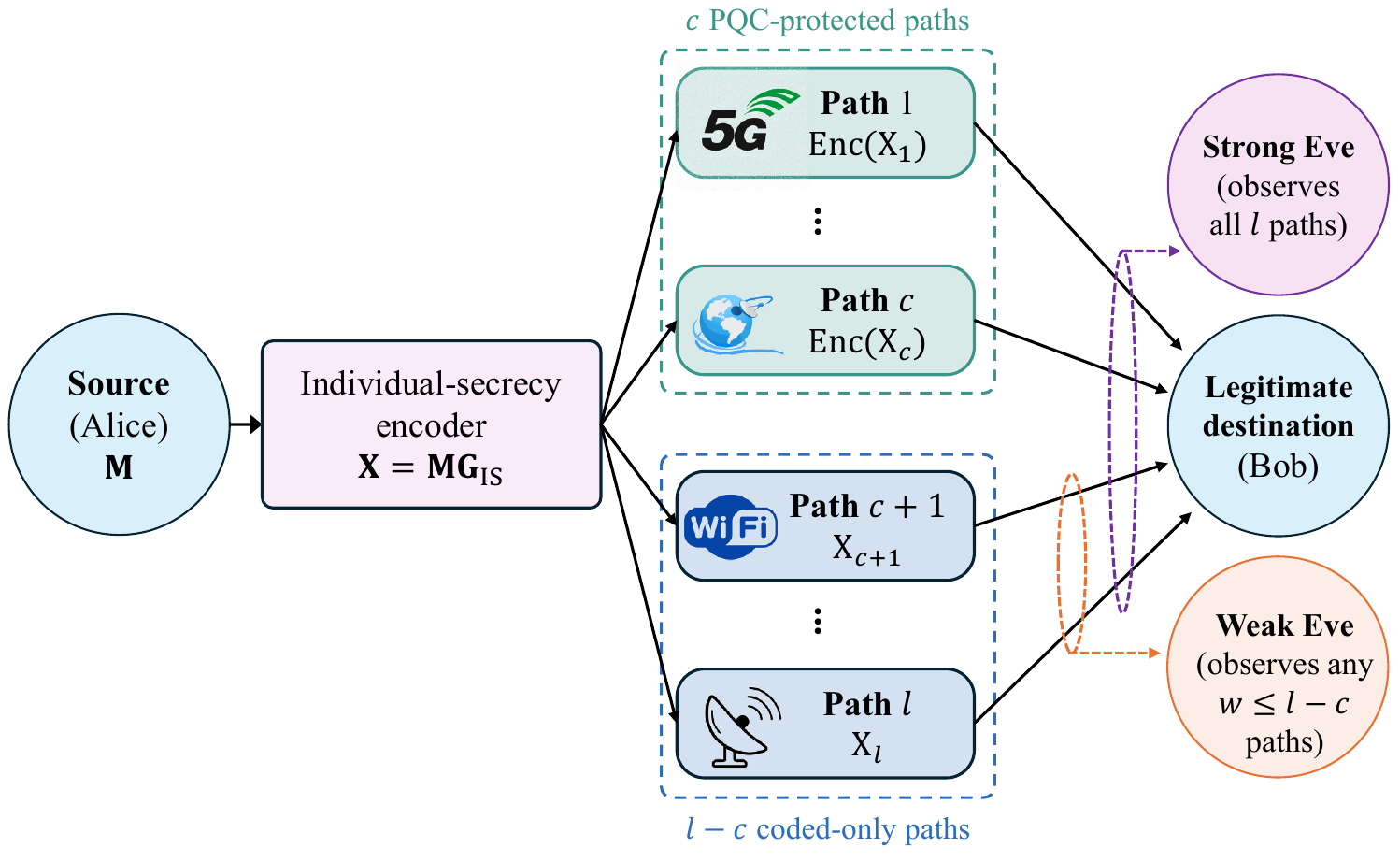}
	\vspace{-10pt}
	\caption{Conceptual architecture of HUNCC-based post-quantum-secure
		multipath transmission~\cite{CohenEtAl2021}.}
	\vspace{-10pt}
	\label{fig:huncc_multipath_architecture}
\end{figure}

As illustrated in Fig.~\ref{fig:huncc_multipath_architecture},
consider $\eqrevision{\ell}$ independent communication paths between Alice and Bob.
For a message vector $\mathbf{M}$, the individual-secrecy preprocessing
generates the coded vector
\begin{equation}
	\mathbf{X}
	=
	\mathbf{M}\mathbf{G}_{\mathrm{IS}},
	\label{eq:huncc_network_coding}
\end{equation}
where $\mathbf{G}_{\mathrm{IS}}$ is the generator matrix of the
individual-secrecy code. Bob can recover all source messages
by collecting the coded streams and inverting the coding
matrix. Although this mixing provides information-theoretic
individual secrecy against an eavesdropper observing a
sufficiently limited subset of the paths, it is insufficient
when the eavesdropper can access all paths, since the coding
matrix is public. To address this limitation, HUNCC applies
post-quantum encryption to selected coded streams, thereby
providing computational individual secrecy even against
an all-observing eavesdropper.

HUNCC then selects $c$ out of the $\eqrevision{\ell}$ paths for public-key encryption.
The transmitted information on path $i$ can be represented as
\begin{equation}
	Y_i
	=
	\begin{cases}
		\operatorname{Enc}(X_i,p_i),
		& 1\leq i\leq c,
		\\[2pt]
		X_i,
		& c<i\leq \eqrevision{\ell},
	\end{cases}
	\label{eq:huncc_partial_encryption}
\end{equation}
where $X_i$ denotes the $i$th coded stream of
$\mathbf{X}$, and $p_i$ is the public key used
on the $i$th encrypted path.
Thus, only $c$ coded streams incur public-key cryptographic overhead,
while the remaining $\eqrevision{\ell}-c$ streams are transmitted without public-key
encryption. For a weak eavesdropper observing only a subset of the
paths, the network-coding layer provides individual
information-theoretic secrecy. For a strong eavesdropper observing all
paths, the encrypted streams provide computational protection to the
original messages.

This division between secure network coding and public-key encryption
directly improves the communication efficiency. If the underlying public-key cryptosystem has information
rate $k_b/n_b$, where $k_b$ and $n_b$ denote the plaintext
and ciphertext block lengths in bits, respectively,
the overall HUNCC rate is
\begin{equation}
	R
	=
	\frac{
		c\,\dfrac{k_b}{n_b}
		+
		(\eqrevision{\ell}-c)
	}{\eqrevision{\ell}}.
	\label{eq:huncc_information_rate}
\end{equation}
Hence, for a fixed number of encrypted paths, $c$, the rate approaches
one as the number of available paths increases. Importantly, the
individual computational security remains close to the security level
of the underlying cryptosystem as long as at least one path is
encrypted.

As a representative example, with three communication paths and a
128-bit secure McEliece cryptosystem applied to only one path, HUNCC
provides approximately 128-bit individual computational security for
the transmitted messages while achieving a total information rate of
$0.91$. The study reports that post-quantum protection can extend
across the multipath transmission without applying public-key
encryption independently to every path.

Subsequent extensions broadened HUNCC to more practical network
settings. D'Oliveira \emph{et al.} proposed low-latency HUNCC
(LL-HUNCC) for noisy heterogeneous networks
~\cite{DOliveiraEtAl2021}. LL-HUNCC retains the partial post-quantum
encryption stage of HUNCC but adds a reliability stage based on
retransmission or adaptive random linear network coding (RLNC). In a
heterogeneous setting with one trusted satellite link and three
untrusted 5G links, only the satellite link is protected by McEliece.
This yields a normalized throughput of approximately $0.87$, compared
with about $0.51$ when McEliece is applied to all four links. When
combined with multipath adaptive RLNC, the resulting in-order delivery
delay remains close to that of the non-secure scheme.

Cohen and D'Oliveira further extended the same principle to broadcast
networks with multiple legitimate users and different access
permissions through B-HUNCC~\cite{CohenDOliveira2024}. In this setting,
public and confidential messages are jointly encoded using a broadcast
individual-secrecy code, after which only a small subset of the
resulting streams is protected by post-quantum encryption. The scheme
allows unrestricted users to recover both public and confidential
messages, while restricted users recover only the information
consistent with their access permissions. As in HUNCC, the
communication rate approaches the network capacity as the number of
paths increases while only a limited portion of the transmitted data
requires public-key encryption.

The original HUNCC formulation assumes uniformly distributed messages,
which may not hold for sensor measurements, files, and other
application data. Tarnopolsky and Cohen addressed this limitation
through NU-HUNCC, which extends the framework to non-uniform messages
in the finite-blocklength regime~\cite{TarnopolskyCohen2026}.
NU-HUNCC first applies a polar-code-based source encoder with a
sublinear shared uniform seed to transform the source into an almost
uniform representation, after which individual-secrecy coding and
partial post-quantum encryption are applied as in HUNCC. The shared
seed is also protected through the encrypted part of the transmission.
\eqrevision{Let $V$ denote a source symbol. In a} three-server storage example with $64$-KB files and source
entropy $H(V)=0.9$, NU-HUNCC achieves an overall data rate of $0.79$,
compared with $0.56$ when the compressed files are independently
protected using McEliece. With ten communication links, one encrypted
link, and $128$-KB messages, its rate reaches approximately $0.987$.

In terms of efficiency, the HUNCC family reduces PQC overhead
by combining information-theoretic coding with selective post-quantum
encryption. The coding layer spreads source information across
multiple paths, allowing only a subset of the resulting streams to
incur public-key encryption and ciphertext expansion. Subsequent
extensions show that this principle can be preserved under noisy
heterogeneous links, multiuser access constraints, and non-uniform
source distributions. Increasing multipath diversity further improves
this benefit, since the information rate can approach unity while the
number of PQC-protected paths remains fixed. The resulting
architectures, however, require coordinated secure coding across
multiple paths and at least one path capable of supporting the
underlying post-quantum public-key cryptosystem.

PLS-assisted offloading and HUNCC address different efficiency bottlenecks.
Offloading moves expensive cryptographic computation from constrained
devices to an edge server, whereas HUNCC reduces the number of coded
streams requiring public-key encryption.

%

\section{PHY-Integrated and \phyrevision{PHY-Derived} PQC}
\label{sec:phy_integrated_native_pqc}

At the most direct end of the taxonomy, PHY-integrated
and \phyrevision{PHY-derived} approaches incorporate the wireless physical layer
directly into the cryptographic processing
chain or security construction. In \emph{PHY-integrated PQC}, an explicit
post-quantum cryptographic construction is directly coordinated with
physical-layer operations such as modulation, coding, power allocation,
or waveform processing. \emph{\phyrevision{PHY-derived} PQC} involves a deeper
integration, in which channel-dependent MIMO structure, spatial
processing, noise, or related physical-layer properties are used to
construct quantum-resistant cryptographic mechanisms, often without
relying on a standardized PQC primitive.
Table~\ref{tab:phy_native_integrated_pqc} compares representative works
in both categories.

\begin{table*}[htbp]
	\caption{Comparison of PHY-integrated and \phyrevision{PHY-derived} PQC approaches.}
	\label{tab:phy_native_integrated_pqc}
	\vspace{-8pt}
	\centering
	\footnotesize
	\setlength{\tabcolsep}{3pt}
	\renewcommand{\arraystretch}{1.20}
	\renewcommand{\tabularxcolumn}[1]{m{#1}}
	
	\begin{tabularx}{\textwidth}{
			>{\centering\arraybackslash}m{0.70cm}
			>{\raggedright\arraybackslash}m{1.75cm}
			>{\raggedright\arraybackslash}m{3.1cm}
			>{\raggedright\arraybackslash}X
			>{\raggedright\arraybackslash}X
			>{\raggedright\arraybackslash}X}
		\toprule
		
		\textbf{Class} &
		\textbf{Ref.} &
		\textbf{Cryptographic Approach} &
		\textbf{PHY Role} &
		\textbf{Efficiency Implications} &
		\textbf{Key System Requirements} \\
		\midrule
		
		\multirow{5}{*}[3mm]{%
			\rotatebox[origin=c]{90}{\textit{PHY-Integrated}}}
		&
		Abdallah (2024) \cite{Abdallah2024}
		&
		Lattice-based PKE
		&
		Lattice encryption is applied to QAM symbols before the IFFT
		&
		Quadratic-complexity encryption/decryption (mainly based on matrix
		multiplication)
		&
		Large lattice dimensions; higher operating SNR
		\\
		
		&
		González de la Torre \emph{et al.} (2025)
		\cite{Gonzalez2025WKyber}
		&
		Kyber-KEM
		&
		Channel noise replaces locally generated MLWE errors
		&
		Fewer local error-sampling and RNG operations
		&
		SNR control; BCH coding overhead
		\\
		
		\midrule
		
		\multirow{7}{*}[1.5mm]{%
			\rotatebox[origin=c]{90}{\textit{\phyrevision{PHY-Derived}}}}
		&
		Dean and Goldsmith
		(2017, 2018)
		\cite{DeanGoldsmith2017,DeanGoldsmithCCA2018}
		&
		Lattice-based MIMO cryptography
		&
		CSI-based SVD precoding
		&
		No pre-shared secret-key storage or distribution; linear decoding complexity
		&
		Large antenna arrays; accurate CSI; suitable noise levels
		\\
		
		&
		Liu \emph{et al.} (2024) \cite{LiuGao2024}
		&
		Lattice-based MIMO public-key cryptography
		&
		CSI-based SVD precoding combined with a public lattice transformation
		&
		$\mathcal{O}(N^2)$ legitimate decoding
		&
		Large antenna arrays; accurate CSI; matrix-key storage and public-key distribution
		\\
		
		&
		Liu \emph{et al.} (2026) \cite{LiuKeyless2026}
		&
		Pilot-assisted keyless lattice-based MIMO cryptography
		&
		CSI-based SVD precoding and rank-deficient DFT pilots for CSI asymmetry
		&
		No explicit key storage or distribution; $\mathcal{O}(N)$ legitimate decoding
		&
		Large antenna arrays; accurate CSI; full-duplex multiuser pilots
		\\
		
		\bottomrule
	\end{tabularx}
\end{table*}

\subsection{PHY-Integrated PQC}
\label{subsec:direct_lattice_pqc_waveforms}

PHY-integrated approaches establish a direct interface
between an explicit PQC construction and physical-layer transmission
while preserving relevant cryptographic operations or algebraic objects
and coordinating their processing with modulation, channel coding,
power allocation, or waveform generation.
\eqrevision{The first approach encrypts quadrature amplitude modulation (QAM) symbols
	in an orthogonal frequency-division multiplexing (OFDM) system
	before the inverse fast Fourier transform (IFFT).} The second,
wireless Kyber (WKyber), adapts \eqrevision{the transmission} of Kyber coefficients
so that channel-induced errors can replace a subset of the module learning with errors (MLWE) error
terms that would otherwise be sampled locally.

\subsubsection{Embedding Lattice Encryption into the QAM-OFDM
	Processing Chain}

An early approach to the direct integration of lattice-based
cryptography into wireless waveforms was presented in
\cite{Abdallah2024}. Unlike conventional architectures, in which
cryptographic processing is applied to the input bit stream before
symbol mapping, this scheme inserts a public-key encryption operation
between QAM symbol mapping and OFDM modulation. The lattice
transformation therefore acts directly on a vector of QAM symbols,
rather than on binary data prior to modulation, thereby \eqrevision{incorporating}
cryptographic processing into the physical-layer waveform-generation
process.

Exploiting the non-uniqueness of lattice bases, the scheme assigns each
legitimate receiver two bases that generate the same high-dimensional
integer lattice: a nearly orthogonal basis $\mathbf{R}$ that serves as
a private key and a highly non-orthogonal basis $\mathbf{B}$ that
serves as a public key. The private basis enables efficient
closest-vector decoding, whereas solving the same problem using only
the public basis is intended to be computationally difficult in high
dimensions.

The input bits are first mapped to $M$-QAM symbols and arranged as
\begin{equation}
	\mathbf{S}
	=
	[S_0,S_1,\ldots,S_{N-1}]^{\eqrevision{\mathrm{T}}},    
	\label{eq:qam_vector}
\end{equation}
where $N$ represents both the lattice dimension and the number of OFDM
subcarriers. \eqrevision{Both $\mathbf{B}$ and $\mathbf{R}$ are $N\times N$ integer matrices.} The transmitter then encrypts the symbol vector according
to
\begin{equation}
	\mathbf{C}
	=
	\mathbf{B}\mathbf{S}+\mathbf{E},    
	\label{eq:lattice_encryption}
\end{equation}
where $\mathbf{E}\in\{-\sigma,+\sigma\}^{N}$ is a small random
perturbation vector \eqrevision{with entry magnitude $\sigma>0$.} The encrypted vector $\mathbf{C}$ is used directly
as the frequency-domain input to the OFDM modulator. It is then
transformed into the time domain through an IFFT, followed by
cyclic-prefix insertion and \eqrevision{radio frequency (RF)} transmission. At the receiver, \eqrevision{a fast Fourier transform (FFT)} is applied to obtain an estimate
$\widehat{\mathbf{C}}$ of the encrypted vector. The legitimate
receiver recovers the QAM symbols using its private basis
$\mathbf{R}$ and Babai-type rounding~\cite{Babai1986} as
\begin{equation}
	\widehat{\mathbf{S}}
	=
	\mathbf{B}^{-1}\mathbf{R}
	\left\lfloor
	\mathbf{R}^{-1}\widehat{\mathbf{C}}
	\right\rceil,
	\label{eq:lattice_rounding}
\end{equation}
where $\lfloor\cdot\rceil$ denotes component-wise rounding.
A sufficient condition for correct decoding in the absence of
channel noise is
\begin{equation}
	\left\|\mathbf{R}^{-1}\mathbf{E}\right\|_{\infty}
	<
	\frac{1}{2}.
	\label{eq:lattice_condition}
\end{equation}
Although Eve can similarly attempt decoding using the public
basis $\mathbf{B}$, its non-orthogonal structure may amplify
the decoding error. However, known vulnerabilities of the
underlying Goldreich-Goldwasser-Halevi (GGH) cryptosystem~\cite{Nguyen1999} raise concerns
regarding the claimed security guarantees.

The scheme was evaluated in MATLAB over an additive white Gaussian noise (AWGN) channel using lattice
dimensions ranging from $32$ to $512$ and different QAM orders. The
reported results demonstrated that the legitimate receiver could
recover the QAM constellation and the transmitted test image. However,
the SNR required for reliable decoding increased considerably with the
lattice dimension. Relative to conventional unencrypted OFDM, the
reported SNR penalty was approximately $7$~dB for $N=256$ and
$16$~dB for $N=512$. Moreover, the key-storage requirements and
matrix-processing complexity both scale as $\mathcal{O}(N^2)$ because
the public and private keys are represented by $N\times N$ bases.

This work provides an early example of direct waveform-level integration, since encryption is applied to the QAM-symbol vector before the IFFT and the lattice dimension is coupled to the number of OFDM subcarriers. It therefore establishes an architectural basis for subsequent channel-assisted PQC designs in which cryptographic, waveform, and channel parameters can be jointly adapted. However, its large key matrices, quadratic processing complexity, and substantial SNR penalty limit its suitability for resource-constrained wireless devices. Furthermore, the proposed construction is a custom lattice-based scheme rather than an implementation of a standardized PQC primitive.

\subsubsection{Wireless Kyber and Channel-Assisted Error Generation}

Moving closer to standardized PQC,
González de la Torre \emph{et al.} in~\cite{Gonzalez2025WKyber} proposed WKyber, a physical-layer adaptation of CRYSTALS-Kyber for
resource-constrained wireless devices. The
central idea is to use wireless-channel noise as a source of selected
MLWE error terms that would otherwise be
sampled locally in Kyber, thereby reducing reliance on local random number generation (RNG) for error sampling. In conventional Kyber, public-key polynomial coefficients
are serialized, whereas ciphertext coefficients are compressed and
serialized before being passed to the physical layer as ordinary bit
strings. The physical layer is therefore unaware of their algebraic
structure and is designed to suppress channel-induced errors. In
contrast, WKyber omits ciphertext compression, preserves the complete
coefficient representation during transmission, and employs a
coefficient-aware mechanism based on 4-QAM, \eqrevision{Bose--Chaudhuri--Hocquenghem (BCH)} coding, and unequal
transmit-power allocation. This allows different portions of each
coefficient to receive unequal error protection and enables controlled
channel-induced errors to contribute to the modified MLWE distribution.

Since Kyber coefficients belong to \eqrevision{$\mathbb{Z}_q$ with modulus $q=3329$}, each coefficient
can be represented by a 12-bit word. Mapping an entire coefficient to a
single channel symbol would require a constellation with at least 3329
points and correspondingly high transmit power to maintain reliable
detection. WKyber instead divides each coefficient into its ten
most-significant bits and two least-significant bits:
\begin{equation}
	w=
	\underbrace{b_{11}b_{10}\cdots b_2}_{w_{10}}
	\underbrace{b_1b_0}_{w_2},    
	\label{eq:wkyber_bits}
\end{equation}
\eqrevision{where $b_i$ denotes bit $i$ of the coefficient, with $b_0$ the least significant bit.}
Both portions are conveyed using
4-QAM, but with unequal error protection. The upper word $w_{10}$ is
BCH encoded and transmitted at a sufficiently high SNR to suppress
large coefficient errors, whereas $w_{2}$ is mapped directly to a
single uncoded 4-QAM symbol at a lower SNR. Provided that the
BCH-protected portion is decoded correctly, the effective signed error
in the reconstructed coefficient is confined to $[-3,3]$. Thus, the
significant portion of each coefficient is recovered reliably, while
the residual errors introduced through the least-significant bits can
serve as MLWE error terms.

\eqrevision{Let $R_q=\mathbb{Z}_q[X]/(X^{256}+1)$ denote the polynomial quotient ring
	and $k$ the module rank. Kyber uses a public matrix $\mathbf{A}\in R_q^{k\times k}$,
	a public-key vector $\mathbf{b}\in R_q^k$, a secret-key vector $\mathbf{s}\in R_q^k$,
	and an ephemeral secret vector $\mathbf{s}'\in R_q^k$.
	The polynomial $\widehat{m}\in R_q$ encodes the message.}
In WKyber V1, Bob generates and transmits his public
key as in conventional Kyber, whereas Alice omits the locally
sampled ciphertext errors:
\begin{equation}
	\mathbf{u}_{\mathrm{WK}}
	=
	\mathbf{A}^{\eqrevision{\mathrm{T}}}\mathbf{s}',
	\qquad
	v_{\mathrm{WK}}
	=
	\mathbf{b}^{\eqrevision{\mathrm{T}}}\mathbf{s}'+\widehat{m}.
	\label{eq:wkyber_ciphertext}
\end{equation}
Here, $\mathbf{u}_{\mathrm{WK}}\in R_q^k$ and
$v_{\mathrm{WK}}\in R_q$ denote the two ciphertext components,
a vector of polynomials and a single polynomial, respectively.
Alice transmits both components without compression using the
coefficient-aware transmission mechanism described above.
After demodulation, Bob reconstructs the ciphertext components
with channel-induced errors as
\begin{equation}
	\widetilde{\mathbf{u}}_{\mathrm{WK}}
	=
	\mathbf{u}_{\mathrm{WK}}+\mathbf{e}'_{\mathrm{ch}},
	\qquad
	\widetilde{v}_{\mathrm{WK}}
	=
	v_{\mathrm{WK}}+e''_{\mathrm{ch}},
	\label{eq:wkyber_received}
\end{equation}
where $\mathbf{e}'_{\mathrm{ch}}\in R_q^k$ and
$e''_{\mathrm{ch}}\in R_q$ denote the effective coefficient-domain
errors induced by the wireless channel in $\mathbf{u}_{\mathrm{WK}}$
and $v_{\mathrm{WK}}$, respectively.
These terms eliminate the need for local sampling
of ciphertext errors, reducing Alice's computational workload.
Since WKyber V1 retains a channel-independent public key, the
authors argue that the Fujisaki--Okamoto
transformation~\cite{HofheinzEtAl2017}, which employs a
re-encryption check, \eqrevision{can still yield a KEM that provides indistinguishability under chosen-ciphertext attack (IND-CCA). This argument assumes that the underlying PKE provides indistinguishability under chosen-plaintext attack (IND-CPA). Under these conditions, Bob can reuse his public key.}

WKyber V2 extends channel-assisted error generation to the public key.
\eqrevision{In conventional Kyber, Bob forms} $\mathbf{b}=\mathbf{A}\mathbf{s}+\mathbf{e}$
\eqrevision{using a locally sampled error vector $\mathbf{e}\in R_q^k$.
	In WKyber V2, he} transmits the error-free component
$\mathbf{b}_{0}=\mathbf{A}\mathbf{s}$. After demodulation,
Alice reconstructs
\begin{equation}
	\widetilde{\mathbf{b}}
	=
	\mathbf{b}_{0}+\mathbf{e}_{\mathrm{ch}}
	=
	\mathbf{A}\mathbf{s}+\mathbf{e}_{\mathrm{ch}},
	\label{eq:wkyber_public_key}
\end{equation}
where $\mathbf{e}_{\mathrm{ch}}\in R_q^k$ is the effective
coefficient-domain error introduced during public-key transmission.
Alice then uses $\widetilde{\mathbf{b}}$ instead of
$\mathbf{b}$ in the ciphertext computation.
The wireless channel therefore replaces not only the locally sampled
ciphertext errors but also the public-key error of conventional Kyber,
further reducing reliance on local error sampling. This deeper
integration, however, prevents
Bob from exactly reproducing the public key received
by Alice and therefore precludes the re-encryption check required by
the Fujisaki--Okamoto transformation.
Accordingly, WKyber V2 is presented as an IND-CPA-secure PKE and is
proposed for use with fresh ephemeral key pairs.

The security and reliability of WKyber are controlled through two SNR
levels. The BCH-protected bits must be transmitted at sufficiently high
SNR to ensure reliable coefficient recovery, whereas the two least
significant bits are intentionally transmitted at lower SNR to produce
an error distribution with sufficient variance for learning with errors (LWE) security. The
authors recommend an SNR above approximately $10$~dB for the
BCH-protected portion and below approximately $-5$~dB for the least
significant bits. Lattice-estimator results indicate that, within the
selected SNR range, the resulting LWE instances maintain a hardness
comparable to that of conventional Kyber, while the key error
probability remains controllable.

From an efficiency perspective, WKyber uses wireless-channel noise to
replace selected locally generated MLWE error terms, thereby reducing
reliance on local error sampling in resource-constrained devices. This benefit, however, requires careful
coordination of modulation, coding, and transmit power and comes with
additional communication overhead because ciphertext compression is
removed.

\subsection{\phyrevision{PHY-Derived} PQC}
\label{subsec:phy_native_qr_crypto}

Unlike PHY-integrated approaches, which coordinate
explicit cryptographic constructions with physical-layer operations,
\phyrevision{PHY-derived} approaches exploit physical-layer properties as part of the
cryptographic construction itself.
Conventional information-theoretic PLS aims to limit information
leakage to an eavesdropper while ensuring reliable reception at the
legitimate receiver. Representative mechanisms include wiretap coding,
which exploits the statistical properties of the legitimate and
eavesdropping channels, as well as artificial noise and beamforming,
which shape the effective channel conditions to enhance secrecy. \phyrevision{PHY-derived} PQC
shifts this design objective. Rather than relying solely on a channel-quality
advantage over the eavesdropper, it seeks to establish a
\emph{computational asymmetry} between the legitimate receiver
and the eavesdropper. The objective is to enable efficient
structured decoding at the legitimate receiver while exposing
the eavesdropper to a high-dimensional lattice-decoding problem
that is assumed to remain computationally hard for both
classical and quantum adversaries.

\begin{figure}[!b]
	\centering
	\includegraphics[width=0.98\columnwidth]{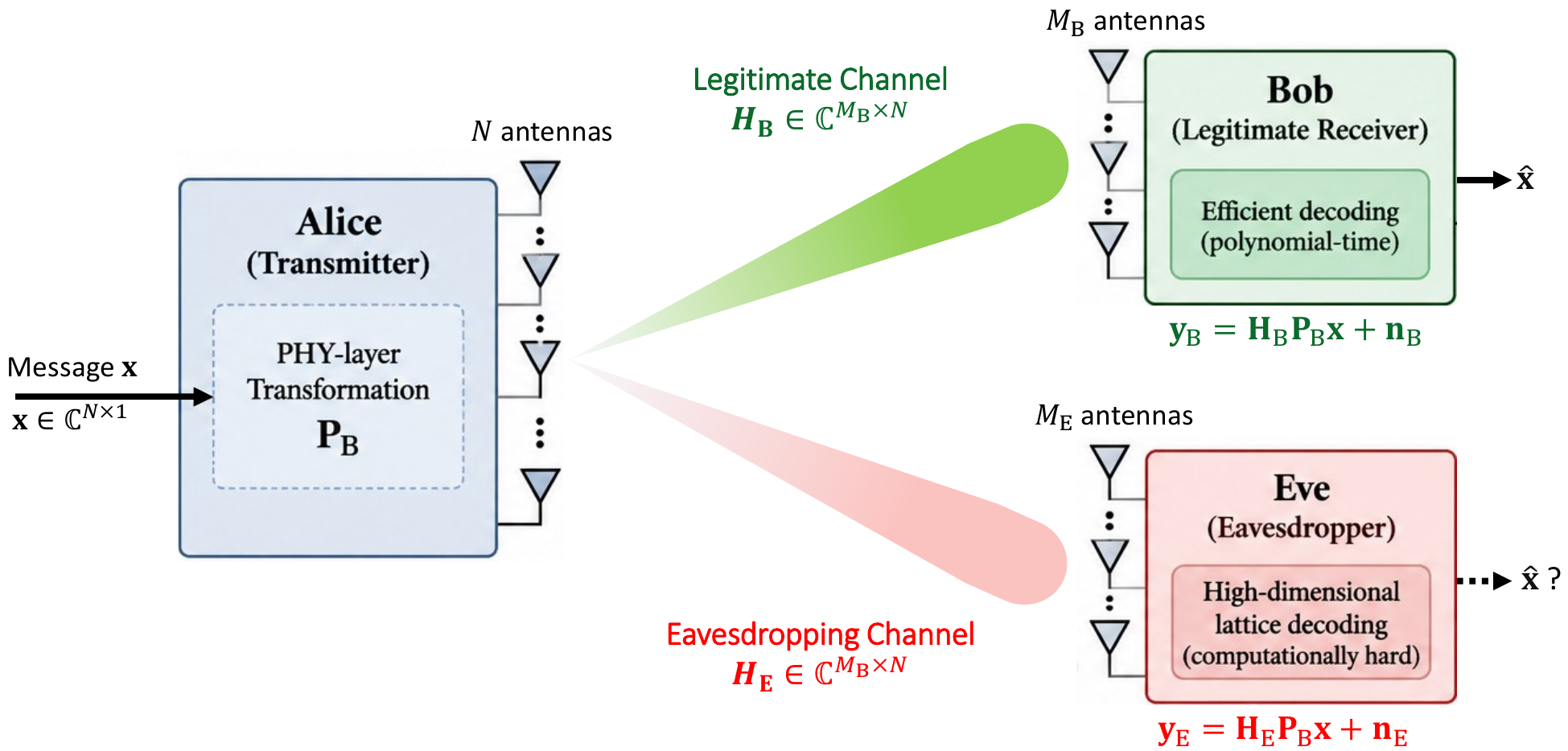}
	\vspace{-10pt}	
	\caption{Generic MIMO wiretap channel.}
	\vspace{-10pt}
	\label{phy_native_pqc_model}
\end{figure}

Let Alice, Bob, and Eve denote the transmitter, the legitimate
receiver, and an eavesdropper, equipped with $N$, $M_{\mathrm B}$,
and $M_{\mathrm E}$ antennas, respectively. For a generic MIMO
wiretap channel (see Fig.~\ref{phy_native_pqc_model}), the signals
received by Bob and Eve can be expressed as
\begin{align}
	\mathbf{y}_{\mathrm B}
	&= \mathbf{H}_{\mathrm B}
	\mathbf{P}_{\mathrm B}\mathbf{x}
	+\mathbf{n}_{\mathrm B},
	\label{eq:generic_phy_native_bob}\\
	\mathbf{y}_{\mathrm E}
	&= \mathbf{H}_{\mathrm E}
	\mathbf{P}_{\mathrm B}\mathbf{x}
	+\mathbf{n}_{\mathrm E},
	\label{eq:generic_phy_native_eve}
\end{align}
where $\mathbf{x}\in\mathbb{C}^{N\times 1}$ is the discrete symbol
vector, $\mathbf{P}_{\mathrm B}\in\mathbb{C}^{N\times N}$ denotes
the physical-layer transformation designed for the legitimate link.
\eqrevision{The Alice--Bob and Alice--Eve channel matrices are
	$\mathbf{H}_{\mathrm B}\in\mathbb{C}^{M_{\mathrm B}\times N}$ and
	$\mathbf{H}_{\mathrm E}\in\mathbb{C}^{M_{\mathrm E}\times N}$, respectively.
	The corresponding noise vectors are $\mathbf{n}_{\mathrm B}\in\mathbb{C}^{M_{\mathrm B}}$
	and $\mathbf{n}_{\mathrm E}\in\mathbb{C}^{M_{\mathrm E}}$.}

Within this model, the design objective extends beyond merely reducing
Eve's received SNR. The central problem is to construct
$\mathbf{P}_{\mathrm B}$ such that the effective legitimate channel
$\mathbf{H}_{\mathrm B}\mathbf{P}_{\mathrm B}$ enables Bob to recover
$\mathbf{x}$ efficiently, whereas the effective system
$\mathbf{H}_{\mathrm E}\mathbf{P}_{\mathrm B}$ presents Eve with the
intended hard lattice-decoding instance. The specific mechanisms used
to realize this computational asymmetry are explained in the following.

\subsubsection{Massive-MIMO Channel as a Cryptographic Resource}
Dean and Goldsmith introduced one of the earliest explicit
computational-security uses of the massive-MIMO physical
layer~\cite{DeanGoldsmith2017}. Their central idea is to exploit the
legitimate MIMO channel as a location-dependent cryptographic
trapdoor. Channel-matched precoding enables low-complexity decoding at
Bob's location, whereas a receiver observing a different channel faces
a computationally more difficult MIMO-decoding problem. Unlike a
conventional secret key, the legitimate CSI need not remain confidential. The authors accordingly refer to
it as a \emph{channel-state-information key}, or CSI-key.

Let the \eqrevision{SVD} of Bob's channel be
\begin{equation}
	\mathbf{H}_{\mathrm B}
	=
	\mathbf{U}_{\mathrm B}
	\boldsymbol{\Sigma}_{\mathrm B}
	\mathbf{V}_{\mathrm B}^{\eqrevision{\mathrm{H}}}.
	\label{eq:mimo_svd}
\end{equation}

Alice selects the right-singular-vector matrix as the precoder,
i.e., $\mathbf{P}_{\mathrm B}=\mathbf{V}_{\mathrm B}$, and transmits
$\mathbf{V}_{\mathrm B}\mathbf{x}$. Bob consequently receives
\begin{equation}
	\mathbf{y}_{\mathrm B}
	=
	\mathbf{U}_{\mathrm B}
	\boldsymbol{\Sigma}_{\mathrm B}\mathbf{x}
	+
	\mathbf{n}_{\mathrm B}.
	\label{eq:mimo_received}
\end{equation}

By applying $\mathbf{U}_{\mathrm B}^{\eqrevision{\mathrm{H}}}$, Bob obtains
\begin{equation}
	\widetilde{\mathbf{y}}_{\mathrm B}
	=
	\boldsymbol{\Sigma}_{\mathrm B}\mathbf{x}
	+
	\widetilde{\mathbf{n}}_{\mathrm B},
	\qquad
	\widetilde{\mathbf{n}}_{\mathrm B}
	=
	\mathbf{U}_{\mathrm B}^{\eqrevision{\mathrm{H}}}\mathbf{n}_{\mathrm B}.
	\label{eq:mimo_decoding}
\end{equation}

Since $\boldsymbol{\Sigma}_{\mathrm B}$ is diagonal, the transmitted
streams are separated into parallel scalar channels, allowing Bob to
recover the entries of $\mathbf{x}$ independently and with low
decoding complexity.

Eve instead observes
\begin{equation}
	\mathbf{y}_{\mathrm E}
	=
	\mathbf{H}_{\mathrm E}
	\mathbf{V}_{\mathrm B}\mathbf{x}
	+
	\mathbf{n}_{\mathrm E}.
	\label{eq:mimo_eve}
\end{equation}

Because $\mathbf{V}_{\mathrm B}$ is matched to Bob's channel rather
than Eve's, it does not diagonalize Eve's effective channel.
Furthermore, when $\mathbf{H}_{\mathrm E}$ is modeled as an independent
Gaussian matrix, multiplication by the unitary matrix
$\mathbf{V}_{\mathrm B}$ preserves its distribution. Therefore, even
if Eve knows $\mathbf{H}_{\mathrm B}$ and $\mathbf{V}_{\mathrm B}$,
she does not obtain the parallel-channel representation available to
Bob and must recover $\mathbf{x}$ from a randomly mixed MIMO
observation.

\begin{figure}[!t]
	\centering
	\includegraphics[width=0.95\columnwidth]
	{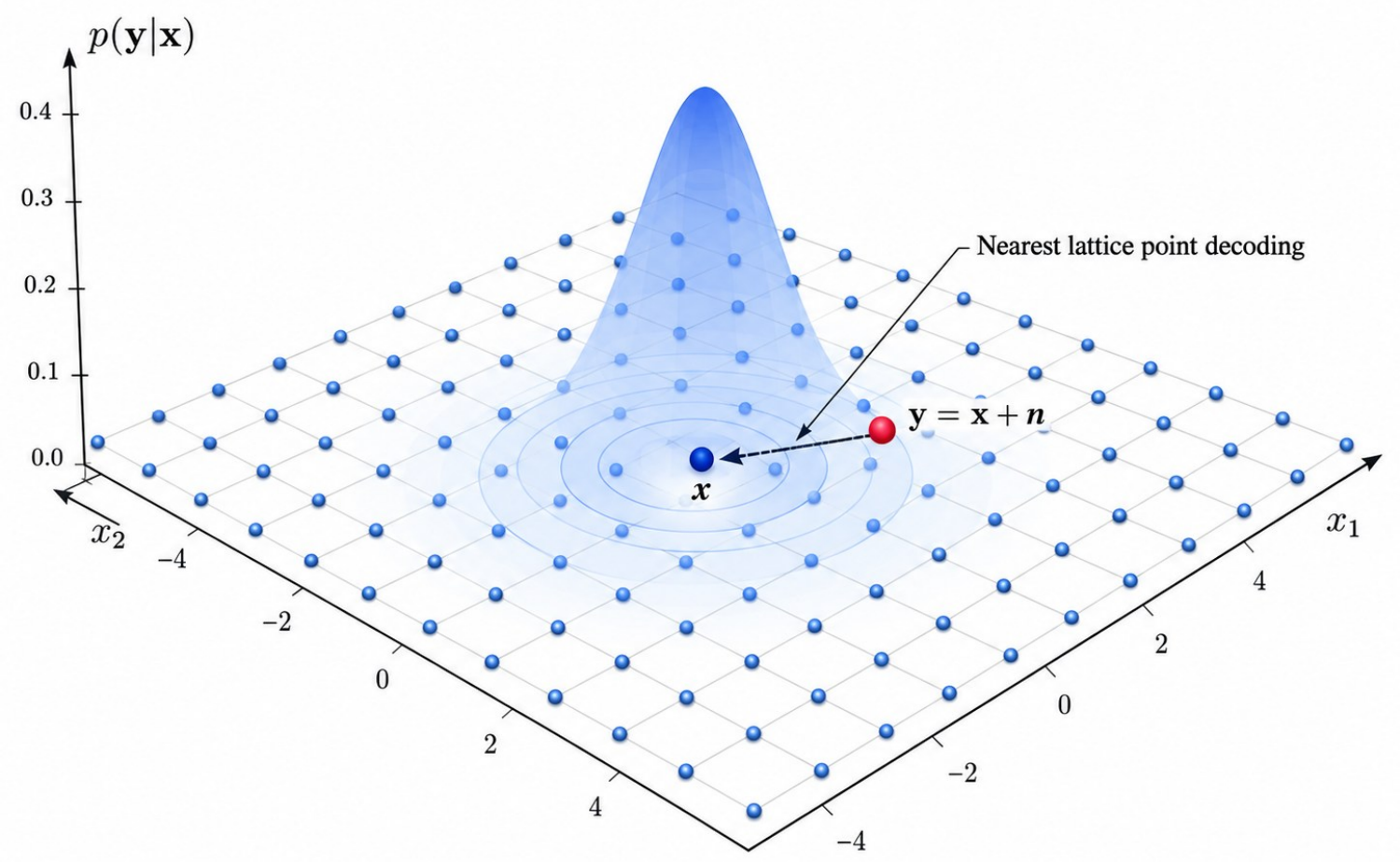}
	\vspace{-10pt}	
	\caption{Geometric illustration of the noisy lattice-decoding problem
		underlying the massive-MIMO cryptographic construction~\cite{DeanGoldsmith2017}.}
	\vspace{-10pt}		
	\label{fig:lattice_gaussian}
\end{figure}

This decoding task can be interpreted geometrically as recovering a
lattice point from a noisy high-dimensional observation. As
illustrated conceptually in Fig.~\ref{fig:lattice_gaussian}, the
candidate vectors form a discrete lattice, while the channel noise
induces a probability distribution around the transmitted point.
The hardness of distinguishing or recovering the correct lattice
point as the system dimension grows underlies the computational
security argument used in this construction.

Beyond passive eavesdropping, Dean and Goldsmith also considered a
stronger adversarial model based on chosen-ciphertext attacks
\cite{DeanGoldsmithCCA2018}. They combine the massive-MIMO mechanism
with OAEP+, an enhanced variant of optimal asymmetric
encryption padding (OAEP), which uses randomness and hash functions
to encode the message before SVD precoding. After MIMO decoding, Bob verifies the recovered
encoding and rejects invalid ciphertexts. Assuming the one-wayness of
the underlying $\mathrm{MIMO\text{-}Search}$ problem, the authors
argue that the resulting construction achieves indistinguishability
under non-adaptive chosen-ciphertext attack (IND-CCA1)
in the random-oracle model.

From an efficiency perspective, the scheme avoids pre-shared secret-key
distribution and reuses SVD-based operations that are already natural
to massive-MIMO transceivers. However, antenna dimension, CSI
acquisition, constellation size, and receiver noise become part of the
cryptographic parameter selection. In particular, the noise and system
dimensions must simultaneously enable reliable decoding at Bob and
satisfy the conditions required by the lattice-hardness reduction.

Subsequent cryptanalytic studies clarified the conditions under which
this computational asymmetry can be maintained. Korzhik \emph{et al.}
showed that suboptimal decoding may enable successful eavesdropping
under certain finite-dimensional channel and noise configurations
\cite{KorzhikEtAl2015}. Steinfeld and Sakzad subsequently presented a
polynomial-time zero-forcing (ZF) attack showing that Eve's decoding
performance can approach that of Bob when she possesses sufficiently
many receive antennas
\cite{SteinfeldSakzad2015,SakzadSteinfeld2020}. Their extended analysis also showed that, in the revised version
of the scheme, the parameter conditions required to establish
lattice hardness are incompatible with unique decoding at the
legitimate receiver.
More recently, Li~\cite{Li2026MIMODecoding}
challenged the validity of the underlying lattice-hardness reduction,
identifying fundamental gaps arising from the absence of modular
cancellation and conditional randomness required by the LWE reduction.
These findings limit the security claims of this particular
construction without invalidating the broader use of massive-MIMO
channels as computational cryptographic resources.

\subsubsection{Physical-Layer Public-Key Encryption Through a MIMO Trapdoor}

The limitations of relying exclusively on a channel-dependent
CSI-key motivate a second \phyrevision{PHY-derived} direction in which massive-MIMO
processing is combined with an explicit lattice-based public-private
trapdoor. Liu \emph{et al.} proposed a physical-layer public-key
encryption scheme that embeds a lattice transformation into
channel-matched MIMO precoding \cite{LiuGao2024}. Rather than treating
the legitimate channel itself as the cryptographic key, Bob generates
a lattice key pair, while Alice combines the public key with a
precoder derived from Bob's channel. 

During key generation, Bob generates a bounded random matrix
$\mathbf{R}\in\mathbb{C}^{N\times N}$, where $N$ denotes both the
lattice dimension and the number of transmit antennas. He then constructs
\begin{equation}
	\boldsymbol{\Sigma}'
	=
	\mathbf{R}+K\mathbf{I}_{N},
	\qquad
	K=\sqrt{N}T,
	\label{eq:private_basis}
\end{equation}
\eqrevision{where $T>0$ bounds the magnitude of each entry of $\mathbf{R}$ and
	$\mathbf{I}_N$ is the $N\times N$ identity matrix.
	Under the random-matrix construction considered in~\cite{LiuGao2024},
	the diagonal shift is intended to produce an approximately orthogonal
	private lattice basis.} Bob then generates an integer unimodular matrix
$\mathbf{P}\in\mathbb{Z}^{N\times N}$ and defines
the public and private keys as
\begin{equation}
	\mathsf{pk}
	=
	\boldsymbol{\Sigma}'\mathbf{P},
	\qquad
	\mathsf{sk}
	=
	(\boldsymbol{\Sigma}',\mathbf{P}).
	\label{eq:lattice_keypair}
\end{equation}

Because multiplication by a unimodular matrix preserves the
underlying lattice, $\boldsymbol{\Sigma}'$ and
$\boldsymbol{\Sigma}'\mathbf{P}$ generate the same lattice but provide
geometrically different representations. The nearly orthogonal basis
$\boldsymbol{\Sigma}'$ acts as the private trapdoor, whereas the
highly skewed basis $\boldsymbol{\Sigma}'\mathbf{P}$ serves as the
public key.

To integrate the public-key operation into the physical layer, Alice
computes the \eqrevision{SVD} of Bob's channel,
\begin{equation}
	\mathbf{H}_{\mathrm B}
	=
	\mathbf{U}_{\mathrm B}
	\boldsymbol{\Sigma}_{\mathrm B}
	\mathbf{V}_{\mathrm B}^{\eqrevision{\mathrm{H}}}.
	\label{eq:trapdoor_svd}
\end{equation}

The physical-layer transformation is then
realized as
\begin{equation}
	\mathbf{P}_{\mathrm B}
	=
	\mathbf{V}_{\mathrm B}\mathsf{pk}
	=
	\mathbf{V}_{\mathrm B}
	\boldsymbol{\Sigma}'\mathbf{P},
	\label{eq:trapdoor_precoder}
\end{equation}
where $\boldsymbol{\Sigma}'\mathbf{P}$ represents the
public-key transformation, while $\mathbf{V}_{\mathrm B}$ matches the
encrypted vector to Bob's MIMO channel.
Accordingly, Bob receives
\begin{equation}
	\mathbf{y}_{\mathrm B}
	=
	\mathbf{H}_{\mathrm B}\mathbf{P}_{\mathrm B}\mathbf{x}
	+
	\mathbf{n}_{\mathrm B}
	=
	\mathbf{U}_{\mathrm B}
	\boldsymbol{\Sigma}_{\mathrm B}
	\boldsymbol{\Sigma}'
	\mathbf{P}\mathbf{x}
	+
	\mathbf{n}_{\mathrm B}.
	\label{eq:trapdoor_bob}
\end{equation}

After applying $\mathbf{U}_{\mathrm B}^{\eqrevision{\mathrm{H}}}$, the effective observation
becomes
\begin{equation}
	\widetilde{\mathbf{y}}_{\mathrm B}
	=
	\boldsymbol{\Sigma}_{\mathrm B}
	\boldsymbol{\Sigma}'
	\mathbf{P}\mathbf{x}
	+
	\widetilde{\mathbf{n}}_{\mathrm B}.
	\label{eq:trapdoor_decoding}
\end{equation}

Knowledge of the private factorization exposes the approximately
orthogonal lattice basis, enabling Bob to apply Babai's nearest-plane
algorithm~\cite{Babai1986} to identify the transmitted lattice point and recover
$\mathbf{x}$. The paper further proposes a direct
inversion-and-rounding implementation with a reported decoding
complexity of $\mathcal{O}(N^{2})$. Reliable recovery nevertheless requires the channel noise to remain
within the decoding tolerance of the private basis.

Eve instead observes
\begin{equation}
	\mathbf{y}_{\mathrm E}
	=
	\mathbf{H}_{\mathrm E}
	\mathbf{V}_{\mathrm B}
	\boldsymbol{\Sigma}'
	\mathbf{P}\mathbf{x}
	+
	\mathbf{n}_{\mathrm E}.
	\label{eq:trapdoor_eve}
\end{equation}

Even if Eve knows both the legitimate and eavesdropping channel
matrices $\mathbf{H}_{\mathrm B}$ and $\mathbf{H}_{\mathrm E}$,
the SVD precoder $\mathbf{V}_{\mathrm B}$ derived from Bob's channel,
and the public key, she does not possess the private factorization
that reveals the well-conditioned lattice basis. She must therefore
decode using a skewed public basis that is further mixed by her
own channel. The authors formalize this recovery task
over a non-modular complex-valued channel
and argue that an efficient solver for it could be used to solve
an associated bounded-distance-decoding problem. Under the
adopted lattice-hardness assumption, they argue that Eve's decoding
effort grows exponentially with $N$, whereas Bob's direct decoding
remains quadratic. The security analysis also considers pseudoinverse,
nearest-plane, and lattice-reduction-based attacks.
Nevertheless, the authors acknowledge the possibility
of partial information recovery using polynomial-time detection
algorithms. Moreover, Li~\cite{Li2026MIMODecoding} identified
similar flaws in the underlying hardness reduction to those found
in the Dean--Goldsmith construction, questioning the claimed
computational security guarantees.

From an efficiency perspective, the scheme achieves a legitimate
decoding complexity of $\mathcal{O}(N^2)$ while exploiting
massive-MIMO processing to create the intended computational
asymmetry. Consistent with its channel-assisted design, the scheme
depends on accurate legitimate-link CSI and a sufficiently large
antenna and lattice dimension. In addition, it requires the storage of
$N\times N$ public and private key matrices and the distribution of
the $N\times N$ public key.

\subsubsection{Pilot-Assisted Keyless Physical-Layer Cryptography}

The explicit lattice trapdoor employed in the preceding construction~\cite{LiuGao2024}
enables efficient legitimate decoding but requires the storage of
matrix-based keys and the distribution of the public key. Liu
\emph{et al.} subsequently proposed a complementary keyless
construction that replaces the explicit public-private key pair with
an asymmetry created during pilot-based channel
estimation~\cite{LiuKeyless2026}. The resulting scheme does not extract
a secret key from the wireless channel; instead, it uses structured
pilot transmission to provide legitimate users with sufficient
channel information while preventing Eve from obtaining an equally
accurate channel estimate.

Consider $M$ legitimate users, each equipped with $N$ antennas, and an
eavesdropper with $N_{\mathrm E}$ antennas. During channel estimation,
the legitimate users simultaneously transmit structured pilot signals
in full-duplex mode. The aggregate pilot matrix is denoted by
$\overline{\mathbf{P}}\in\mathbb{C}^{MN\times T}$, where $T$ denotes
the number of time slots allocated to pilot transmission. This matrix
is constructed from a discrete Fourier transform (DFT) matrix such that
\begin{equation}
	\operatorname{rank}(\overline{\mathbf{P}})
	=
	N(M-1)
	<
	MN.
	\label{eq:pilot_rank}
\end{equation}

Here, $\overline{\mathbf{P}}$ is used only during channel estimation
and is distinct from the data-phase transformation
$\mathbf{P}_{\mathrm B}$ introduced in the generic MIMO model.

After accounting for its own transmission, legitimate user $i$
observes the pilots transmitted by the other $M-1$ users:
\begin{equation}
	\mathbf{Y}_{i}
	=
	\sum_{j\neq i}
	\mathbf{H}_{ij}\overline{\mathbf{P}}_{j}
	+
	\mathbf{e}_{i}
	=
	\mathbf{H}^{(i)}
	\mathbf{P}^{(i)}
	+
	\mathbf{e}_{i}.
	\label{eq:pilot_user}
\end{equation}

\eqrevision{Here, $\overline{\mathbf{P}}_j\in\mathbb{C}^{N\times T}$ is user $j$'s pilot matrix,
	$\mathbf{H}_{ij}\in\mathbb{C}^{N\times N}$ is the channel from user $j$ to user $i$,
	and $\mathbf{e}_i\in\mathbb{C}^{N\times T}$ is the pilot-phase noise matrix at user $i$.
	The aggregate channel $\mathbf{H}^{(i)}$ horizontally concatenates the blocks
	$\mathbf{H}_{ij}$ for $j\ne i$. Stacking the corresponding pilot matrices
	vertically in the same order gives the pilot submatrix}
$\mathbf{P}^{(i)}\in
\mathbb{C}^{N(M-1)\times T}$,
\eqrevision{which has full row rank, allowing} the legitimate user to estimate the required
channel matrices using conventional least-squares (LS) or minimum mean square error (MMSE) estimation.

Eve, by contrast, observes the aggregate pilot transmission from all
$M$ users:
\begin{equation}
	\mathbf{Y}_{\mathrm E}
	=
	\sum_{i=1}^{M}
	\mathbf{H}_{\mathrm E,i}
	\overline{\mathbf{P}}_{i}
	+
	\mathbf{e}_{\mathrm E}
	=
	\overline{\mathbf{H}}_{\mathrm E}
	\overline{\mathbf{P}}
	+
	\mathbf{e}_{\mathrm E}.
	\label{eq:pilot_eve}
\end{equation}

\eqrevision{Here, $\mathbf{H}_{\mathrm E,i}\in\mathbb{C}^{N_{\mathrm E}\times N}$ is the channel
	from user $i$ to Eve, and $\mathbf{e}_{\mathrm E}\in\mathbb{C}^{N_{\mathrm E}\times T}$
	is Eve's pilot-phase noise matrix. The aggregate channel
	$\overline{\mathbf{H}}_{\mathrm E}=[\mathbf{H}_{\mathrm E,1},\ldots,\mathbf{H}_{\mathrm E,M}]$
	cannot be uniquely identified from these pilots alone because
	$\overline{\mathbf{P}}$ is rank deficient. If Alice is user $a$, her data-phase
	channel to Eve is the $a$th block of $N$ columns,
	$\mathbf{H}_{\mathrm E}=\mathbf{H}_{\mathrm E,a}$, assuming the channel
	remains constant across the two phases. We write}
\begin{equation}
	\mathbf{H}_{\mathrm E}
	=
	\widehat{\mathbf{H}}_{\mathrm E}
	+
	\Delta\mathbf{H}_{\mathrm E},
	\label{eq:keyless_channel_estimation_error}
\end{equation}
where $\widehat{\mathbf{H}}_{\mathrm E}$ is Eve's estimated channel and
$\Delta\mathbf{H}_{\mathrm E}$ denotes the remaining estimation error.

During secure data transmission, Alice maps the plaintext to a
discrete symbol vector $\mathbf{x}$ and computes the SVD of
Bob's channel:
\begin{equation}
	\mathbf{H}_{\mathrm B}
	=
	\mathbf{U}_{\mathrm B}
	\boldsymbol{\Sigma}_{\mathrm B}
	\mathbf{V}_{\mathrm B}^{\eqrevision{\mathrm{H}}}.
	\label{eq:keyless_svd}
\end{equation}

The data transmission phase follows conventional
SVD-based MIMO transmission, with
$\mathbf{P}_{\mathrm B}=\mathbf{V}_{\mathrm B}$. Thus, Bob receives
\begin{equation}
	\mathbf{y}_{\mathrm B}
	=
	\mathbf{U}_{\mathrm B}
	\boldsymbol{\Sigma}_{\mathrm B}\mathbf{x}
	+
	\mathbf{n}_{\mathrm B}.
	\label{eq:keyless_bob}
\end{equation}

After applying $\mathbf{U}_{\mathrm B}^{\eqrevision{\mathrm{H}}}$, Bob obtains
\begin{equation}
	\widetilde{\mathbf{y}}_{\mathrm B}
	=
	\boldsymbol{\Sigma}_{\mathrm B}\mathbf{x}
	+
	\widetilde{\mathbf{n}}_{\mathrm B}.
	\label{eq:keyless_decoding}
\end{equation}

Since $\boldsymbol{\Sigma}_{\mathrm B}$ is diagonal, Bob observes an
orthogonal channel-lattice basis and can recover the components of
$\mathbf{x}$ independently. The corresponding diagonal-basis decoding
stage complexity is reported to scale as $\mathcal{O}(N)$.

Eve observes
\begin{equation}
	\mathbf{y}_{\mathrm E}
	=
	\mathbf{H}_{\mathrm E}
	\mathbf{V}_{\mathrm B}\mathbf{x}
	+
	\mathbf{n}_{\mathrm E}.
	\label{eq:keyless_eve}
\end{equation}

Using~\eqref{eq:keyless_channel_estimation_error}, her observation can
be expressed as
\begin{equation}
	\mathbf{y}_{\mathrm E}
	=
	\widehat{\mathbf{H}}_{\mathrm E}
	\mathbf{V}_{\mathrm B}\mathbf{x}
	+
	\underbrace{
		\Delta\mathbf{H}_{\mathrm E}
		\mathbf{V}_{\mathrm B}\mathbf{x}
		+
		\mathbf{n}_{\mathrm E}
	}_{\text{equivalent decoding error}}.
	\label{eq:keyless_effective_error}
\end{equation}

When Eve's estimated effective channel is interpreted as a lattice
basis, the pilot-induced uncertainty becomes an additional
lattice-decoding error. The authors formulate the resulting recovery
task as a MIMO decoding problem and relate its hardness to the
lattice-based bounded-distance decoding problem. Under the considered
covering-radius condition, the authors argue that Eve cannot uniquely
recover the transmitted lattice point.
However, this non-modular channel model raises
similar concerns regarding lattice-hardness arguments to those
identified for earlier MIMO-based constructions
in~\cite{Li2026MIMODecoding}. Failure to recover the exact lattice
point does not necessarily preclude approximate symbol estimation
or partial information recovery. Thus, the covering-radius
condition alone is insufficient to establish the claimed
semantic and post-quantum security.

From an efficiency perspective, the scheme eliminates explicit key
generation, matrix-key storage, and public-key distribution, while
providing low-complexity diagonal-basis decoding at the legitimate
receiver. These savings are achieved by shifting the cryptographic
function to structured multiuser pilot transmission and
channel-dependent MIMO processing. The resulting implementation requires full-duplex pilot
transmission, accurate legitimate-channel estimation, SVD processing,
and a sufficiently large antenna and lattice dimension, while the
underlying security analysis primarily considers passive
eavesdropping.

%

\section{Open Challenges and Research Roadmap}
\label{sec:challenges}

The literature reviewed in the preceding sections indicates that
channel-assisted efficient PQC remains at an early stage of
development. Although existing studies demonstrate the potential of
channel-dependent adaptation, complementary PQC--PLS protection, and
direct physical-layer participation in post-quantum security,
significant challenges remain in concrete security validation,
cross-layer integration, standard-preserving design, trustworthy
adaptation, and practical deployment. This section synthesizes these
open challenges and develops a research roadmap toward deployable
quantum-safe wireless security.

\subsection{Channel-Assisted Adaptive PQC}

The approaches reviewed in Section~\ref{sec:adaptive_pqc} demonstrate
the potential of using channel measurements and channel-dependent
context to adapt post-quantum security at runtime. Such adaptation may
also incorporate device, application, mobility, workload, or threat
information, provided that channel conditions remain an explicit input
to the decision process. Several challenges nevertheless remain in
ensuring that this adaptation is trustworthy, secure, and efficient
under dynamic wireless conditions.

\textit{\textbf{Trustworthy Channel and Context Acquisition.}}
The adaptive PQC approaches reviewed
in~\cite{ElBizriEtAl2026,Hayouni2025,RamagundamEtAl2025,
	NoetzoldEtAl2026,SenguptaEtAl2026} make cryptographic decisions
dependent on the accuracy and trustworthiness of channel and
context measurements.

Future adaptive PQC systems should therefore explicitly protect the
integrity, freshness, and provenance of channel and context
information and quantify the uncertainty associated with each
measurement. Particular attention is required for adversarial
manipulation of SNR, packet-loss observations, mobility information,
resource reports, or threat indicators, since falsified context may
induce an inappropriate cryptographic configuration without directly
breaking the underlying PQC algorithm. Adaptation policies should
therefore operate on authenticated and uncertainty-aware state
estimates rather than assuming that contextual inputs are inherently
trustworthy.

\textit{\textbf{ISAC-Assisted Context for Adaptive PQC.}}
Integrated sensing and communication (ISAC) may enrich the
channel-dependent context available to adaptive post-quantum security.
The adaptive schemes reviewed in Section~\ref{sec:adaptive_pqc}
primarily rely on communication-oriented indicators such as SNR,
packet loss, latency, mobility, and resource state. Future ISAC-enabled
networks may augment these channel-related observations with sensing
information on user motion, blockage, geometry, proximity, and
short-term environmental changes, allowing cryptographic adaptation to
anticipate link transitions rather than react only after communication
quality has degraded.

A promising research direction is therefore to investigate how
sensing-derived context can be incorporated into predictive PQC
selection and reconfiguration. Such designs should determine whether
the additional sensing information provides measurable reductions in
latency, signaling, or unnecessary cryptographic switching, while
accounting for sensing overhead, estimation uncertainty, privacy, and
the possibility of adversarial manipulation of sensing-derived
context.

\textit{\textbf{Security-Bounded and Downgrade-Resistant
		Reconfiguration.}}
The efficiency gains of adaptive PQC are often obtained by moving
between cryptographic configurations with different computational and
communication costs and security levels. CA-PQNTN, for example, reduces
average cryptographic overhead and energy consumption by selecting
different ML-KEM and ML-DSA parameter sets according to channel and
traffic conditions, while its average nominal security level decreases
from approximately $256$ to $192$ bits~\cite{ElBizriEtAl2026}. CAKMS adapts rekeying frequency and
cryptographic parameters~\cite{Hayouni2025}, whereas the fuzzy-logic
framework switches among substantially different cryptographic
profiles~\cite{RamagundamEtAl2025}. Consequently, the adaptation
policy itself becomes part of the security boundary.

An important research direction is to investigate
security-constrained PQC reconfiguration according to data
sensitivity, application requirements, and prevailing threat
conditions. In dynamic wireless environments, the benefits of
changing a cryptographic configuration depend not only on the
resulting reduction in PQC overhead but also on the reconfiguration
cost and the expected duration of the new operating conditions.
Let $L$ denote the expected number of cryptographic transactions
before the next adaptation decision. The resulting latency
minimization problem can be formulated as
\begin{equation}
	\begin{aligned}
		\min_{k\in\mathcal{K}}\quad
		& L\left[T_{\mathrm{PQC}}(k)
		+T_{\mathrm{comm}}(k,\mathbf{h})\right]\\
		&+T_{\mathrm{switch}}(k_0,k)\\
		\mathrm{s.t.}\quad
		& k\in\mathcal{K}_{\mathrm{sec}}(d,a,\tau),
	\end{aligned}
	\label{eq:adaptive_pqc_optimization}
\end{equation}
where $k$ and $k_0$ denote the candidate and current
cryptographic configurations, respectively, and $\mathbf{h}$
represents the channel state. \eqrevision{Let $\mathcal{K}$ denote the set of available
	cryptographic configurations. The subset $\mathcal{K}_{\mathrm{sec}}(d,a,\tau)
	\subseteq\mathcal{K}$ contains those satisfying the security requirements
	for data sensitivity $d$, application requirements $a$, and threat conditions $\tau$.}
The latency components account for cryptographic processing,
communication, and reconfiguration, respectively.

A key research challenge is to predict the duration
of favorable operating conditions and determine whether the
associated efficiency gains justify cryptographic reconfiguration.
Learning-based approaches may support this decision through
channel and context prediction, although their computational
overhead and robustness under uncertain channel conditions
remain important considerations. Additional research challenges
include authenticated negotiation, downgrade resistance,
endpoint synchronization, and secure fallback.

\textit{\textbf{Robust and Efficient Learning-Based Orchestration.}}
As the number of channel, device, application, and security variables
increases, conventional rule-based adaptation becomes
increasingly difficult to design and maintain. Recent studies
demonstrate the potential of reinforcement learning and short-term
channel prediction for adaptive
PQC~\cite{NoetzoldEtAl2026,SenguptaEtAl2026}. However, their
computational overhead and robustness under changing
conditions remain important research challenges.

An important direction for future research is to
evaluate the computational cost of learning, monitoring, and prediction
against the reductions achieved in PQC overhead.
Additional challenges include model uncertainty,
prediction confidence, concept drift, and generalization to
previously unseen channel conditions. In particular, the robustness
of learning-based adaptation against adversarial machine learning,
including manipulated context inputs and poisoned training data,
remains an important open problem.

\subsection{Hybrid PQC-PLS Architectures}

The hybrid architectures reviewed in
Section~\ref{sec:hybrid_pqc_pls} coordinate a distinct PQC component
with complementary PLS mechanisms to reduce or redistribute security
overhead across communication and computing resources. Several
challenges nevertheless remain in translating these complementary
mechanisms into secure, efficient, and deployable architectures.

\textit{\textbf{Security Guarantees under Dynamic Channel
		Conditions and Evolving Adversarial Capabilities.}}
The reviewed hybrid PQC--PLS
architectures~\cite{QassimEtAl2017,FangEtAl2026,CohenEtAl2021}
combine mechanisms that provide different security guarantees
under different adversarial and channel assumptions. A fundamental
challenge is to determine the overall security level when the
physical-layer security conditions vary or are no longer satisfied.

An important research direction is to characterize
the minimum level of PQC protection required under different
channel conditions and adversarial capabilities. This involves
determining which security guarantees remain valid when the PLS
contribution degrades and identifying the channel conditions under
which additional PQC protection becomes necessary. Such
characterization would enable dynamic adjustment of the PQC and
PLS contributions while maintaining the required security level.

Conversely, recent advances in AI-assisted
cryptanalysis motivate investigating whether complementary PLS
mechanisms can maintain specific security guarantees when the
underlying cryptographic assumptions are weakened. This also
requires accounting for AI-enabled attacks against the
physical layer itself.

\textit{\textbf{Dynamic PQC Workload Allocation.}}
Existing studies demonstrate that PQC overhead can
be reduced or redistributed through edge-assisted cryptographic
processing and selective encryption of communication
paths~\cite{AmiriaraEtAl2025,CohenEtAl2021,DOliveiraEtAl2021}.

An important research direction is the joint allocation
of PQC workloads and physical-layer security resources.
Consider a trusted edge-assisted architecture in which a fraction
$\alpha$ of independent PQC tasks is offloaded to an edge server,
while the remaining tasks are executed locally. The local and
edge processing latencies are expressed as
\begin{equation}
	T_{\mathrm{local}}=
	\frac{(1-\alpha)C_{\mathrm{PQC}}}{f_{\mathrm{local}}},
	\label{eq:local_latency}
\end{equation}
\begin{equation}
	T_{\mathrm{edge}}=
	t_{\mathrm{up}}+
	\frac{\alpha C_{\mathrm{PQC}}}{f_{\mathrm{edge}}}
	+T_{\mathrm{return}}(\alpha),
	\label{eq:edge_latency}
\end{equation}
where $C_{\mathrm{PQC}}$ denotes the total
cryptographic workload in CPU cycles, $f_{\mathrm{local}}$
and $f_{\mathrm{edge}}$ represent the available local and edge
computational resources in cycles per second, respectively,
and $t_{\mathrm{up}}$ and $T_{\mathrm{return}}$ denote the
uplink and result-return latencies.

Under parallel local and edge processing, the joint
allocation of cryptographic workloads and physical-layer
resources leads to the following latency minimization problem:
\begin{subequations}
	\label{eq:hybrid_pqc_pls_optimization}
	\begin{align}
		\min_{\alpha,t_{\mathrm{up}},\mathbf{w},\mathbf{Q}}
		\quad
		& \max\left\{
		T_{\mathrm{local}},T_{\mathrm{edge}}
		\right\}\label{eq:offload_objective}\\
		\mathrm{s.t.}\quad
		& 0\leq\alpha\leq1,\label{eq:offload_fraction}\\
		& \alpha D\leq t_{\mathrm{up}}
		R_s(\mathbf{w},\mathbf{Q}),\label{eq:offload_payload}\\
		& \|\mathbf{w}\|^2+\operatorname{\eqrevision{Tr}}(\mathbf{Q})
		\leq P_{\max},\label{eq:offload_power}\\
		& t_{\mathrm{up}}\geq0,\quad
		\mathbf{Q}\succeq0,\label{eq:offload_domain}
	\end{align}
\end{subequations}
where $D$ denotes the input data associated with
the total workload, $R_s$ represents an achievable secrecy rate,
$\mathbf{w}$ denotes the beamforming vector, $\mathbf{Q}$ is
the artificial noise covariance matrix, and $P_{\max}$ is the
available transmit power.

The integration of PQC with PLS mechanisms, including
wiretap coding, cooperative jamming, artificial noise, and secure
beamforming, offers a potential solution for increasing secure
offloading capacity and reducing PQC processing latency.
Extending this formulation to heterogeneous cryptographic tasks,
multiple edge servers, and uncertain eavesdropping channels,
while preserving the security of offloaded operations and
associated key material, remains an open research problem.

\textit{\textbf{Standardized and Deployable PQC-PLS Integration.}}
The reviewed hybrid schemes remain heterogeneous in both their
cryptographic components and their physical-layer assumptions.
C-MOPRO combines physical-layer key establishment with SPHINCS
authentication~\cite{QassimEtAl2017}; the construction of Fang
\emph{et al.} employs a custom lattice-based authenticated-encryption
mechanism together with secure polar coding~\cite{FangEtAl2026};
and the HUNCC studies commonly use McEliece as the post-quantum
public-key component~\cite{CohenEtAl2021,DOliveiraEtAl2021}.
Moreover, some constructions require pre-shared secrets, channel
reciprocity, favorable wiretap conditions, or multiple independent
communication paths.

A promising research direction is the development of
hybrid PQC--PLS architectures built around standardized mechanisms
such as ML-KEM, ML-DSA, and SLH-DSA, with clearly defined interfaces
between the cryptographic and physical layers. Key research challenges
include authenticated capability negotiation, secure fallback when
PLS conditions are unavailable, key and identity binding, and
downgrade resistance.
This would move PQC-PLS integration from application-specific
proof-of-concept architectures toward interoperable security
profiles suitable for resource-constrained wireless, edge,
and future 6G systems.

\subsection{PHY-Integrated and \phyrevision{PHY-Derived} PQC}

The PHY-integrated/\phyrevision{derived} approaches reviewed in
Section~\ref{sec:phy_integrated_native_pqc} incorporate
wireless-channel information and physical-layer resources directly
into post-quantum cryptographic processing or
quantum-resistant security constructions. Several challenges
nevertheless remain before such tightly coupled mechanisms can be
translated into practical, secure, and efficient wireless systems.

\textit{\textbf{Standard-Preserving PHY Integration.}}
The reviewed literature also reveals a gap between physical-layer
quantum-resistant constructions and standardized PQC. The
massive-MIMO schemes of Dean and Goldsmith~\cite{DeanGoldsmith2017},
Liu \emph{et al.}~\cite{LiuGao2024,LiuKeyless2026}, and the
waveform-level lattice encryption of Abdallah~\cite{Abdallah2024}
are custom cryptographic constructions and therefore do not
automatically inherit the security definitions, parameter
validation, or interoperability properties of standardized PQC.
In contrast, WKyber~\cite{Gonzalez2025WKyber}
retains the modular algebraic structure of Kyber but modifies
its error generation mechanism, ciphertext representation,
and security-critical operations.

Replacing locally generated cryptographic errors
with channel-induced errors makes the resulting MLWE instances
dependent on the receiver's channel conditions. An eavesdropper
with a sufficiently high-quality channel may therefore observe
substantially smaller errors than those assumed in the security
analysis. Furthermore, although WKyber V1 retains a
channel-independent public key, the non-reproducibility of
channel-induced ciphertext errors raises concerns regarding
the exact re-encryption check required by the Fujisaki--Okamoto
transformation. In WKyber V2, the additional channel-induced
public-key errors prevent the legitimate receiver from
reconstructing the exact public key used during encryption,
making the original transformation inapplicable.

A major research direction is therefore to determine how far the
physical layer can assist standardized mechanisms such as ML-KEM
without invalidating their security arguments or interoperability.
This involves investigating channel-assisted
coefficient transport, randomness generation, and coding
mechanisms while preserving cryptographic error distributions,
ciphertext reproducibility, and standardized interfaces.
An important challenge is to ensure that the resulting
cryptographic security guarantees remain valid independently
of the eavesdropper's channel conditions.

\textit{\textbf{Security Validation against Advanced and AI-Enabled Adversaries.}}
A central challenge for \phyrevision{PHY-derived} cryptography is establishing whether
the channel-induced lattice instances faced by an adversary are
sufficiently hard to decode.
Unlike conventional LWE-based cryptography, the
reviewed MIMO-based constructions operate over real- or complex-valued
non-modular domains, raising fundamental concerns regarding the
validity of their lattice-hardness
reductions~\cite{Li2026MIMODecoding}. Moreover, existing
studies~\cite{KorzhikEtAl2015,SteinfeldSakzad2015,
	SakzadSteinfeld2020,LiuGao2024} indicate that computationally
efficient decoding may enable partial or complete information
recovery under certain channel and system conditions.

An important research direction is to establish
concrete security guarantees for channel-induced lattice instances
under stronger adversarial models, accounting for the eavesdropper's
antenna resources, CSI, computational capabilities, and access to
additional channel observations.

Recent advances in AI-assisted
cryptanalysis~\cite{StraznickasWeis2026,CIRG2026} and
machine-learning-based attacks on LWE
~\cite{LiEtAl2023VERDE} further motivate the investigation
of AI-enabled adversaries in \phyrevision{PHY-derived} and PHY-integrated
PQC. Beyond conventional signal-processing and lattice-reduction
attacks, such adversaries may exploit learning-based channel
estimation, joint channel and symbol detection, and statistical
inference to extract information from noisy wireless observations.
A fundamental research challenge is to determine whether these
capabilities can undermine the intended computational asymmetry
or enable partial information recovery, even when exact
lattice decoding remains computationally difficult.

\textit{\textbf{Joint Channel and Cryptographic Design.}}
In PHY-integrated and \phyrevision{PHY-derived} PQC, physical-layer
parameters directly influence cryptographic behavior, creating
a strong coupling among security, communication reliability,
and implementation efficiency. Existing studies reveal trade-offs
between lattice hardness and legitimate decoding reliability,
as well as between cryptographic parameters and SNR
requirements~\cite{DeanGoldsmith2017,SakzadSteinfeld2020, Abdallah2024,Gonzalez2025WKyber}.

While existing constructions primarily exploit
the inherent properties of wireless channels, emerging technologies
such as RIS, movable antennas, and reconfigurable antennas,
together with adaptive precoding, offer additional degrees of
freedom for actively engineering these properties.
Research on programmable propagation environments has
already demonstrated the potential of reshaping legitimate and
eavesdropping channels for
PLS~\cite{KaurEtAl2024RISPLS,KhoshafaEtAl2025RISPLS,GuoEtAl2024}.
Extending this principle to
PHY-integrated and \phyrevision{PHY-derived} PQC
introduces the wireless channel itself as a controllable
component of cryptographic design.

The received signal model can be expressed as
\begin{equation}
	\mathbf{y}_i=
	\mathbf{H}_i(\boldsymbol{\theta})
	\mathbf{P}\mathbf{x}+\mathbf{n}_i,
	\quad i\in\{B,E\},
	\label{eq:programmable_crypto_channel}
\end{equation}
where $i\in\{B,E\}$ identifies the legitimate receiver
(Bob) and the eavesdropper (Eve), respectively.
$\mathbf{y}_i$ denotes the received signal,
$\mathbf{H}_i(\boldsymbol{\theta})$ is the channel matrix
dependent on the controllable propagation parameters
$\boldsymbol{\theta}$, $\mathbf{P}$ denotes the precoding
matrix, $\mathbf{x}$ is the transmitted symbol vector,
and $\mathbf{n}_i$ represents the receiver noise. For PHY-integrated constructions such as
WKyber~\cite{Gonzalez2025WKyber}, channel engineering combined
with modulation and coding may provide additional control over
the channel-induced error statistics involved in cryptographic
processing. For \phyrevision{PHY-derived} constructions, these parameters may
influence the geometry and conditioning of channel-induced
lattice instances and the resulting computational asymmetry
between legitimate and adversarial receivers.

The joint design of controllable propagation
parameters $\boldsymbol{\theta}$, precoding matrix $\mathbf{P}$,
and cryptographic parameters $\boldsymbol{\kappa}$ leads to a
constrained optimization problem that captures the interplay
between security, reliability, and efficiency. Defining the
joint design variables as
$\boldsymbol{\xi}=(\boldsymbol{\theta},\mathbf{P},
\boldsymbol{\kappa})$, the problem can be formulated as
\begin{subequations}
	\label{eq:joint_channel_crypto_optimization}
	\begin{align}
		\min_{\boldsymbol{\xi}}\quad
		& T_{\mathrm{PQC}}(\boldsymbol{\xi})
		+T_{\mathrm{comm}}(\boldsymbol{\xi})
		+T_{\mathrm{ctrl}}(\boldsymbol{\xi})\label{eq:joint_objective}\\
		\mathrm{s.t.}\quad
		& P_{\mathrm{err},B}(\boldsymbol{\xi})
		\leq\epsilon_B,\label{eq:joint_reliability}\\
		& \sup_{\mathcal{A}\in\eqrevision{\mathfrak{A}_W}}
		\operatorname{\eqrevision{Adv}}_{\mathcal{A}}(\boldsymbol{\xi})
		\leq\delta,\label{eq:joint_security}\\
		& \operatorname{\eqrevision{Tr}}\left(
		\mathbf{P}\mathbf{R}_x\mathbf{P}^{\eqrevision{\mathrm{H}}}
		\right)\leq P_{\max},\label{eq:joint_power}\\
		& \boldsymbol{\theta}\in\Theta,\quad
		\boldsymbol{\kappa}\in\mathcal{K}.\label{eq:joint_domain}
	\end{align}
\end{subequations}
Here, $\boldsymbol{\kappa}$ comprises cryptographic
design parameters such as lattice dimension, modulus, and error
distribution parameters, depending on the underlying construction.
$T_{\mathrm{PQC}}$, $T_{\mathrm{comm}}$, and $T_{\mathrm{ctrl}}$
denote cryptographic processing, communication, and channel
control latencies, respectively. $P_{\mathrm{err},B}$ represents
the decoding error probability at the legitimate receiver, with
$\epsilon_B$ denoting its maximum tolerable value.
$\operatorname{\eqrevision{Adv}}_{\mathcal{A}}$ represents the advantage of adversary
$\mathcal{A}$ under a specified cryptographic security experiment,
and $\delta$ denotes the maximum permitted adversarial advantage.
The set $\eqrevision{\mathfrak{A}_W}$ comprises classical and quantum adversaries
subject to specified computational resource bounds $W$.
Furthermore, $\mathbf{R}_x=\mathbb{E}[\mathbf{x}\mathbf{x}^{\eqrevision{\mathrm{H}}}]$
denotes the transmit symbol second-moment matrix,
$P_{\max}$ is the maximum transmit power, and $\Theta$ and
$\mathcal{K}$ represent the feasible sets of propagation and
cryptographic parameters, respectively.

The central research challenge is to establish
explicit relationships between controllable channel properties
and concrete cryptographic security guarantees. These relationships
would enable the characterization and expansion of
security--reliability--efficiency operating regions and determine
whether the resulting PQC efficiency gains outweigh the additional
channel estimation, signaling, and propagation control overhead.

\begin{figure*}[!t]
	\centering
	\includegraphics[width=0.98\textwidth]{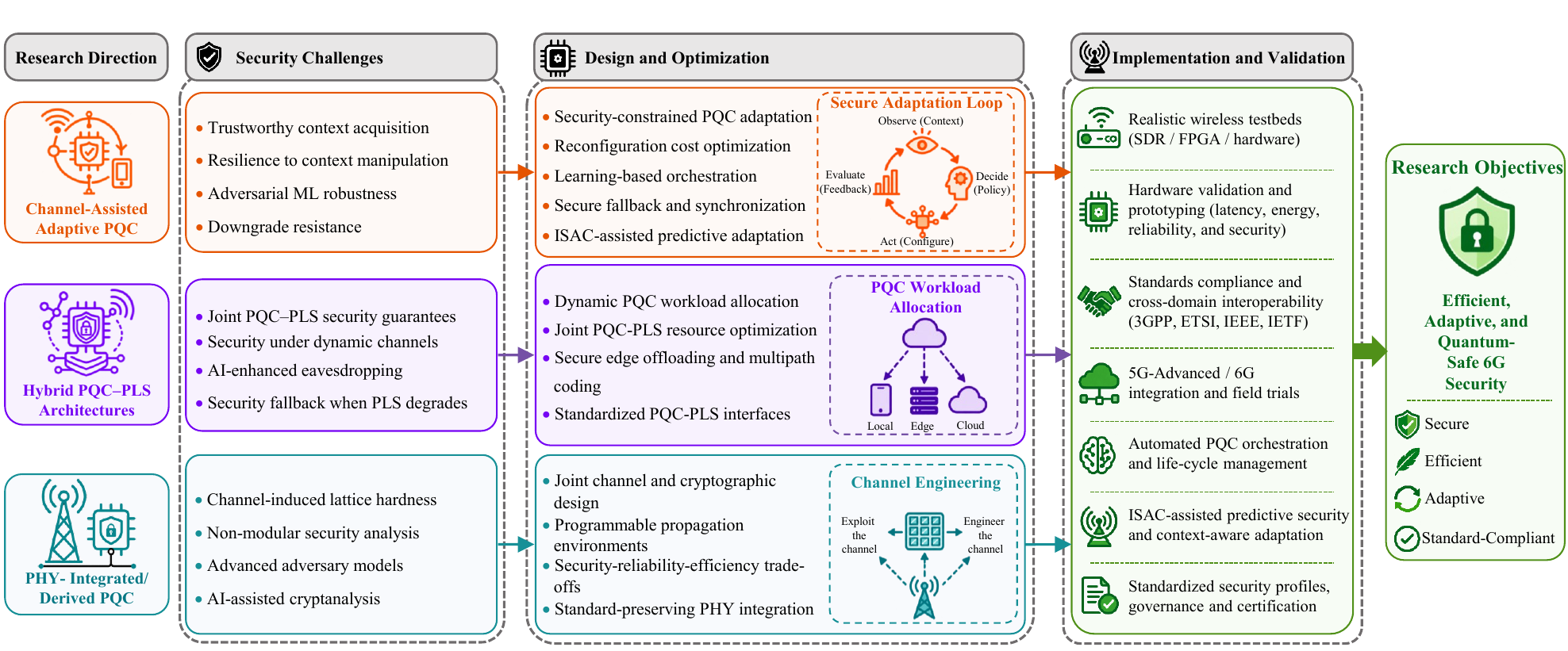}
	\vspace{-10pt}
	\caption{
		Open challenges and research
		opportunities for channel-assisted efficient PQC in
		future wireless networks.} 
	\vspace{-10pt}
	\label{fig:research_roadmap}
\end{figure*}

Figure~\ref{fig:research_roadmap} summarizes the
research opportunities identified across the three categories of
channel-assisted PQC, highlighting the associated challenges in
security analysis, system design and optimization, and practical
implementation. The overarching research objective is to exploit
wireless channel properties and physical-layer resources to improve
PQC efficiency while preserving cryptographic security,
communication reliability, and interoperability.

%

\section{Conclusion}
\label{sec:conclusion}

The standardization of PQC mechanisms by NIST
and the ongoing development of 6G wireless architectures provide
a timely opportunity to incorporate quantum-resistant security
into future networks from the early stages of their design.
Rather than treating PQC solely as a replacement for classical
public-key cryptography, this transition enables the exploration
of new security architectures that exploit wireless-channel
characteristics, physical-layer resources, and channel-dependent
operating context to improve cryptographic efficiency.

This survey developed a unified perspective on channel-assisted
efficient PQC, organizing existing approaches into
three categories: channel-assisted adaptive PQC, hybrid PQC-PLS
architectures, and PHY-integrated/\phyrevision{derived} PQC. Across these categories,
the survey examined the resulting efficiency benefits, security
assumptions, and deployment constraints.

Across the reviewed literature, some studies report reductions in
computational cost, communication overhead, latency, or energy
consumption, while others primarily demonstrate the feasibility of
redistributing selected security functions across cryptographic and
wireless resources. These benefits, however, remain dependent on
factors such as CSI quality, SNR, channel assumptions, additional
physical-layer processing, and secure reconfiguration.

The central insight of this survey is that the
wireless channel can serve not only as a transport medium for PQC
key material, ciphertexts, and signatures, but also as an active
resource for improving the efficiency and adaptability of
post-quantum security. Realizing this potential requires concrete
security validation, end-to-end efficiency assessment under
realistic wireless conditions, and preservation of standardized
PQC security guarantees and interoperability where applicable.
These research directions provide a foundation for the development
of secure, efficient, reliable, and deployable quantum-safe
wireless networks.
	
	\IEEEtriggercmd{\newpage\addtolength{\itemsep}{-2.8pt}}
	\IEEEtriggeratref{75}
	\bibliographystyle{IEEEtran}
	\bibliography{
		References/section_I_references,
		References/section_II_references,
		References/section_III_references,
		References/section_IV_references,
		References/section_V_references
	}

@article{DeanGoldsmith2017,
	author  = {Thomas R. Dean and Andrea J. Goldsmith},
	title   = {Physical-Layer Cryptography Through Massive {MIMO}},
	journal = {IEEE Transactions on Information Theory},
	volume  = {63},
	number  = {8},
	pages   = {5419--5436},
	year    = {2017},
	doi     = {10.1109/TIT.2017.2715187}
}

@inproceedings{DeanGoldsmithCCA2018,
	author    = {Dean, Thomas and Goldsmith, Andrea},
	title     = {A {CCA}-Secure Cryptosystem Using Massive {MIMO} Channels},
	booktitle = {Proceedings of the 2nd Workshop on Communication Security},
	series    = {Lecture Notes in Electrical Engineering},
	volume    = {447},
	pages     = {65--77},
	publisher = {Springer},
	address   = {Cham},
	year      = {2018},
	doi       = {10.1007/978-3-319-59265-7_5}
}

@inproceedings{SteinfeldSakzad2015,
	author    = {Ron Steinfeld and Amin Sakzad},
	title     = {On Massive {MIMO} Physical Layer Cryptosystem},
	booktitle = {2015 IEEE Information Theory Workshop (ITW)},
	pages     = {292--296},
	year      = {2015}
}

@misc{SakzadSteinfeld2020,
	author       = {Amin Sakzad and Ron Steinfeld},
	title        = {Comments on ``Physical-Layer Cryptography Through Massive {MIMO}''},
	howpublished = {arXiv:2001.02632},
	volume       = {abs/2001.02632},
	year         = {2020},
	url          = {https://arxiv.org/abs/2001.02632},
	eprinttype   = {arXiv},
	eprint       = {2001.02632},
	bibsource    = {dblp computer science bibliography, https://dblp.org}
}

@misc{Li2026MIMODecoding,
	author  = {Li, Yang},
	title   = {Has {MIMO} Decoding Been Proved Hard from Lattice Problems?},
	howpublished = {arXiv:2609.05013},
	url = {https://arxiv.org/abs/2609.05013},
	year    = {2026}
}

@misc{KorzhikEtAl2015,
	author       = {Valery Korzhik and Guillermo Morales-Luna and Sergei Tikhonov and Victor Yakovlev},
	title        = {Analysis of Keyless Massive {MIMO}-Based Cryptosystem Security},
	howpublished = {Cryptology ePrint Archive, Paper 2015/816},
	year         = {2015},
	url          = {https://eprint.iacr.org/2015/816}
}

@inproceedings{LiuGao2024,
	author    = {Senlin Liu and Tong Gao and Yijian Liu and Xianhui Lu},
	title     = {Physical-Layer Public Key Encryption Through Massive {MIMO}},
	booktitle = {Proceedings of the ACM Asia Conference on Computer and Communications Security (ASIA CCS)},
	pages     = {353--365},
	year      = {2024},
	doi       = {10.1145/3634737.3656284}
}

@inproceedings{LiuKeyless2026,
	author    = {Senlin Liu and Dongshu Cai and Dongchi Han and Hongbo Liu and Xianhui Lu},
	title     = {Keyless Physical-Layer Cryptography},
	booktitle = {Information Security: 28th International Conference, ISC 2025},
	series    = {Lecture Notes in Computer Science},
	volume    = {16186},
	pages     = {24--44},
	publisher = {Springer},
	year      = {2026},
	doi       = {10.1007/978-3-032-08124-7_2}
}

@article{Abdallah2024,
	author  = {Walid Abdallah},
	title   = {A Physical Layer Security Scheme for {6G} Wireless Networks Using Post-Quantum Cryptography},
	journal = {Computer Communications},
	volume  = {218},
	pages   = {176--187},
	year    = {2024},
	doi     = {10.1016/j.comcom.2024.02.019}
}

@article{Gonzalez2025WKyber,
	author  = {Gonz{\'a}lez de la Torre, M. A. and Morales Sandoval, I. A. and Freitas de Abreu, G. T. and Hern{\'a}ndez Encinas, L.},
	title   = {Post-Quantum Wireless-Based Key Encapsulation Mechanism via {CRYSTALS-Kyber} for Resource-Constrained Devices},
	journal = {IEEE Access},
	volume  = {13},
	pages   = {66714--66725},
	year    = {2025},
	doi     = {10.1109/ACCESS.2025.3560023}
}

@article{FernandezCarames2020,
	author  = {Tiago M. Fern{\'a}ndez-Caram{\'e}s},
	title   = {From Pre-Quantum to Post-Quantum {IoT} Security: A Survey on Quantum-Resistant Cryptosystems for the {Internet of Things}},
	journal = {IEEE Internet of Things Journal},
	volume  = {7},
	number  = {7},
	pages   = {6457--6480},
	year    = {2020},
	doi     = {10.1109/JIOT.2019.2958788}
}

@misc{LiuEtAl2024PQC,
	author = {Tao Liu and Gowri Ramachandran and Raja Jurdak},
	title  = {Post-Quantum Cryptography for {Internet of Things}: A Survey on Performance and Optimization},
	year   = {2024},
	howpublished = {arXiv:2401.17538},
	url = {https://arxiv.org/abs/2401.17538}
}

@article{AlomariKumar2024,
	author  = {Ahmad Alomari and Sathish A. P. Kumar},
	title   = {Securing {IoT} Systems in a Post-Quantum Environment: Vulnerabilities, Attacks, and Possible Solutions},
	journal = {Internet of Things},
	volume  = {25},
	note    = {{Art.} no. 101132},
	year    = {2024},
	doi     = {10.1016/j.iot.2024.101132}
}

@article{AdereEtAl2026,
	author  = {Ketema Adere and Seble Hailu and Alemybrah Tseghai and Gizachew Haile and Bereket Tamirat and Wudu Bitew and Mesfin Abebe and Ararso Kemal and Semere W. Silassie and Dereje Regassa and Zelalem Gizachew and Wengelawit Alemu},
	title   = {Systematic Review on Securing {IoT} Systems with Post Quantum Cryptography Emerging Threats, Countermeasures, and Future Research Needs},
	journal = {Discover Internet of Things},
	volume  = {6},
	note    = {{Art.} no. 14},
	year    = {2026},
	doi     = {10.1007/s43926-025-00275-6}
}

@article{SakwaEtAl2026,
	author  = {Cyprian Omukhwaya Sakwa and Fagen Li},
	title   = {Survey on Post-Quantum Cryptography Implementations and Deployment Challenges},
	journal = {Computer Science Review},
	volume  = {61},
	note    = {{Art.} no. 100975},
	year    = {2026},
	doi     = {10.1016/j.cosrev.2026.100975}
}

@inproceedings{MadhavapeddiEtAl2025,
	author    = {Sai Anirudh Madhavapeddi and Aritra Banerjee and Wolfgang Kellerer},
	title     = {Survey on {5G} Security in the Post-Quantum Era},
	booktitle = {Mobilkommunikation Technologien und Anwendungen},
	publisher = {VDE VERLAG GMBH},
	pages     = {69--77},
	year      = {2025}
}

@article{Almutairi2025,
	author  = {Mohammed Almutairi and Frederick T. Sheldon},
	title   = {Resilience of Post-Quantum Cryptography in Lightweight {IoT} Protocols: A Systematic Review},
	journal = {Eng},
	volume  = {6},
	number  = {12},
	note    = {{Art.} no. 346},
	year    = {2025},
	doi     = {10.3390/eng6120346}
}

@INPROCEEDINGS{AlnaseriEtAl2025,
	author={Alnaseri, Omar and Himeur, Yassine and Atalla, Shadi and Mansoor, Wathiq},
	booktitle={2025 International Wireless Communications and Mobile Computing (IWCMC)}, 
	title={Complexity of Post-Quantum Cryptography in Embedded Systems and Its Optimization Strategies}, 
	year={2025},
	volume={},
	number={},
	pages={776--781},
	doi={10.1109/IWCMC65282.2025.11059522}}

@article{XieEtAl2024PQC,
	author  = {Jiafeng Xie and Wenfeng Zhao and Hanho Lee and Debapriya Basu Roy and Xinmiao Zhang},
	title   = {Hardware Circuits and Systems Design for Post-Quantum Cryptography---A Tutorial Brief},
	journal = {IEEE Transactions on Circuits and Systems II: Express Briefs},
	volume  = {71},
	number  = {3},
	pages   = {1670--1676},
	year    = {2024},
	doi     = {10.1109/TCSII.2024.3357836}
}

@article{TurnipEtAl2025,
	author={Turnip, Togu Novriansyah and Andersen, Birger and Vargas-Rosales, César},
	journal={IEEE Communications Surveys \& Tutorials}, 
	title={Toward {6G} Authentication and Key Agreement Protocol: A Survey on Hybrid Post Quantum Cryptography}, 
	year={2026},
	volume={28},
	number={},
	pages={3311--3345},
	doi={10.1109/COMST.2025.3567439}}

@article{ZeydanEtAl2025,
	author  = {Engin Zeydan and De Alwis, Chamitha and Rabia Khan and Yekta Turk and Abdullah Aydeger and Thippa Reddy Gadekallu and Madhusanka Liyanage},
	title   = {Quantum Technologies for Beyond {5G} and {6G} Networks: Applications, Opportunities, and Challenges},
	journal = {IEEE Open Journal of the Communications Society},
	volume  = {6},
	pages   = {6383--6420},
	year    = {2025},
	doi     = {10.1109/OJCOMS.2025.3591842}
}

@article{ChangKhan2026,
	author  = {Sang-Yoon Chang and Qaiser Khan},
	title   = {Post-Quantum Cryptography in Networking Protocols: Challenges, Solutions, and Future Directions},
	journal = {Cryptography},
	volume  = {10},
	number  = {1},
	note    = {{Art.} no. 12},
	year    = {2026},
	doi     = {10.3390/cryptography10010012}
}

@article{KarakayaUlu2024,
	author  = {Aykut Karakaya and Ahmet Ulu},
	title   = {A Survey on Post-Quantum Based Approaches for Edge Computing Security},
	journal = {WIREs Computational Statistics},
	volume  = {16},
	number  = {1},
	note    = {{Art.} no. e1644},
	year    = {2024},
	doi     = {10.1002/wics.1644}
}

@article{MukherjeeEtAl2014,
	author  = {Amitav Mukherjee and S. Ali A. Fakoorian and Jing Huang and A. Lee Swindlehurst},
	title   = {Principles of Physical Layer Security in Multiuser Wireless Networks: A Survey},
	journal = {IEEE Communications Surveys \& Tutorials},
	volume  = {16},
	number  = {3},
	pages   = {1550--1573},
	year    = {2014},
	doi     = {10.1109/SURV.2014.012314.00178}
}

@article{WuEtAl2018PLS,
	author  = {Yongpeng Wu and Ashish Khisti and Chengshan Xiao and Giuseppe Caire and Kai-Kit Wong and Xiqi Gao},
	title   = {A Survey of Physical Layer Security Techniques for {5G} Wireless Networks and Challenges Ahead},
	journal = {IEEE Journal on Selected Areas in Communications},
	volume  = {36},
	number  = {4},
	pages   = {679--695},
	year    = {2018},
	doi     = {10.1109/JSAC.2018.2825560}
}

@article{SanchezEtAl2021PLS,
	author  = {Jos{\'e} David Vega S{\'a}nchez and Luis Urquiza-Aguiar and Martha Cecilia Paredes Paredes and Diana Pamela Moya Osorio},
	title   = {Survey on Physical Layer Security for {5G} Wireless Networks},
	journal = {Annals of Telecommunications},
	volume  = {76},
	number  = {3--4},
	pages   = {155--174},
	year    = {2021},
	doi     = {10.1007/s12243-020-00799-8}
}

@article{MitevEtAl2023,
	author  = {Miroslav Mitev and Arsenia Chorti and H. Vincent Poor and Gerhard P. Fettweis},
	title   = {What Physical Layer Security Can Do for {6G} Security},
	journal = {IEEE Open Journal of Vehicular Technology},
	volume  = {4},
	pages   = {375--388},
	year    = {2023},
	doi     = {10.1109/OJVT.2023.3245071}
}

@article{KaurEtAl2024RISPLS,
	author  = {Ravneet Kaur and Bajrang Bansal and Sudhan Majhi and Sandesh Jain and Chongwen Huang and Chau Yuen},
	title   = {A Survey on Reconfigurable Intelligent Surface for Physical Layer Security of Next-Generation Wireless Communications},
	journal = {IEEE Open Journal of Vehicular Technology},
	volume  = {5},
	pages   = {172--199},
	year    = {2024},
	doi     = {10.1109/OJVT.2023.3348658}
}

@article{KhoshafaEtAl2025RISPLS,
	author  = {Majid H. Khoshafa and Omar Maraqa and Jules M. Moualeu and Sylvester Aboagye and Telex M. N. Ngatched and Mohamed H. Ahmed and Yasser Gadallah and Di Renzo, Marco},
	title   = {{RIS}-Assisted Physical Layer Security in Emerging {RF} and Optical Wireless Communication Systems: A Comprehensive Survey},
	journal = {IEEE Communications Surveys \& Tutorials},
	volume  = {27},
	number  = {4},
	pages   = {2156--2203},
	year    = {2025},
	doi     = {10.1109/COMST.2024.3487112}
}

@article{GuoEtAl2024,
	author  = {Mengzhao Guo and Zhi Lin and Ruiqian Ma and Kang An and Dong Li and Naofal Al-Dhahir and Jiangzhou Wang},
	title   = {Inspiring Physical Layer Security With {RIS}: Principles, Applications, and Challenges},
	journal = {IEEE Open Journal of the Communications Society},
	volume  = {5},
	pages   = {2903--2925},
	year    = {2024},
	doi     = {10.1109/OJCOMS.2024.3392359}
}

@article{Zhang2023ARSKE,
	author  = {Lupeng Zhang and Pingchuan Wang and Yuming Zhang and Zongzheng Chi and Ning Tong and Lei Wang and Fengqi Li},
	title   = {An Adaptive and Robust Secret Key Extraction Scheme from High Noise Wireless Channel in {IIoT}},
	journal = {Digital Communications and Networks},
	volume  = {9},
	number  = {4},
	pages   = {809--816},
	year    = {2023},
	doi     = {10.1016/j.dcan.2022.03.004}
}

@article{Pan2024Optical,
	author  = {Gang Pan and Chunyi Chen and Haifeng Yao and Xiaolong Ni and Xiaojuan Hu and Haiyang Yu and Qiong Li},
	title   = {Shared Secret Key Extraction from Atmospheric Optical Wireless Channels with Multi-Scale Information Reconciliation},
	journal = {Ad Hoc Networks},
	volume  = {164},
	note    = {{Art.} no. 103638},
	year    = {2024},
	doi     = {10.1016/j.adhoc.2024.103638}
}

@article{Yang2025RIS,
	author  = {Lijun Yang and Wenjie Kong and Haitao Lu and Jin Qi},
	title   = {A Key Generation Method Based on Atomic Norm Minimization for Reconfigurable Intelligent Surface-Assisted Millimeter Wave {MIMO} Communication Systems},
	journal = {Journal of Electronics \& Information Technology},
	volume  = {47},
	number  = {4},
	pages   = {1066--1075},
	year    = {2025},
	doi     = {10.11999/JEIT240885}
}

@inproceedings{Chen2025XLRIS,
	author    = {Jiaping Chen and Haoyu Li and Guyue Li and Xianghui Cao},
	title     = {The Optimization of {XL-RIS}-Assisted Physical Layer Key Generation in Near-Field},
	booktitle = {2025 IEEE 102nd Vehicular Technology Conference (VTC2025-Fall)},
	pages     = {1--6},
	year      = {2025},
	doi       = {10.1109/VTC2025-FALL65116.2025.11310626}
}

@article{Diamanti2016QKD,
	author  = {Eleni Diamanti and Hoi-Kwong Lo and Bing Qi and Zhiliang Yuan},
	title   = {Practical Challenges in Quantum Key Distribution},
	journal = {npj Quantum Information},
	volume  = {2},
	note    = {{Art.} no. 16025},
	year    = {2016},
	doi     = {10.1038/npjqi.2016.25}
}

@article{Koudia2026QuantumCommunications,
	author  = {Seid Koudia and Leonardo Oleynik and Mert Bayraktar and Ur Rehman, Junaid and Symeon Chatzinotas},
	title   = {Physical-Layer Aspects of Quantum Communications: A Survey},
	journal = {IEEE Communications Surveys \& Tutorials},
	volume  = {28},
	pages   = {4429--4457},
	year    = {2026},
	doi     = {10.1109/COMST.2025.3647980}
}

@article{AlMamunEtAl2026ITS,
	author  = {Al Mamun, Abdullah and Akid Abrar and Mizanur Rahman and M. Sabbir Salek and Mashrur Chowdhury},
	title   = {Post-Quantum Cryptography for Intelligent Transportation Systems: An Implementation-Focused Review},
	journal = {Vehicular Communications},
	volume  = {60},
	note    = {{Art.} no. 101028},
	year    = {2026},
	doi     = {10.1016/j.vehcom.2026.101028}
}

@article{Babai1986,
	author  = {Babai, L{\'a}szl{\'o}},
	title   = {On {Lov{\'a}sz}' lattice reduction and the nearest
	lattice point problem},
	journal = {Combinatorica},
	volume  = {6},
	number  = {1},
	pages   = {1--13},
	year    = {1986},
	doi     = {10.1007/BF02579403}
}

@inproceedings{Nguyen1999,
	author    = {Nguyen, Phong Q.},
	title     = {Cryptanalysis of the {Goldreich--Goldwasser--Halevi}
	Cryptosystem from Crypto '97},
	booktitle = {Advances in Cryptology -- CRYPTO '99},
	pages     = {288--304},
	year      = {1999},
	publisher = {Springer}
}

@inproceedings{HofheinzEtAl2017,
	author    = {Hofheinz, Dennis and
	H{\"o}velmanns, Kathrin and Kiltz, Eike},
	title     = {A Modular Analysis of the {Fujisaki--Okamoto}
	Transformation},
	booktitle = {Theory of Cryptography Conference (TCC)},
	volume    = {10677},
	pages     = {341--371},
	publisher = {Springer},
	year      = {2017},
	doi       = {10.1007/978-3-319-70500-2_12}
}

@inproceedings{QassimEtAl2017,
	author    = {Qassim, Yousef and Maga{\~n}a, Mario Edgardo and Yavuz, Attila A.},
	title     = {Post-Quantum Hybrid Security Mechanism for {MIMO} Systems},
	booktitle = {2017 International Conference on Computing, Networking and Communications (ICNC)},
	pages     = {684--689},
	year      = {2017},
	doi       = {10.1109/ICCNC.2017.7876212}
}

@inproceedings{FangEtAl2026,
	author    = {Fang, Shihan and Bi, Jingguo and Gao, Yan and Peng, Haipeng},
	title     = {Unifying Physical-Layer Security and Post-Quantum Cryptography: An Optimized Authentication Encryption Protocol},
	booktitle = {Cyberspace Safety and Security},
	editor    = {Xiang, Yang and Shen, Jian},
	series    = {Lecture Notes in Computer Science},
	volume    = {16195},
	pages     = {196--210},
	publisher = {Springer},
	address   = {Singapore},
	year      = {2026},
	doi       = {10.1007/978-981-95-3551-4_14}
}

@inproceedings{AmiriaraEtAl2025,
	author={Amiriara, Hamid and Mirmohseni, Mahtab and Tafazolli, Rahim},
	booktitle={2025 IEEE 26th International Workshop on Signal Processing and Artificial Intelligence for Wireless Communications (SPAWC)}, 
	title={{PLS}-Assisted Offloading for Edge Computing-Enabled Post-Quantum Security in Resource-Constrained Devices}, 
	year={2025},
	volume={},
	number={},
	pages={1--5},
	doi       = {10.1109/SPAWC66079.2025.11143414}
}

@article{CohenEtAl2021,
	author  = {Cohen, Alejandro and D'Oliveira, Rafael G. L. and Salamatian, Salman and M{\'e}dard, Muriel},
	title   = {Network Coding-Based Post-Quantum Cryptography},
	journal = {IEEE Journal on Selected Areas in Information Theory},
	volume  = {2},
	number  = {1},
	pages   = {49--64},
	year    = {2021},
	doi     = {10.1109/JSAIT.2021.3054598}
}

@inproceedings{DOliveiraEtAl2021,
	author    = {D'Oliveira, Rafael G. L. and Cohen, Alejandro and Robinson, John and Stahlbuhk, Thomas and M{\'e}dard, Muriel},
	title     = {Post-Quantum Security for Ultra-Reliable Low-Latency Heterogeneous Networks},
	booktitle = {MILCOM 2021--2021 IEEE Military Communications Conference (MILCOM)},
	pages     = {933--938},
	year      = {2021},
	doi       = {10.1109/MILCOM52596.2021.9653013}
}

@inproceedings{CohenDOliveira2024,
	author    = {Cohen, Alejandro and D'Oliveira, Rafael G. L.},
	title     = {Network Coding-Based Post-Quantum Cryptography for Multi-Users with Different Security Permissions},
	booktitle = {2024 IEEE International Symposium on Information Theory (ISIT)},
	pages     = {2892--2897},
	year      = {2024},
	doi       = {10.1109/ISIT57864.2024.10619165}
}

@article{TarnopolskyCohen2026,
	author  = {Tarnopolsky, Saar and Cohen, Alejandro},
	title   = {Coding-Based Hybrid Post-Quantum Cryptosystem for Non-Uniform Information},
	journal = {IEEE Transactions on Information Theory},
	volume  = {72},
	number  = {3},
	pages   = {1850--1873},
	year    = {2026},
	doi     = {10.1109/TIT.2026.3651210}
}

@article{XuEtAl2023,
	author  = {Dongyang Xu and Lei Liu and Ning Zhang and Mianxiong Dong and Victor C. M. Leung and James A. Ritcey},
	title   = {Nested Hash Access With Post Quantum Encryption for Mission-Critical {IoT} Communications},
	journal = {IEEE Internet of Things Journal},
	volume  = {10},
	number  = {14},
	pages   = {12204--12218},
	year    = {2023},
	month   = {Jul.},
	doi     = {10.1109/JIOT.2023.3245360}
}

@article{RasheedMostafa2025,
	author  = {Iftikhar Rasheed and Hala Mostafa},
	title   = {{EP-SeaAKA}: Enhanced Privacy-Preserving Quantum-Resistant
	Authentication and Key Agreement for {RIS}-Assisted
	{6G} Networks},
	journal = {IEEE Communications Letters},
	year    = {2025},
	month   = {early access, Aug. 15,},
	doi     = {10.1109/LCOMM.2025.3599193},
	note    = {doi: 10.1109/LCOMM.2025.3599193}
}

@article{Shor1997,
	author  = {Peter W. Shor},
	title   = {Polynomial-Time Algorithms for Prime Factorization and Discrete Logarithms on a Quantum Computer},
	journal = {SIAM Journal on Computing},
	volume  = {26},
	number  = {5},
	pages   = {1484--1509},
	year    = {1997},
	doi     = {10.1137/S0097539795293172}
}

@inproceedings{LiuEtAl2026Energy,
	author = {Liu, Tao and Ramachandran, Gowri and Jurdak, Raja},
	title = {On the Energy Cost of Post-Quantum Key Establishment in Wireless Low-Power Personal Area Networks},
	year = {2026},
	booktitle = {Proceedings of the 2026 ACM Conference on Embedded Networked Sensor Systems},
	isbn = {9798400723094},
	publisher = {Association for Computing Machinery},
	address = {New York, NY, USA},
	doi = {10.1145/3774906.3802784},
	pages = {1137--1143},
	numpages = {7},
	location = {
	},
	series = {SenSys '26}
}

@techreport{NISTFIPS203,
	author      = {{National Institute of Standards and Technology}},
	title       = {Module-Lattice-Based Key-Encapsulation Mechanism Standard},
	institution = {National Institute of Standards and Technology},
	type        = {Federal Information Processing Standards Publication},
	number      = {FIPS 203},
	year        = {2024},
	month       = aug,
	doi         = {10.6028/NIST.FIPS.203}
}

@techreport{NISTFIPS204,
	author      = {{National Institute of Standards and Technology}},
	title       = {Module-Lattice-Based Digital Signature Standard},
	institution = {National Institute of Standards and Technology},
	type        = {Federal Information Processing Standards Publication},
	number      = {FIPS 204},
	year        = {2024},
	month       = aug,
	doi         = {10.6028/NIST.FIPS.204}
}

@misc{NISTPQC2016,
	author       = {{National Institute of Standards and Technology}},
	title        = {Announcing Request for Nominations for Public-Key
	Post-Quantum Cryptographic Algorithms},
	year         = {2016},
	month        = dec,
	note         = {{NIST} Computer Security Resource Center},
	url          = {https://csrc.nist.gov/News/2016/Public-Key-Post-Quantum-Cryptographic-Algorithms}
}

@techreport{NISTFIPS205,
	author      = {{National Institute of Standards and Technology}},
	title       = {Stateless Hash-Based Digital Signature Standard},
	institution = {National Institute of Standards and Technology},
	type        = {Federal Information Processing Standards Publication},
	number      = {FIPS 205},
	year        = {2024},
	month       = aug,
	doi         = {10.6028/NIST.FIPS.205}
}

@misc{EricssonQuantumSafe,
	author       = {{Ericsson}},
	title        = {Quantum-Safe Networks},
	url          = {https://www.ericsson.com/en/security/quantum-safe-networks},
	note         = {{Accessed}: Aug. 18, 2026}
}

@misc{3GPPTR33703,
	author       = {{3rd Generation Partnership Project (3GPP)}},
	title        = {Study on Transitioning to Post Quantum Cryptography
	({PQC}) in {3GPP}},
	howpublished = {3GPP TR 33.703, Release 20},
	note         = {Version 20.0.1, July 2026},
	url          = {https://www.3gpp.org/dynareport/33703.htm}
}

@misc{3GPPRel20,
	author       = {{3rd Generation Partnership Project (3GPP)}},
	title        = {Release 20},
	howpublished = {3GPP},
	url          = {https://www.3gpp.org/specifications-technologies/releases/release-20}
}

@misc{3GPPRel21,
	author       = {{3rd Generation Partnership Project (3GPP)}},
	title        = {Release 21},
	howpublished = {3GPP Portal},
	url          = {https://portal.3gpp.org/desktopmodules/Release/ReleaseDetails.aspx?releaseId=197}
}

@misc{3GPPRel21-2,
	author       = {Puneet Jain},
	title        = {Rel-20 Planning and Progress in {TSG SA}: {5G-Advanced} and the First Steps Toward {6G}},
	howpublished = {3GPP Highlights, Issue 9},
	month        = dec,
	year         = {2024},
	url          = {https://www.3gpp.org/ftp/Information/Highlights/3GPP_Highlights_Issue_9_WEB_Download.pdf}
}

@misc{IEEEP1943,
	author       = {{IEEE Standards Association}},
	title        = {{P1943: Standard for Post-Quantum Network Security}},
	howpublished = {Active IEEE Standards Project},
	note         = {{PAR} approved Jun. 16, 2022. Accessed: Aug. 18, 2026},
	url          = {https://standards.ieee.org/ieee/1943/10957/}
}

@article{Mosca2018,
	author  = {Michele Mosca},
	title   = {Cybersecurity in an Era with Quantum Computers: Will We Be Ready?},
	journal = {IEEE Security \& Privacy},
	volume  = {16},
	number  = {5},
	pages   = {38--41},
	year    = {2018},
	doi     = {10.1109/MSP.2018.3761723}
}

@misc{NISTPQC,
	author       = {{National Institute of Standards and Technology}},
	title        = {What Is Post-Quantum Cryptography?},
	year         = {2024},
	note         = {{Updated} Feb. 27, 2026. Accessed: Aug. 19, 2026},
	url          = {https://www.nist.gov/cybersecurity-and-privacy/what-post-quantum-cryptography},
	urldate      = {2026-08-19}
}

@techreport{NISTIR8547,
	author      = {Dustin Moody and Ray Perlner and Andrew Regenscheid
	and Angela Robinson and David Cooper},
	title       = {Transition to Post-Quantum Cryptography Standards},
	institution = {National Institute of Standards and Technology},
	number      = {NIST IR 8547 ipd},
	year        = {2024},
	doi         = {10.6028/NIST.IR.8547.ipd}
}

@misc{NCSCPQCRoadmap2025,
	author       = {{National Cyber Security Centre}},
	title        = {Timelines for Migration to Post-Quantum Cryptography},
	year         = {2025},
	month        = mar,
	day          = {20},
	url          = {https://www.ncsc.gov.uk/guidance/pqc-migration-timelines},
	note         = {{UK} National Cyber Security Centre}
}

@misc{EUPQCRoadmap2025,
	author       = {{NIS Cooperation Group}},
	title        = {A Coordinated Implementation Roadmap for the Transition to Post-Quantum Cryptography},
	year         = {2025},
	month        = jun,
	day          = {23},
	url          = {https://digital-strategy.ec.europa.eu/en/library/coordinated-implementation-roadmap-transition-post-quantum-cryptography},
	note         = {{European Commission}}
}

@techreport{CNSA20,
	author      = {{National Security Agency}},
	title       = {The Commercial National Security Algorithm Suite 2.0 and Quantum Computing {FAQ}},
	institution = {National Security Agency},
	type        = {Cybersecurity Information Sheet},
	number      = {PP-24-4014},
	month       = dec,
	year        = {2024},
	note        = {Version 2.1}
}

@misc{ITUSecurityManual2024,
	author       = {{International Telecommunication Union}},
	title        = {Security in Telecommunications and Information Technology},
	howpublished = {ITU-T Security Manual, 8th ed.},
	year         = {2024},
	note         = {{Accessed}: Oct. 6, 2026},
	url          = {https://www.itu.int/epublications/publication/itu-t-sec-manual-2024-09-security-in-telecommunications-and-information-technology-8th-edition}
}

@misc{Secure6G2024,
	author       = {{National Telecommunications and Information Administration}},
	title        = {Joint Statement Endorsing Principles for {6G}:
	Secure, Open \& Resilient by Design},
	year         = {2024},
	note         = {{Accessed}: Oct. 6, 2026},
	url          = {https://www.ntia.gov/speechtestimony/2024/joint-statement-endorsing-principles-6g-secure-open-resilient-design}
}

@misc{StraznickasWeis2026,
	author       = {Zygimantas Straznickas and Stephen A. Weis},
	title        = {{HAWK-$n$} Key Recovery Reduces to {SVP}
	in Dimension $n/2+1$},
	howpublished = {Cryptology ePrint Archive, Paper 2026/1593},
	year         = {2026},
	url          = {https://eprint.iacr.org/2026/1593}
}

@misc{NISTHAWK2026,
	author = {{National Institute of Standards and Technology}},
	title  = {Post-Quantum Cryptography:
	Round 3 Additional Digital Signatures},
	year   = {2026},
	url    = {https://csrc.nist.gov/projects/pqc-dig-sig/round-3-additional-signatures},
	note   = {{Accessed}: Dec. 10, 2026}
}

@misc{CIRG2026,
	author = {{Cryptography Incident Review Group}},
	title  = {Initial Assessment of {Anthropic}'s Findings
	on Lattice Cryptography},
	year   = {2026},
	month  = nov,
	url    = {https://cirg.org/statements/1/}
}

@inproceedings{LiEtAl2023VERDE,
	author    = {Cathy Li and Emily Wenger and Zeyuan Allen-Zhu
	and Francois Charton and Kristin E. Lauter},
	title     = {{SALSA VERDE}: A Machine Learning Attack on
	Learning With Errors With Sparse Small Secrets},
	booktitle = {Advances in Neural Information Processing Systems},
	volume    = {36},
	year      = {2023}
}

@IEEEtranBSTCTL{IEEEcontrol,
	CTLuse_forced_etal = "yes",
	CTLmax_names_forced_etal = "6",
	CTLnames_show_etal = "1"
}

@inproceedings{ElBizriEtAl2026,
	author={El Bizri, Mustafa and EL-Hajj, Ahmad M. and Sliman, Layth and Haidar, Ali M.},
	booktitle={ICC 2026 - IEEE International Conference on Communications}, 
	title={Channel-Adaptive Post-Quantum Cryptography for Secure and Efficient Non-Terrestrial Networks}, 
	year={2026},
	volume={},
	number={},
	pages={1--6},
	doi       = {10.1109/ICC59461.2026.11587307}
}

@inproceedings{SenguptaEtAl2026,
	author    = {Sengupta, Poushali and Raikwar, Mayank and Maharjan, Sabita and Eliassen, Frank and Zhang, Yan},
	title     = {Adaptive Quantum-Safe Cryptography for {6G} Vehicular Networks via Context-Aware Optimization},
	booktitle = {Proceedings of the Workshop on Security and Privacy of Next-Generation Networks (FutureG)},
	year      = {2026},
	address   = {San Diego, CA, USA},
	month     = feb,
	isbn      = {979-8-9919276-9-7},
	eprint    = {2602.01342},
	archivePrefix = {arXiv},
	primaryClass  = {cs.CR}
}

@inproceedings{HolgadoEtAl2024,
	author    = {Holgado, Arturo and Portilla, Jorge and L{\'o}pez-Fern{\'a}ndez, Daniel and Redondo, Luis},
	title     = {Context-Aware Security and Post Quantum Cryptography Applied to {IoT} Networks},
	booktitle = {Proceedings of the 4th Intelligent Cybersecurity Conference (ICSC)},
	year      = {2024},
	pages     = {175--179},
	publisher = {IEEE},
	doi       = {10.1109/ICSC63108.2024.10894874}
}

@article{Hayouni2025,
	author  = {Hayouni, Haythem},
	title   = {Adaptive Post-Quantum Security Framework for Wireless Sensor Networks Using Lightweight Cryptography and Context-Aware Key Management},
	journal = {The Journal of Supercomputing},
	year    = {2025},
	volume  = {81},
	note    = {{Art.} no. 1426},
	doi     = {10.1007/s11227-025-07916-1}
}

@article{RamagundamEtAl2025,
	author  = {Ramagundam, Shashishekhar and Karamchandani, Harsha and Patil, Gajanan Uttam and Subramanium, Priti},
	title   = {Context-Aware Lightweight and Post-Quantum Cryptographic Framework for Secure Wireless Communication},
	journal = {Journal of Discrete Mathematical Sciences and Cryptography},
	year    = {2025},
	volume  = {28},
	number  = {5-B},
	pages   = {2037--2047},
	doi     = {10.47974/JDMSC-2421}
}

@article{NoetzoldEtAl2026,
	author={Noetzold, Darlan and Barbosa, Jorge L. V. and De Paz, Juan F. and Leithardt, Valderi R. Q.},
	journal={IEEE Access}, 
	title={Reinforcement Learning-Based Adaptive Quantum-Safe Cryptography for {DN25}-Compliant Smart Environments}, 
	year={2026},
	volume={14},
	number={},
	pages={62087--62104},
	doi     = {10.1109/ACCESS.2026.3685890}
}

@misc{FrodoKEM2020,
	author       = {Erdem Alkim and Joppe W. Bos and L{\'e}o Ducas
	and Karen Easterbrook and Brian LaMacchia
	and Patrick Longa and Ilya Mironov
	and Michael Naehrig and Valeria Nikolaenko
	and Chris Peikert and Ananth Raghunathan
	and Douglas Stebila},
	title        = {{FrodoKEM}: Learning with Errors Key Encapsulation},
	year         = {2020},
	month        = sep,
	note         = {Submission to the NIST Post-Quantum Cryptography
	Standardization Project, Round 3},
	url          = {https://frodokem.org/}
}

@inproceedings{Bogdanov2007PRESENT,
	author    = {Andrey Bogdanov and Lars R. Knudsen and Gregor Leander
	and Christof Paar and Axel Poschmann
	and Matthew J. B. Robshaw and Yannick Seurin
	and Charlotte Vikkelsoe},
	title     = {{PRESENT}: An Ultra-Lightweight Block Cipher},
	booktitle = {Cryptographic Hardware and Embedded Systems -- CHES 2007},
	editor    = {Pascal Paillier and Ingrid Verbauwhede},
	series    = {Lecture Notes in Computer Science},
	volume    = {4727},
	pages     = {450--466},
	publisher = {Springer},
	year      = {2007},
	doi       = {10.1007/978-3-540-74735-2_31}
}

\end{document}